\documentclass[prd,twocolumn,floatfix,nofootinbib,preprintnumbers,superscriptaddress]{revtex4-2}
\usepackage[hidelinks]{hyperref}
\usepackage[nohyperlinks, nolist]{acronym}
\usepackage{xcolor}
\usepackage{graphicx}
\usepackage{amsmath}
\usepackage{booktabs}
\usepackage{siunitx}
\usepackage{mathtools}
\usepackage{multirow}
\usepackage{orcidlink}
\usepackage{bm}
\usepackage{placeins}
\usepackage[capitalise]{cleveref}
\crefname{section}{Sec.}{Secs.}
\crefname{subsection}{Sec.}{Secs.}
\crefname{subsubsection}{Sec.}{Secs.}
\usepackage{ifthen}

\newcommand*\diff{\mathrm{d}}

\newcommand{\rndtwo}[1]{\num[round-precision=2,round-mode=places]{#1}}
\newcommand{\rndone}[1]{\num[round-precision=1,round-mode=places]{#1}}
\newcommand{\rndzero}[1]{\num[round-precision=0,round-mode=places]{#1}}
\newcommand{\rndsig}[1]{\num[round-precision=3,round-mode=figures]{#1}}
\newcommand{\countword}[1]{\ifcase\numexpr#1\relax zero\or one\or two\or three\or four\or five\or six\or seven\or eight\or nine\else\num{#1}\fi}
\newcommand{\best}[1]{\ifmmode\text{\bfseries #1}\else\textbf{#1}\fi}
\newcommand{\colhead}[1]{\begin{tabular}[b]{@{}c@{}}#1\end{tabular}}
\newcommand{\metric}[4]{#1\rndtwo{#2}^{+\rndtwo{#3}}_{\rndtwo{#4}}}
\newcommand{\bestmetric}[4]{\best{#1\rndtwo{#2}}^{+\rndtwo{#3}}_{\rndtwo{#4}}}
\newcommand{\quantity}[3]{\rndtwo{#1}^{+\rndtwo{#2}}_{\rndtwo{#3}}}
\newcommand{\quantityzero}[3]{\rndzero{#1}^{+\rndzero{#2}}_{\rndzero{#3}}}
\newcommand{\plotpath}{plots}
\newcommand{\npassXphmFlowmc}{142}
\newcommand{\valXphmFlowmcRuntimeSpeedupMedian}{4.6638}
\newcommand{\valXphmFlowmcRuntimeSpeedupUpper}{1.7365}
\newcommand{\valXphmFlowmcRuntimeSpeedupLower}{-1.1616}
\newcommand{\valXphmFlowmcPerEvalSpeedupMedian}{4.8966}
\newcommand{\valXphmFlowmcPerEvalSpeedupUpper}{0.9302}
\newcommand{\valXphmFlowmcPerEvalSpeedupLower}{-0.6335}
\newcommand{\valXphmFlowmcNLikelihoodRatioMedian}{1.1019}
\newcommand{\valXphmFlowmcNLikelihoodRatioUpper}{0.1713}
\newcommand{\valXphmFlowmcNLikelihoodRatioLower}{-0.2203}
\newcommand{\valXphmFlowmcEssRatioMedian}{0.3963}
\newcommand{\valXphmFlowmcEssRatioUpper}{0.0618}
\newcommand{\valXphmFlowmcEssRatioLower}{-0.0654}
\newcommand{\npassXphmNsAw}{150}
\newcommand{\valXphmNsAwRuntimeSpeedupMedian}{13.0621}
\newcommand{\valXphmNsAwRuntimeSpeedupUpper}{2.0225}
\newcommand{\valXphmNsAwRuntimeSpeedupLower}{-2.2227}
\newcommand{\valXphmNsAwPerEvalSpeedupMedian}{8.3027}
\newcommand{\valXphmNsAwPerEvalSpeedupUpper}{1.5629}
\newcommand{\valXphmNsAwPerEvalSpeedupLower}{-1.3426}
\newcommand{\valXphmNsAwNLikelihoodRatioMedian}{0.6504}
\newcommand{\valXphmNsAwNLikelihoodRatioUpper}{0.0270}
\newcommand{\valXphmNsAwNLikelihoodRatioLower}{-0.0295}
\newcommand{\valXphmNsAwEssRatioMedian}{0.6632}
\newcommand{\valXphmNsAwEssRatioUpper}{0.0160}
\newcommand{\valXphmNsAwEssRatioLower}{-0.0142}
\newcommand{\valXphmNsAwEssSpeedupMedian}{8.5729}
\newcommand{\valXphmNsAwEssSpeedupUpper}{1.2754}
\newcommand{\valXphmNsAwEssSpeedupLower}{-1.3260}
\newcommand{\eventXphmNsAwSlowestName}{GW190924\_021846}
\newcommand{\valXphmNsAwSlowestBilbyHours}{97.3870}
\newcommand{\valXphmNsAwSlowestSamplerHours}{6.3301}
\newcommand{\eventXphmNsAwMaxSpeedupName}{GW191204\_171526}
\newcommand{\valXphmNsAwMaxSpeedupBilbyHours}{36.2164}
\newcommand{\valXphmNsAwMaxSpeedupSamplerHours}{1.4572}
\newcommand{\valXphmNsAwMaxSpeedupRatio}{24.8529}
\newcommand{\npassXphmSmc}{140}
\newcommand{\valXphmSmcRuntimeSpeedupMedian}{4.1294}
\newcommand{\valXphmSmcRuntimeSpeedupUpper}{1.1308}
\newcommand{\valXphmSmcRuntimeSpeedupLower}{-0.8781}
\newcommand{\valXphmSmcPerEvalSpeedupMedian}{14.9887}
\newcommand{\valXphmSmcPerEvalSpeedupUpper}{2.7459}
\newcommand{\valXphmSmcPerEvalSpeedupLower}{-2.3105}
\newcommand{\valXphmSmcNLikelihoodRatioMedian}{3.7600}
\newcommand{\valXphmSmcNLikelihoodRatioUpper}{0.7623}
\newcommand{\valXphmSmcNLikelihoodRatioLower}{-0.9473}
\newcommand{\valXphmSmcEssRatioMedian}{2.8061}
\newcommand{\valXphmSmcEssRatioUpper}{0.2607}
\newcommand{\valXphmSmcEssRatioLower}{-0.2771}
\newcommand{\npassXphmNss}{140}
\newcommand{\valXphmNssRuntimeSpeedupMedian}{4.3295}
\newcommand{\valXphmNssRuntimeSpeedupUpper}{0.9179}
\newcommand{\valXphmNssRuntimeSpeedupLower}{-0.7058}
\newcommand{\valXphmNssPerEvalSpeedupMedian}{5.4865}
\newcommand{\valXphmNssPerEvalSpeedupUpper}{1.1022}
\newcommand{\valXphmNssPerEvalSpeedupLower}{-0.8059}
\newcommand{\valXphmNssNLikelihoodRatioMedian}{1.2620}
\newcommand{\valXphmNssNLikelihoodRatioUpper}{0.1246}
\newcommand{\valXphmNssNLikelihoodRatioLower}{-0.0680}
\newcommand{\valXphmNssEssRatioMedian}{0.6723}
\newcommand{\valXphmNssEssRatioUpper}{0.0248}
\newcommand{\valXphmNssEssRatioLower}{-0.0175}
\newcommand{\valXphmNssEssSpeedupMedian}{2.9341}
\newcommand{\valXphmNssEssSpeedupUpper}{0.5814}
\newcommand{\valXphmNssEssSpeedupLower}{-0.5745}
\newcommand{\valXasFlowmcRuntimeSpeedupMedian}{10.7737}
\newcommand{\valXasFlowmcRuntimeSpeedupUpper}{8.0248}
\newcommand{\valXasFlowmcRuntimeSpeedupLower}{-3.2548}
\newcommand{\valXasFlowmcPerEvalSpeedupMedian}{9.6050}
\newcommand{\valXasFlowmcPerEvalSpeedupUpper}{4.7616}
\newcommand{\valXasFlowmcPerEvalSpeedupLower}{-1.3535}
\newcommand{\valXasFlowmcNLikelihoodRatioMedian}{0.9161}
\newcommand{\valXasFlowmcNLikelihoodRatioUpper}{0.2256}
\newcommand{\valXasFlowmcNLikelihoodRatioLower}{-0.1306}
\newcommand{\valXasFlowmcEssRatioMedian}{0.6317}
\newcommand{\valXasFlowmcEssRatioUpper}{0.0840}
\newcommand{\valXasFlowmcEssRatioLower}{-0.1329}
\newcommand{\valXasNsAwRuntimeSpeedupMedian}{34.1962}
\newcommand{\valXasNsAwRuntimeSpeedupUpper}{14.6152}
\newcommand{\valXasNsAwRuntimeSpeedupLower}{-7.0638}
\newcommand{\valXasNsAwPerEvalSpeedupMedian}{22.4242}
\newcommand{\valXasNsAwPerEvalSpeedupUpper}{11.8323}
\newcommand{\valXasNsAwPerEvalSpeedupLower}{-4.3575}
\newcommand{\valXasNsAwNLikelihoodRatioMedian}{0.6786}
\newcommand{\valXasNsAwNLikelihoodRatioUpper}{0.0248}
\newcommand{\valXasNsAwNLikelihoodRatioLower}{-0.0254}
\newcommand{\valXasNsAwEssRatioMedian}{0.6772}
\newcommand{\valXasNsAwEssRatioUpper}{0.0084}
\newcommand{\valXasNsAwEssRatioLower}{-0.0103}
\newcommand{\valXasNsAwEssSpeedupMedian}{23.0051}
\newcommand{\valXasNsAwEssSpeedupUpper}{10.3507}
\newcommand{\valXasNsAwEssSpeedupLower}{-4.4635}
\newcommand{\valXasSmcRuntimeSpeedupMedian}{14.4399}
\newcommand{\valXasSmcRuntimeSpeedupUpper}{13.4012}
\newcommand{\valXasSmcRuntimeSpeedupLower}{-3.3325}
\newcommand{\valXasSmcPerEvalSpeedupMedian}{33.8048}
\newcommand{\valXasSmcPerEvalSpeedupUpper}{9.7767}
\newcommand{\valXasSmcPerEvalSpeedupLower}{-4.9563}
\newcommand{\valXasSmcNLikelihoodRatioMedian}{2.2929}
\newcommand{\valXasSmcNLikelihoodRatioUpper}{0.3808}
\newcommand{\valXasSmcNLikelihoodRatioLower}{-0.5309}
\newcommand{\valXasSmcEssRatioMedian}{3.0293}
\newcommand{\valXasSmcEssRatioUpper}{0.2640}
\newcommand{\valXasSmcEssRatioLower}{-0.2199}
\newcommand{\valXasNssRuntimeSpeedupMedian}{16.9348}
\newcommand{\valXasNssRuntimeSpeedupUpper}{6.8640}
\newcommand{\valXasNssRuntimeSpeedupLower}{-3.9277}
\newcommand{\valXasNssPerEvalSpeedupMedian}{12.5380}
\newcommand{\valXasNssPerEvalSpeedupUpper}{5.7164}
\newcommand{\valXasNssPerEvalSpeedupLower}{-2.0150}
\newcommand{\valXasNssNLikelihoodRatioMedian}{0.7789}
\newcommand{\valXasNssNLikelihoodRatioUpper}{0.0506}
\newcommand{\valXasNssNLikelihoodRatioLower}{-0.0438}
\newcommand{\valXasNssEssRatioMedian}{0.6893}
\newcommand{\valXasNssEssRatioUpper}{0.0194}
\newcommand{\valXasNssEssRatioLower}{-0.0147}
\newcommand{\valXasNssEssSpeedupMedian}{11.6131}
\newcommand{\valXasNssEssSpeedupUpper}{4.6608}
\newcommand{\valXasNssEssSpeedupLower}{-2.5514}
\newcommand{\valPvTwoPmFlowmcRuntimeSpeedupMedian}{8.5436}
\newcommand{\valPvTwoPmFlowmcRuntimeSpeedupUpper}{7.2490}
\newcommand{\valPvTwoPmFlowmcRuntimeSpeedupLower}{-3.0780}
\newcommand{\valPvTwoPmFlowmcPerEvalSpeedupMedian}{14.4279}
\newcommand{\valPvTwoPmFlowmcPerEvalSpeedupUpper}{5.1968}
\newcommand{\valPvTwoPmFlowmcPerEvalSpeedupLower}{-2.0185}
\newcommand{\valPvTwoPmFlowmcNLikelihoodRatioMedian}{1.6947}
\newcommand{\valPvTwoPmFlowmcNLikelihoodRatioUpper}{0.5262}
\newcommand{\valPvTwoPmFlowmcNLikelihoodRatioLower}{-0.4552}
\newcommand{\valPvTwoPmFlowmcEssRatioMedian}{0.7864}
\newcommand{\valPvTwoPmFlowmcEssRatioUpper}{0.1142}
\newcommand{\valPvTwoPmFlowmcEssRatioLower}{-0.1381}
\newcommand{\valPvTwoPmNsAwRuntimeSpeedupMedian}{37.6388}
\newcommand{\valPvTwoPmNsAwRuntimeSpeedupUpper}{12.3342}
\newcommand{\valPvTwoPmNsAwRuntimeSpeedupLower}{-7.4709}
\newcommand{\valPvTwoPmNsAwPerEvalSpeedupMedian}{21.3467}
\newcommand{\valPvTwoPmNsAwPerEvalSpeedupUpper}{7.6653}
\newcommand{\valPvTwoPmNsAwPerEvalSpeedupLower}{-4.9325}
\newcommand{\valPvTwoPmNsAwNLikelihoodRatioMedian}{0.5765}
\newcommand{\valPvTwoPmNsAwNLikelihoodRatioUpper}{0.0349}
\newcommand{\valPvTwoPmNsAwNLikelihoodRatioLower}{-0.0503}
\newcommand{\valPvTwoPmNsAwEssRatioMedian}{0.6767}
\newcommand{\valPvTwoPmNsAwEssRatioUpper}{0.0077}
\newcommand{\valPvTwoPmNsAwEssRatioLower}{-0.0109}
\newcommand{\valPvTwoPmNsAwEssSpeedupMedian}{25.0856}
\newcommand{\valPvTwoPmNsAwEssSpeedupUpper}{8.7276}
\newcommand{\valPvTwoPmNsAwEssSpeedupLower}{-4.2470}
\newcommand{\valPvTwoPmSmcRuntimeSpeedupMedian}{9.7376}
\newcommand{\valPvTwoPmSmcRuntimeSpeedupUpper}{8.8747}
\newcommand{\valPvTwoPmSmcRuntimeSpeedupLower}{-3.1232}
\newcommand{\valPvTwoPmSmcPerEvalSpeedupMedian}{24.8086}
\newcommand{\valPvTwoPmSmcPerEvalSpeedupUpper}{11.5227}
\newcommand{\valPvTwoPmSmcPerEvalSpeedupLower}{-4.7048}
\newcommand{\valPvTwoPmSmcNLikelihoodRatioMedian}{2.4117}
\newcommand{\valPvTwoPmSmcNLikelihoodRatioUpper}{0.6495}
\newcommand{\valPvTwoPmSmcNLikelihoodRatioLower}{-0.6010}
\newcommand{\valPvTwoPmSmcEssRatioMedian}{3.1866}
\newcommand{\valPvTwoPmSmcEssRatioUpper}{0.2549}
\newcommand{\valPvTwoPmSmcEssRatioLower}{-0.2901}
\newcommand{\valPvTwoPmNssRuntimeSpeedupMedian}{8.7746}
\newcommand{\valPvTwoPmNssRuntimeSpeedupUpper}{3.0370}
\newcommand{\valPvTwoPmNssRuntimeSpeedupLower}{-2.4350}
\newcommand{\valPvTwoPmNssPerEvalSpeedupMedian}{14.1852}
\newcommand{\valPvTwoPmNssPerEvalSpeedupUpper}{1.8071}
\newcommand{\valPvTwoPmNssPerEvalSpeedupLower}{-1.5062}
\newcommand{\valPvTwoPmNssNLikelihoodRatioMedian}{1.5869}
\newcommand{\valPvTwoPmNssNLikelihoodRatioUpper}{0.4447}
\newcommand{\valPvTwoPmNssNLikelihoodRatioLower}{-0.3122}
\newcommand{\valPvTwoPmNssEssRatioMedian}{0.6787}
\newcommand{\valPvTwoPmNssEssRatioUpper}{0.0096}
\newcommand{\valPvTwoPmNssEssRatioLower}{-0.0131}
\newcommand{\valPvTwoPmNssEssSpeedupMedian}{5.9090}
\newcommand{\valPvTwoPmNssEssSpeedupUpper}{2.0913}
\newcommand{\valPvTwoPmNssEssSpeedupLower}{-1.6155}
\newcommand{\valPvTwoFlowmcRuntimeSpeedupMedian}{12.3596}
\newcommand{\valPvTwoFlowmcRuntimeSpeedupUpper}{7.2726}
\newcommand{\valPvTwoFlowmcRuntimeSpeedupLower}{-3.0282}
\newcommand{\valPvTwoFlowmcPerEvalSpeedupMedian}{13.5202}
\newcommand{\valPvTwoFlowmcPerEvalSpeedupUpper}{5.6301}
\newcommand{\valPvTwoFlowmcPerEvalSpeedupLower}{-2.1689}
\newcommand{\valPvTwoFlowmcNLikelihoodRatioMedian}{1.0936}
\newcommand{\valPvTwoFlowmcNLikelihoodRatioUpper}{0.1714}
\newcommand{\valPvTwoFlowmcNLikelihoodRatioLower}{-0.1404}
\newcommand{\valPvTwoFlowmcEssRatioMedian}{0.4300}
\newcommand{\valPvTwoFlowmcEssRatioUpper}{0.0594}
\newcommand{\valPvTwoFlowmcEssRatioLower}{-0.0448}
\newcommand{\valPvTwoNsAwRuntimeSpeedupMedian}{38.8058}
\newcommand{\valPvTwoNsAwRuntimeSpeedupUpper}{7.4385}
\newcommand{\valPvTwoNsAwRuntimeSpeedupLower}{-4.0380}
\newcommand{\valPvTwoNsAwPerEvalSpeedupMedian}{26.5244}
\newcommand{\valPvTwoNsAwPerEvalSpeedupUpper}{5.3783}
\newcommand{\valPvTwoNsAwPerEvalSpeedupLower}{-3.5450}
\newcommand{\valPvTwoNsAwNLikelihoodRatioMedian}{0.6897}
\newcommand{\valPvTwoNsAwNLikelihoodRatioUpper}{0.0194}
\newcommand{\valPvTwoNsAwNLikelihoodRatioLower}{-0.0320}
\newcommand{\valPvTwoNsAwEssRatioMedian}{0.6733}
\newcommand{\valPvTwoNsAwEssRatioUpper}{0.0140}
\newcommand{\valPvTwoNsAwEssRatioLower}{-0.0135}
\newcommand{\valPvTwoNsAwEssSpeedupMedian}{26.1722}
\newcommand{\valPvTwoNsAwEssSpeedupUpper}{5.3025}
\newcommand{\valPvTwoNsAwEssSpeedupLower}{-2.7686}
\newcommand{\valPvTwoSmcRuntimeSpeedupMedian}{10.3303}
\newcommand{\valPvTwoSmcRuntimeSpeedupUpper}{5.4322}
\newcommand{\valPvTwoSmcRuntimeSpeedupLower}{-2.2355}
\newcommand{\valPvTwoSmcPerEvalSpeedupMedian}{43.4700}
\newcommand{\valPvTwoSmcPerEvalSpeedupUpper}{6.1633}
\newcommand{\valPvTwoSmcPerEvalSpeedupLower}{-6.3085}
\newcommand{\valPvTwoSmcNLikelihoodRatioMedian}{3.9662}
\newcommand{\valPvTwoSmcNLikelihoodRatioUpper}{0.7473}
\newcommand{\valPvTwoSmcNLikelihoodRatioLower}{-0.7654}
\newcommand{\valPvTwoSmcEssRatioMedian}{2.9934}
\newcommand{\valPvTwoSmcEssRatioUpper}{0.3120}
\newcommand{\valPvTwoSmcEssRatioLower}{-0.2865}
\newcommand{\valPvTwoNssRuntimeSpeedupMedian}{11.8896}
\newcommand{\valPvTwoNssRuntimeSpeedupUpper}{1.9976}
\newcommand{\valPvTwoNssRuntimeSpeedupLower}{-1.9738}
\newcommand{\valPvTwoNssPerEvalSpeedupMedian}{17.9542}
\newcommand{\valPvTwoNssPerEvalSpeedupUpper}{2.4335}
\newcommand{\valPvTwoNssPerEvalSpeedupLower}{-1.9359}
\newcommand{\valPvTwoNssNLikelihoodRatioMedian}{1.5108}
\newcommand{\valPvTwoNssNLikelihoodRatioUpper}{0.1136}
\newcommand{\valPvTwoNssNLikelihoodRatioLower}{-0.1004}
\newcommand{\valPvTwoNssEssRatioMedian}{0.6833}
\newcommand{\valPvTwoNssEssRatioUpper}{0.0214}
\newcommand{\valPvTwoNssEssRatioLower}{-0.0143}
\newcommand{\valPvTwoNssEssSpeedupMedian}{8.1896}
\newcommand{\valPvTwoNssEssSpeedupUpper}{1.4917}
\newcommand{\valPvTwoNssEssSpeedupLower}{-1.4272}
\newcommand{\cellMainXphmFlowmcRuntimeSpeedup}{\metric{\hphantom{0}}{\valXphmFlowmcRuntimeSpeedupMedian}{\valXphmFlowmcRuntimeSpeedupUpper}{\valXphmFlowmcRuntimeSpeedupLower}}
\newcommand{\cellMainXphmFlowmcPerEvalSpeedup}{\metric{\hphantom{0}}{\valXphmFlowmcPerEvalSpeedupMedian}{\valXphmFlowmcPerEvalSpeedupUpper}{\valXphmFlowmcPerEvalSpeedupLower}}
\newcommand{\cellMainXphmFlowmcNLikelihoodRatio}{\metric{}{\valXphmFlowmcNLikelihoodRatioMedian}{\valXphmFlowmcNLikelihoodRatioUpper}{\valXphmFlowmcNLikelihoodRatioLower}}
\newcommand{\cellMainXphmFlowmcEssRatio}{\metric{}{\valXphmFlowmcEssRatioMedian}{\valXphmFlowmcEssRatioUpper}{\valXphmFlowmcEssRatioLower}}
\newcommand{\cellMainXphmFlowmcEssSpeedup}{\text{--}}
\newcommand{\cellMainXphmNsAwRuntimeSpeedup}{\bestmetric{}{\valXphmNsAwRuntimeSpeedupMedian}{\valXphmNsAwRuntimeSpeedupUpper}{\valXphmNsAwRuntimeSpeedupLower}}
\newcommand{\cellMainXphmNsAwPerEvalSpeedup}{\metric{\hphantom{0}}{\valXphmNsAwPerEvalSpeedupMedian}{\valXphmNsAwPerEvalSpeedupUpper}{\valXphmNsAwPerEvalSpeedupLower}}
\newcommand{\cellMainXphmNsAwNLikelihoodRatio}{\bestmetric{}{\valXphmNsAwNLikelihoodRatioMedian}{\valXphmNsAwNLikelihoodRatioUpper}{\valXphmNsAwNLikelihoodRatioLower}}
\newcommand{\cellMainXphmNsAwEssRatio}{\metric{}{\valXphmNsAwEssRatioMedian}{\valXphmNsAwEssRatioUpper}{\valXphmNsAwEssRatioLower}}
\newcommand{\cellMainXphmNsAwEssSpeedup}{\bestmetric{}{\valXphmNsAwEssSpeedupMedian}{\valXphmNsAwEssSpeedupUpper}{\valXphmNsAwEssSpeedupLower}}
\newcommand{\cellMainXphmNssRuntimeSpeedup}{\metric{\hphantom{0}}{\valXphmNssRuntimeSpeedupMedian}{\valXphmNssRuntimeSpeedupUpper}{\valXphmNssRuntimeSpeedupLower}}
\newcommand{\cellMainXphmNssPerEvalSpeedup}{\metric{\hphantom{0}}{\valXphmNssPerEvalSpeedupMedian}{\valXphmNssPerEvalSpeedupUpper}{\valXphmNssPerEvalSpeedupLower}}
\newcommand{\cellMainXphmNssNLikelihoodRatio}{\metric{}{\valXphmNssNLikelihoodRatioMedian}{\valXphmNssNLikelihoodRatioUpper}{\valXphmNssNLikelihoodRatioLower}}
\newcommand{\cellMainXphmNssEssRatio}{\metric{}{\valXphmNssEssRatioMedian}{\valXphmNssEssRatioUpper}{\valXphmNssEssRatioLower}}
\newcommand{\cellMainXphmNssEssSpeedup}{\metric{}{\valXphmNssEssSpeedupMedian}{\valXphmNssEssSpeedupUpper}{\valXphmNssEssSpeedupLower}}
\newcommand{\cellMainXphmSmcRuntimeSpeedup}{\metric{\hphantom{0}}{\valXphmSmcRuntimeSpeedupMedian}{\valXphmSmcRuntimeSpeedupUpper}{\valXphmSmcRuntimeSpeedupLower}}
\newcommand{\cellMainXphmSmcPerEvalSpeedup}{\bestmetric{}{\valXphmSmcPerEvalSpeedupMedian}{\valXphmSmcPerEvalSpeedupUpper}{\valXphmSmcPerEvalSpeedupLower}}
\newcommand{\cellMainXphmSmcNLikelihoodRatio}{\metric{}{\valXphmSmcNLikelihoodRatioMedian}{\valXphmSmcNLikelihoodRatioUpper}{\valXphmSmcNLikelihoodRatioLower}}
\newcommand{\cellMainXphmSmcEssRatio}{\bestmetric{}{\valXphmSmcEssRatioMedian}{\valXphmSmcEssRatioUpper}{\valXphmSmcEssRatioLower}}
\newcommand{\cellMainXphmSmcEssSpeedup}{\text{--}}
\newcommand{\cellFullXasFlowmcRuntimeSpeedup}{\metric{}{\valXasFlowmcRuntimeSpeedupMedian}{\valXasFlowmcRuntimeSpeedupUpper}{\valXasFlowmcRuntimeSpeedupLower}}
\newcommand{\cellFullXasFlowmcPerEvalSpeedup}{\metric{\hphantom{0}}{\valXasFlowmcPerEvalSpeedupMedian}{\valXasFlowmcPerEvalSpeedupUpper}{\valXasFlowmcPerEvalSpeedupLower}}
\newcommand{\cellFullXasFlowmcNLikelihoodRatio}{\metric{}{\valXasFlowmcNLikelihoodRatioMedian}{\valXasFlowmcNLikelihoodRatioUpper}{\valXasFlowmcNLikelihoodRatioLower}}
\newcommand{\cellFullXasFlowmcEssRatio}{\metric{}{\valXasFlowmcEssRatioMedian}{\valXasFlowmcEssRatioUpper}{\valXasFlowmcEssRatioLower}}
\newcommand{\cellFullXasFlowmcEssSpeedup}{\text{--}}
\newcommand{\cellFullXasNsAwRuntimeSpeedup}{\bestmetric{}{\valXasNsAwRuntimeSpeedupMedian}{\valXasNsAwRuntimeSpeedupUpper}{\valXasNsAwRuntimeSpeedupLower}}
\newcommand{\cellFullXasNsAwPerEvalSpeedup}{\metric{}{\valXasNsAwPerEvalSpeedupMedian}{\valXasNsAwPerEvalSpeedupUpper}{\valXasNsAwPerEvalSpeedupLower}}
\newcommand{\cellFullXasNsAwNLikelihoodRatio}{\bestmetric{}{\valXasNsAwNLikelihoodRatioMedian}{\valXasNsAwNLikelihoodRatioUpper}{\valXasNsAwNLikelihoodRatioLower}}
\newcommand{\cellFullXasNsAwEssRatio}{\metric{}{\valXasNsAwEssRatioMedian}{\valXasNsAwEssRatioUpper}{\valXasNsAwEssRatioLower}}
\newcommand{\cellFullXasNsAwEssSpeedup}{\bestmetric{}{\valXasNsAwEssSpeedupMedian}{\valXasNsAwEssSpeedupUpper}{\valXasNsAwEssSpeedupLower}}
\newcommand{\cellFullXasNssRuntimeSpeedup}{\metric{}{\valXasNssRuntimeSpeedupMedian}{\valXasNssRuntimeSpeedupUpper}{\valXasNssRuntimeSpeedupLower}}
\newcommand{\cellFullXasNssPerEvalSpeedup}{\metric{}{\valXasNssPerEvalSpeedupMedian}{\valXasNssPerEvalSpeedupUpper}{\valXasNssPerEvalSpeedupLower}}
\newcommand{\cellFullXasNssNLikelihoodRatio}{\metric{}{\valXasNssNLikelihoodRatioMedian}{\valXasNssNLikelihoodRatioUpper}{\valXasNssNLikelihoodRatioLower}}
\newcommand{\cellFullXasNssEssRatio}{\metric{}{\valXasNssEssRatioMedian}{\valXasNssEssRatioUpper}{\valXasNssEssRatioLower}}
\newcommand{\cellFullXasNssEssSpeedup}{\metric{}{\valXasNssEssSpeedupMedian}{\valXasNssEssSpeedupUpper}{\valXasNssEssSpeedupLower}}
\newcommand{\cellFullXasSmcRuntimeSpeedup}{\metric{}{\valXasSmcRuntimeSpeedupMedian}{\valXasSmcRuntimeSpeedupUpper}{\valXasSmcRuntimeSpeedupLower}}
\newcommand{\cellFullXasSmcPerEvalSpeedup}{\bestmetric{}{\valXasSmcPerEvalSpeedupMedian}{\valXasSmcPerEvalSpeedupUpper}{\valXasSmcPerEvalSpeedupLower}}
\newcommand{\cellFullXasSmcNLikelihoodRatio}{\metric{}{\valXasSmcNLikelihoodRatioMedian}{\valXasSmcNLikelihoodRatioUpper}{\valXasSmcNLikelihoodRatioLower}}
\newcommand{\cellFullXasSmcEssRatio}{\bestmetric{}{\valXasSmcEssRatioMedian}{\valXasSmcEssRatioUpper}{\valXasSmcEssRatioLower}}
\newcommand{\cellFullXasSmcEssSpeedup}{\text{--}}
\newcommand{\cellFullPvTwoPmFlowmcRuntimeSpeedup}{\metric{\hphantom{0}}{\valPvTwoPmFlowmcRuntimeSpeedupMedian}{\valPvTwoPmFlowmcRuntimeSpeedupUpper}{\valPvTwoPmFlowmcRuntimeSpeedupLower}}
\newcommand{\cellFullPvTwoPmFlowmcPerEvalSpeedup}{\metric{}{\valPvTwoPmFlowmcPerEvalSpeedupMedian}{\valPvTwoPmFlowmcPerEvalSpeedupUpper}{\valPvTwoPmFlowmcPerEvalSpeedupLower}}
\newcommand{\cellFullPvTwoPmFlowmcNLikelihoodRatio}{\metric{}{\valPvTwoPmFlowmcNLikelihoodRatioMedian}{\valPvTwoPmFlowmcNLikelihoodRatioUpper}{\valPvTwoPmFlowmcNLikelihoodRatioLower}}
\newcommand{\cellFullPvTwoPmFlowmcEssRatio}{\metric{}{\valPvTwoPmFlowmcEssRatioMedian}{\valPvTwoPmFlowmcEssRatioUpper}{\valPvTwoPmFlowmcEssRatioLower}}
\newcommand{\cellFullPvTwoPmFlowmcEssSpeedup}{\text{--}}
\newcommand{\cellFullPvTwoPmNsAwRuntimeSpeedup}{\bestmetric{}{\valPvTwoPmNsAwRuntimeSpeedupMedian}{\valPvTwoPmNsAwRuntimeSpeedupUpper}{\valPvTwoPmNsAwRuntimeSpeedupLower}}
\newcommand{\cellFullPvTwoPmNsAwPerEvalSpeedup}{\metric{}{\valPvTwoPmNsAwPerEvalSpeedupMedian}{\valPvTwoPmNsAwPerEvalSpeedupUpper}{\valPvTwoPmNsAwPerEvalSpeedupLower}}
\newcommand{\cellFullPvTwoPmNsAwNLikelihoodRatio}{\bestmetric{}{\valPvTwoPmNsAwNLikelihoodRatioMedian}{\valPvTwoPmNsAwNLikelihoodRatioUpper}{\valPvTwoPmNsAwNLikelihoodRatioLower}}
\newcommand{\cellFullPvTwoPmNsAwEssRatio}{\metric{}{\valPvTwoPmNsAwEssRatioMedian}{\valPvTwoPmNsAwEssRatioUpper}{\valPvTwoPmNsAwEssRatioLower}}
\newcommand{\cellFullPvTwoPmNsAwEssSpeedup}{\bestmetric{}{\valPvTwoPmNsAwEssSpeedupMedian}{\valPvTwoPmNsAwEssSpeedupUpper}{\valPvTwoPmNsAwEssSpeedupLower}}
\newcommand{\cellFullPvTwoPmNssRuntimeSpeedup}{\metric{\hphantom{0}}{\valPvTwoPmNssRuntimeSpeedupMedian}{\valPvTwoPmNssRuntimeSpeedupUpper}{\valPvTwoPmNssRuntimeSpeedupLower}}
\newcommand{\cellFullPvTwoPmNssPerEvalSpeedup}{\metric{}{\valPvTwoPmNssPerEvalSpeedupMedian}{\valPvTwoPmNssPerEvalSpeedupUpper}{\valPvTwoPmNssPerEvalSpeedupLower}}
\newcommand{\cellFullPvTwoPmNssNLikelihoodRatio}{\metric{}{\valPvTwoPmNssNLikelihoodRatioMedian}{\valPvTwoPmNssNLikelihoodRatioUpper}{\valPvTwoPmNssNLikelihoodRatioLower}}
\newcommand{\cellFullPvTwoPmNssEssRatio}{\metric{}{\valPvTwoPmNssEssRatioMedian}{\valPvTwoPmNssEssRatioUpper}{\valPvTwoPmNssEssRatioLower}}
\newcommand{\cellFullPvTwoPmNssEssSpeedup}{\metric{\hphantom{0}}{\valPvTwoPmNssEssSpeedupMedian}{\valPvTwoPmNssEssSpeedupUpper}{\valPvTwoPmNssEssSpeedupLower}}
\newcommand{\cellFullPvTwoPmSmcRuntimeSpeedup}{\metric{\hphantom{0}}{\valPvTwoPmSmcRuntimeSpeedupMedian}{\valPvTwoPmSmcRuntimeSpeedupUpper}{\valPvTwoPmSmcRuntimeSpeedupLower}}
\newcommand{\cellFullPvTwoPmSmcPerEvalSpeedup}{\bestmetric{}{\valPvTwoPmSmcPerEvalSpeedupMedian}{\valPvTwoPmSmcPerEvalSpeedupUpper}{\valPvTwoPmSmcPerEvalSpeedupLower}}
\newcommand{\cellFullPvTwoPmSmcNLikelihoodRatio}{\metric{}{\valPvTwoPmSmcNLikelihoodRatioMedian}{\valPvTwoPmSmcNLikelihoodRatioUpper}{\valPvTwoPmSmcNLikelihoodRatioLower}}
\newcommand{\cellFullPvTwoPmSmcEssRatio}{\bestmetric{}{\valPvTwoPmSmcEssRatioMedian}{\valPvTwoPmSmcEssRatioUpper}{\valPvTwoPmSmcEssRatioLower}}
\newcommand{\cellFullPvTwoPmSmcEssSpeedup}{\text{--}}
\newcommand{\cellFullPvTwoFlowmcRuntimeSpeedup}{\metric{}{\valPvTwoFlowmcRuntimeSpeedupMedian}{\valPvTwoFlowmcRuntimeSpeedupUpper}{\valPvTwoFlowmcRuntimeSpeedupLower}}
\newcommand{\cellFullPvTwoFlowmcPerEvalSpeedup}{\metric{}{\valPvTwoFlowmcPerEvalSpeedupMedian}{\valPvTwoFlowmcPerEvalSpeedupUpper}{\valPvTwoFlowmcPerEvalSpeedupLower}}
\newcommand{\cellFullPvTwoFlowmcNLikelihoodRatio}{\metric{}{\valPvTwoFlowmcNLikelihoodRatioMedian}{\valPvTwoFlowmcNLikelihoodRatioUpper}{\valPvTwoFlowmcNLikelihoodRatioLower}}
\newcommand{\cellFullPvTwoFlowmcEssRatio}{\metric{}{\valPvTwoFlowmcEssRatioMedian}{\valPvTwoFlowmcEssRatioUpper}{\valPvTwoFlowmcEssRatioLower}}
\newcommand{\cellFullPvTwoFlowmcEssSpeedup}{\text{--}}
\newcommand{\cellFullPvTwoNsAwRuntimeSpeedup}{\bestmetric{}{\valPvTwoNsAwRuntimeSpeedupMedian}{\valPvTwoNsAwRuntimeSpeedupUpper}{\valPvTwoNsAwRuntimeSpeedupLower}}
\newcommand{\cellFullPvTwoNsAwPerEvalSpeedup}{\metric{}{\valPvTwoNsAwPerEvalSpeedupMedian}{\valPvTwoNsAwPerEvalSpeedupUpper}{\valPvTwoNsAwPerEvalSpeedupLower}}
\newcommand{\cellFullPvTwoNsAwNLikelihoodRatio}{\bestmetric{}{\valPvTwoNsAwNLikelihoodRatioMedian}{\valPvTwoNsAwNLikelihoodRatioUpper}{\valPvTwoNsAwNLikelihoodRatioLower}}
\newcommand{\cellFullPvTwoNsAwEssRatio}{\metric{}{\valPvTwoNsAwEssRatioMedian}{\valPvTwoNsAwEssRatioUpper}{\valPvTwoNsAwEssRatioLower}}
\newcommand{\cellFullPvTwoNsAwEssSpeedup}{\bestmetric{}{\valPvTwoNsAwEssSpeedupMedian}{\valPvTwoNsAwEssSpeedupUpper}{\valPvTwoNsAwEssSpeedupLower}}
\newcommand{\cellFullPvTwoNssRuntimeSpeedup}{\metric{}{\valPvTwoNssRuntimeSpeedupMedian}{\valPvTwoNssRuntimeSpeedupUpper}{\valPvTwoNssRuntimeSpeedupLower}}
\newcommand{\cellFullPvTwoNssPerEvalSpeedup}{\metric{}{\valPvTwoNssPerEvalSpeedupMedian}{\valPvTwoNssPerEvalSpeedupUpper}{\valPvTwoNssPerEvalSpeedupLower}}
\newcommand{\cellFullPvTwoNssNLikelihoodRatio}{\metric{}{\valPvTwoNssNLikelihoodRatioMedian}{\valPvTwoNssNLikelihoodRatioUpper}{\valPvTwoNssNLikelihoodRatioLower}}
\newcommand{\cellFullPvTwoNssEssRatio}{\metric{}{\valPvTwoNssEssRatioMedian}{\valPvTwoNssEssRatioUpper}{\valPvTwoNssEssRatioLower}}
\newcommand{\cellFullPvTwoNssEssSpeedup}{\metric{\hphantom{0}}{\valPvTwoNssEssSpeedupMedian}{\valPvTwoNssEssSpeedupUpper}{\valPvTwoNssEssSpeedupLower}}
\newcommand{\cellFullPvTwoSmcRuntimeSpeedup}{\metric{}{\valPvTwoSmcRuntimeSpeedupMedian}{\valPvTwoSmcRuntimeSpeedupUpper}{\valPvTwoSmcRuntimeSpeedupLower}}
\newcommand{\cellFullPvTwoSmcPerEvalSpeedup}{\bestmetric{}{\valPvTwoSmcPerEvalSpeedupMedian}{\valPvTwoSmcPerEvalSpeedupUpper}{\valPvTwoSmcPerEvalSpeedupLower}}
\newcommand{\cellFullPvTwoSmcNLikelihoodRatio}{\metric{}{\valPvTwoSmcNLikelihoodRatioMedian}{\valPvTwoSmcNLikelihoodRatioUpper}{\valPvTwoSmcNLikelihoodRatioLower}}
\newcommand{\cellFullPvTwoSmcEssRatio}{\bestmetric{}{\valPvTwoSmcEssRatioMedian}{\valPvTwoSmcEssRatioUpper}{\valPvTwoSmcEssRatioLower}}
\newcommand{\cellFullPvTwoSmcEssSpeedup}{\text{--}}
\newcommand{\cellFullXphmFlowmcRuntimeSpeedup}{\metric{\hphantom{0}}{\valXphmFlowmcRuntimeSpeedupMedian}{\valXphmFlowmcRuntimeSpeedupUpper}{\valXphmFlowmcRuntimeSpeedupLower}}
\newcommand{\cellFullXphmFlowmcPerEvalSpeedup}{\metric{\hphantom{0}}{\valXphmFlowmcPerEvalSpeedupMedian}{\valXphmFlowmcPerEvalSpeedupUpper}{\valXphmFlowmcPerEvalSpeedupLower}}
\newcommand{\cellFullXphmFlowmcNLikelihoodRatio}{\metric{}{\valXphmFlowmcNLikelihoodRatioMedian}{\valXphmFlowmcNLikelihoodRatioUpper}{\valXphmFlowmcNLikelihoodRatioLower}}
\newcommand{\cellFullXphmFlowmcEssRatio}{\metric{}{\valXphmFlowmcEssRatioMedian}{\valXphmFlowmcEssRatioUpper}{\valXphmFlowmcEssRatioLower}}
\newcommand{\cellFullXphmFlowmcEssSpeedup}{\text{--}}
\newcommand{\cellFullXphmNsAwRuntimeSpeedup}{\bestmetric{}{\valXphmNsAwRuntimeSpeedupMedian}{\valXphmNsAwRuntimeSpeedupUpper}{\valXphmNsAwRuntimeSpeedupLower}}
\newcommand{\cellFullXphmNsAwPerEvalSpeedup}{\metric{\hphantom{0}}{\valXphmNsAwPerEvalSpeedupMedian}{\valXphmNsAwPerEvalSpeedupUpper}{\valXphmNsAwPerEvalSpeedupLower}}
\newcommand{\cellFullXphmNsAwNLikelihoodRatio}{\bestmetric{}{\valXphmNsAwNLikelihoodRatioMedian}{\valXphmNsAwNLikelihoodRatioUpper}{\valXphmNsAwNLikelihoodRatioLower}}
\newcommand{\cellFullXphmNsAwEssRatio}{\metric{}{\valXphmNsAwEssRatioMedian}{\valXphmNsAwEssRatioUpper}{\valXphmNsAwEssRatioLower}}
\newcommand{\cellFullXphmNsAwEssSpeedup}{\bestmetric{\hphantom{0}}{\valXphmNsAwEssSpeedupMedian}{\valXphmNsAwEssSpeedupUpper}{\valXphmNsAwEssSpeedupLower}}
\newcommand{\cellFullXphmNssRuntimeSpeedup}{\metric{\hphantom{0}}{\valXphmNssRuntimeSpeedupMedian}{\valXphmNssRuntimeSpeedupUpper}{\valXphmNssRuntimeSpeedupLower}}
\newcommand{\cellFullXphmNssPerEvalSpeedup}{\metric{\hphantom{0}}{\valXphmNssPerEvalSpeedupMedian}{\valXphmNssPerEvalSpeedupUpper}{\valXphmNssPerEvalSpeedupLower}}
\newcommand{\cellFullXphmNssNLikelihoodRatio}{\metric{}{\valXphmNssNLikelihoodRatioMedian}{\valXphmNssNLikelihoodRatioUpper}{\valXphmNssNLikelihoodRatioLower}}
\newcommand{\cellFullXphmNssEssRatio}{\metric{}{\valXphmNssEssRatioMedian}{\valXphmNssEssRatioUpper}{\valXphmNssEssRatioLower}}
\newcommand{\cellFullXphmNssEssSpeedup}{\metric{\hphantom{0}}{\valXphmNssEssSpeedupMedian}{\valXphmNssEssSpeedupUpper}{\valXphmNssEssSpeedupLower}}
\newcommand{\cellFullXphmSmcRuntimeSpeedup}{\metric{\hphantom{0}}{\valXphmSmcRuntimeSpeedupMedian}{\valXphmSmcRuntimeSpeedupUpper}{\valXphmSmcRuntimeSpeedupLower}}
\newcommand{\cellFullXphmSmcPerEvalSpeedup}{\bestmetric{}{\valXphmSmcPerEvalSpeedupMedian}{\valXphmSmcPerEvalSpeedupUpper}{\valXphmSmcPerEvalSpeedupLower}}
\newcommand{\cellFullXphmSmcNLikelihoodRatio}{\metric{}{\valXphmSmcNLikelihoodRatioMedian}{\valXphmSmcNLikelihoodRatioUpper}{\valXphmSmcNLikelihoodRatioLower}}
\newcommand{\cellFullXphmSmcEssRatio}{\bestmetric{}{\valXphmSmcEssRatioMedian}{\valXphmSmcEssRatioUpper}{\valXphmSmcEssRatioLower}}
\newcommand{\cellFullXphmSmcEssSpeedup}{\text{--}}

\newcommand{\benchEventLowName}{GW190521\_030229}
\newcommand{\valBenchLowNFreq}{817}
\newcommand{\benchEventMedianName}{GW150914\_095045}
\newcommand{\valBenchMedianNFreq}{3505}
\newcommand{\valBenchHighNFreq}{114049}
\newcommand{\valBenchXphmHighSaturationBatch}{31}
\newcommand{\valBenchXphmHighMaxBatch}{1024}
\newcommand{\valBenchXasPvTwoHighMaxBatch}{8192}
\newcommand{\valBenchPvTwoParitySlowdownMax}{1.1805}
\newcommand{\valBenchXphmParitySlowdownMin}{1.5909}
\newcommand{\valBenchXphmParitySlowdownMax}{2.1143}
\newcommand{\valBenchXasLowCpuPeakSpeedup}{6117.2899}
\newcommand{\valBenchXphmLowCpuPeakSpeedup}{1521.2573}
\newcommand{\valBenchXphmHighCpuSpeedupSingle}{63.2831}
\newcommand{\valBenchXphmHighCpuPeakSpeedup}{308.3549}
\newcommand{\valEfficiencyTypicalMin}{2.2359}
\newcommand{\valEfficiencyTypicalMax}{57.1737}
\newcommand{\valEfficiencyHighMin}{28.3745}
\newcommand{\valEfficiencyHighMax}{79.2814}

\newcommand{\valValidationFloorTarget}{1}
\newcommand{\valValidationFloor}{57.6326}
\newcommand{\valValidationIdealTrials}{750}
\newcommand{\valBilbyPairJsdMedian}{0.9975}
\newcommand{\valBilbyPairPercentAboveTwo}{82.8667}
\newcommand{\valBilbyEventsAboveHundred}{8}
\newcommand{\valJsdSubsampleErrorDefault}{0.1428}
\newcommand{\valXphmNssOtherNFail}{9}
\newcommand{\valXphmSmcOtherNFail}{7}
\newcommand{\valXphmFlowmcTimeOnlyNFail}{5}
\newcommand{\valXphmFlowmcOtherNFail}{1}
\newcommand{\valBilbyLogzReportedErrMedian}{0.1680}
\newcommand{\valBilbyLogzReportedErrUpper}{0.0134}
\newcommand{\valBilbyLogzReportedErrLower}{-0.0144}
\newcommand{\valXphmNsAwLogzOffsetMedian}{0.1446}
\newcommand{\valXphmNsAwLogzOffsetUpper}{0.1208}
\newcommand{\valXphmNsAwLogzOffsetLower}{-0.1535}
\newcommand{\valXphmNssLogzOffsetMedian}{-0.3846}
\newcommand{\valXphmNssLogzOffsetUpper}{0.2432}
\newcommand{\valXphmNssLogzOffsetLower}{-0.4075}
\newcommand{\valXphmNssLogzFracNegative}{86.0000}
\newcommand{\valXphmSmcLogzOffsetMedian}{-0.7291}
\newcommand{\valXphmSmcLogzOffsetUpper}{0.4409}
\newcommand{\valXphmSmcLogzOffsetLower}{-2.1451}
\newcommand{\valXphmSmcLogzFracNegative}{96.0000}
\newcommand{\valXphmSmcLogzOffsetMinAbs}{37.0814}
\newcommand{\valXphmFlowmcTimeOutlierMaxPercent}{0.1700}
\newcommand{\valXphmFlowmcTimeOutlierMaxCount}{17}
\newcommand{\valXphmFlowmcTrimmedTimeJsdMax}{3.7153}
\newcommand{\valDistmargNEvents}{71}

\newcommand{\valWalltimeBilbyCoresPerRun}{24}
\newcommand{\valWalltimeTwoWeeksLabel}{\num{14}~days}
\newcommand{\cellWalltimeTwoWeeksBilby}{\num{144}}
\newcommand{\cellWalltimeTwoWeeksNsAw}{\num{1}}
\newcommand{\cellWalltimeTwoWeeksNss}{\num{2}}
\newcommand{\cellWalltimeTwoWeeksFlowmc}{\num{1}}
\newcommand{\cellWalltimeTwoWeeksSmc}{\num{2}}
\newcommand{\cellWalltimeTwoWeeksBilbyIdeal}{\num{123}}
\newcommand{\valWalltimeOneWeekLabel}{\num{7}~days}
\newcommand{\cellWalltimeOneWeekBilby}{\num{264}}
\newcommand{\cellWalltimeOneWeekNsAw}{\num{1}}
\newcommand{\cellWalltimeOneWeekNss}{\num{3}}
\newcommand{\cellWalltimeOneWeekFlowmc}{\num{2}}
\newcommand{\cellWalltimeOneWeekSmc}{\num{3}}
\newcommand{\cellWalltimeOneWeekBilbyIdeal}{\num{246}}
\newcommand{\valWalltimeHundredHoursLabel}{\num{100}~hours}
\newcommand{\cellWalltimeHundredHoursBilby}{\num{432}}
\newcommand{\cellWalltimeHundredHoursNsAw}{\num{2}}
\newcommand{\cellWalltimeHundredHoursNss}{\num{5}}
\newcommand{\cellWalltimeHundredHoursFlowmc}{\num{3}}
\newcommand{\cellWalltimeHundredHoursSmc}{\num{4}}
\newcommand{\cellWalltimeHundredHoursBilbyIdeal}{\num{414}}
\newcommand{\valWalltimeFortyEightHoursLabel}{\num{48}~hours}
\newcommand{\cellWalltimeFortyEightHoursBilby}{--}
\newcommand{\cellWalltimeFortyEightHoursNsAw}{\num{4}}
\newcommand{\cellWalltimeFortyEightHoursNss}{\num{10}}
\newcommand{\cellWalltimeFortyEightHoursFlowmc}{\num{7}}
\newcommand{\cellWalltimeFortyEightHoursSmc}{\num{8}}
\newcommand{\cellWalltimeFortyEightHoursBilbyIdeal}{\num{861}}
\newcommand{\valWalltimeThirtySixHoursLabel}{\num{36}~hours}
\newcommand{\cellWalltimeThirtySixHoursBilby}{--}
\newcommand{\cellWalltimeThirtySixHoursNsAw}{\num{5}}
\newcommand{\cellWalltimeThirtySixHoursNss}{\num{13}}
\newcommand{\cellWalltimeThirtySixHoursFlowmc}{\num{9}}
\newcommand{\cellWalltimeThirtySixHoursSmc}{\num{10}}
\newcommand{\cellWalltimeThirtySixHoursBilbyIdeal}{\num{1148}}
\newcommand{\valWalltimeTwentyFourHoursLabel}{\num{24}~hours}
\newcommand{\cellWalltimeTwentyFourHoursBilby}{--}
\newcommand{\cellWalltimeTwentyFourHoursNsAw}{\num{7}}
\newcommand{\cellWalltimeTwentyFourHoursNss}{--}
\newcommand{\cellWalltimeTwentyFourHoursFlowmc}{\num{13}}
\newcommand{\cellWalltimeTwentyFourHoursSmc}{--}
\newcommand{\cellWalltimeTwentyFourHoursBilbyIdeal}{\num{1721}}
\newcommand{\valWalltimeFifteenHoursLabel}{\num{15}~hours}
\newcommand{\cellWalltimeFifteenHoursBilby}{--}
\newcommand{\cellWalltimeFifteenHoursNsAw}{\num{11}}
\newcommand{\cellWalltimeFifteenHoursNss}{--}
\newcommand{\cellWalltimeFifteenHoursFlowmc}{\num{20}}
\newcommand{\cellWalltimeFifteenHoursSmc}{--}
\newcommand{\cellWalltimeFifteenHoursBilbyIdeal}{\num{2754}}
\newcommand{\valWalltimeShortestBilbyHours}{97.3870}
\newcommand{\valWalltimeShortestNsAwHours}{14.0470}
\newcommand{\valWalltimeCoresPerGpuNsAw}{266.0886}

\newcommand{\valXphmBilbyWalkAcceptedMedian}{28.7160}
\newcommand{\valXphmBilbyWalkAcceptedUpper}{8.7146}
\newcommand{\valXphmBilbyWalkAcceptedLower}{-6.4936}
\newcommand{\valXphmNsAwWalkAcceptedMedian}{27.7549}
\newcommand{\valXphmNsAwWalkAcceptedUpper}{5.2868}
\newcommand{\valXphmNsAwWalkAcceptedLower}{-5.6320}
\newcommand{\valPvTwoBilbyWalkAcceptedMedian}{23.5607}
\newcommand{\valPvTwoBilbyWalkAcceptedUpper}{6.9919}
\newcommand{\valPvTwoBilbyWalkAcceptedLower}{-4.9632}
\newcommand{\valPvTwoPmBilbyWalkAcceptedMedian}{65.8210}
\newcommand{\valPvTwoPmBilbyWalkAcceptedUpper}{4.0229}
\newcommand{\valPvTwoPmBilbyWalkAcceptedLower}{-6.4099}
\newcommand{\valPvTwoPmShiftRefMedian}{-0.4113}
\newcommand{\valPvTwoPmShiftRefUpper}{0.2048}
\newcommand{\valPvTwoPmShiftRefLower}{-0.3123}
\newcommand{\valPvTwoPmShiftNsAwMedian}{-0.4635}
\newcommand{\valPvTwoPmShiftNsAwUpper}{0.2602}
\newcommand{\valPvTwoPmShiftNsAwLower}{-0.3630}
\newcommand{\valPvTwoPmShiftNssMedian}{0.0436}
\newcommand{\valPvTwoPmShiftNssUpper}{0.1972}
\newcommand{\valPvTwoPmShiftNssLower}{-0.1824}
\newcommand{\valPvTwoPmNssLogzOffsetMedian}{0.0083}
\newcommand{\valPvTwoPmNssLogzOffsetUpper}{0.1434}
\newcommand{\valPvTwoPmNssLogzOffsetLower}{-0.1591}
\newcommand{\valXphmDistmargNEvents}{71}
\newcommand{\valXphmDistmargFullBilbyWalkAcceptedMedian}{22.9182}
\newcommand{\valXphmDistmargFullBilbyWalkAcceptedUpper}{5.3348}
\newcommand{\valXphmDistmargFullBilbyWalkAcceptedLower}{-4.1501}
\newcommand{\valXphmDistmargBilbyWalkAcceptedMedian}{25.2203}
\newcommand{\valXphmDistmargBilbyWalkAcceptedUpper}{5.2409}
\newcommand{\valXphmDistmargBilbyWalkAcceptedLower}{-5.7361}
\newcommand{\valXphmDistmargShiftRefMedian}{-0.2249}
\newcommand{\valXphmDistmargShiftRefUpper}{0.2151}
\newcommand{\valXphmDistmargShiftRefLower}{-0.1765}
\newcommand{\valXphmDistmargShiftRefFracNegative}{77.4648}
\newcommand{\valXphmDistmargFullNssLogzOffsetMedian}{-0.7079}
\newcommand{\valXphmDistmargFullNssLogzOffsetUpper}{0.4103}
\newcommand{\valXphmDistmargFullNssLogzOffsetLower}{-0.5074}
\newcommand{\valXphmDistmargNssLogzOffsetMedian}{-0.5009}
\newcommand{\valXphmDistmargNssLogzOffsetUpper}{0.2859}
\newcommand{\valXphmDistmargNssLogzOffsetLower}{-0.2774}
\newcommand{\valXphmLongWalkFullBilbyWalkAccepted}{32.4981}
\newcommand{\valXphmLongWalkBilbyWalkAccepted}{65.7912}
\newcommand{\valXphmLongWalkShiftRef}{-0.7766}
\newcommand{\valXphmLongWalkFullNssLogzOffset}{-2.0257}
\newcommand{\valXphmLongWalkNssLogzOffset}{-1.2490}
\newcommand{\valXphmLongWalkTimeRatio}{7.9880}

\newcommand{\valDeglitchedNEvents}{21}
\newcommand{\valXphmNestedReducedBatchNEvents}{12}
\newcommand{\valXphmSmcReducedBatchNEvents}{38}
\newcommand{\valOtherSmcReducedBatchNEvents}{2}
\newcommand{\valFlowmcReducedChainBatchNEvents}{29}

\newcommand{\samplername}[1]{%
    \ifthenelse{\equal{#1}{flowmc}}{\textsc{flowMC}}{%
    \ifthenelse{\equal{#1}{blackjax-ns-aw}}{NS AW}{%
    \ifthenelse{\equal{#1}{blackjax-nss}}{NSS}{%
    \ifthenelse{\equal{#1}{blackjax-smc}}{SMC}{#1}}}}%
}

\begin{document}

\title{Accelerating Bayesian inference of GWTC-4.0 with GPU-native samplers}


\newcommand{\UU}{Institute for Gravitational and Subatomic Physics (GRASP), Utrecht University, Princetonplein 1, 3584 CC Utrecht, The Netherlands}
\newcommand{\Nikhef}{Nikhef, Science Park 105, 1098 XG Amsterdam, The Netherlands}
\newcommand{\ORB}{Royal Observatory of Belgium, Avenue Circulaire, 3, 1180 Uccle, Belgium}
\newcommand{\UGent}{Department of Physics \& Astronomy, Ghent University, Proeftuinstraat 86, 9000 Ghent, Belgium}
\newcommand{\UCL}{Centre for Cosmology, Particle Physics and Phenomenology - CP3, Universit\'e Catholique de Louvain, Louvain-La-Neuve, B-1348, Belgium}
\newcommand{\KUL}{Leuven Gravity Institute, KU Leuven, Celestijnenlaan 200D box 2415, 3001 Leuven, Belgium}
\newcommand{\PHYKUL}{Department of Physics and Astronomy, Laboratory for Semiconductor Physics, KU Leuven, B-3001 Leuven, Belgium}
\newcommand{\EEKUL}{KU Leuven, Department of Electrical Engineering (ESAT), STADIUS Center for Dynamical Systems, Signal Processing and Data Analytics, B-3001 Leuven, Belgium}
\newcommand{\CUHK}{Department of Physics, The Chinese University of Hong Kong, Sha Tin, Hong Kong}
\newcommand{\IoACam}{Institute of Astronomy, University of Cambridge, Cambridge, CB3 0HA, UK}
\newcommand{\KICC}{Kavli Institute for Cosmology, University of Cambridge, Cambridge, CB3 0EZ, UK}
\newcommand{\Cambridge}{Department of Physics, University of Cambridge, Cambridge, CB3 0HE, UK}
\newcommand{\Soton}{School of Mathematical Sciences, University of Southampton, Southampton, SO17 1BJ, UK}
\newcommand{\JHU}{William H. Miller III Department of Physics and Astronomy, Johns Hopkins University, 3400 N. Charles Street, Baltimore, MD 21218, USA}
\newcommand{\MVA}{Maximum Velocity Athletics, 1111 6th Avenue, Suite 550, San Diego, CA 92101, USA}


\author{Thomas~C.~K.~Ng\,\orcidlink{0000-0002-9491-1598}}
\email{thomas.ng@nikhef.nl}
\affiliation{\Nikhef}
\affiliation{\UU}

\author{Robin~Chan\,\orcidlink{0009-0004-1594-7501}}
\affiliation{\ORB}
\affiliation{\UGent}

\author{Thibeau~Wouters\,\orcidlink{0009-0006-2797-3808}}
\affiliation{\UU}
\affiliation{\Nikhef}

\author{Metha~Prathaban\,\orcidlink{0009-0004-1672-4086}}
\affiliation{\Soton}

\author{Samson~H.~W.~Leong\,\orcidlink{0000-0003-0470-282X}}
\affiliation{\CUHK}

\author{Ben~Y.~O.~Xu\,\orcidlink{0009-0001-6090-1084}}
\affiliation{\CUHK}

\author{Charmaine~Wong\,\orcidlink{0009-0007-9367-4205}}
\affiliation{\CUHK}

\author{Harsh~Narola\,\orcidlink{0000-0001-9161-7919}}
\affiliation{\UU}
\affiliation{\Nikhef}

\author{Isaac~C.~F.~Wong\,\orcidlink{0000-0003-2166-0027}}
\affiliation{\KUL}
\affiliation{\EEKUL}

\author{James~Alvey\,\orcidlink{0000-0003-2020-0803}}
\affiliation{\IoACam}
\affiliation{\KICC}

\author{David~Yallup\,\orcidlink{0000-0003-4716-5817}}
\affiliation{\IoACam}
\affiliation{\KICC}

\author{Fabian~Gittins\,\orcidlink{0000-0002-9439-7701}}
\affiliation{\JHU}
\affiliation{\UU}
\affiliation{\Nikhef}

\author{Peter~T.~H.~Pang\,\orcidlink{0000-0001-7041-3239}}
\affiliation{\Nikhef}
\affiliation{\UU}

\author{Kaze~W.~K.~Wong\,\orcidlink{0000-0001-8432-7788}}
\affiliation{\MVA}

\author{Justin~Janquart\,\orcidlink{0000-0003-2888-7152}}
\affiliation{\ORB}
\affiliation{\UCL}

\author{Chris~Van~Den~Broeck\,\orcidlink{0000-0001-6800-4006}}
\affiliation{\UU}
\affiliation{\Nikhef}

\date{\today}

\begin{abstract}
    Next-generation gravitational-wave observatories will detect orders of magnitude more signals than current detectors.
    At this scale, parameter estimation with existing pipelines would become a bottleneck, as it takes hours to days per event.
    One way to speed up these analyses is GPU-native sampling, which takes advantage of massively parallel hardware.
    Several such samplers have been developed, but mostly tested on simulated signals or selected events rather than on a full catalogue of real events.
    We test four of these samplers in \textsc{Jim} on \num{150} binary-black-hole events from GWTC-4.0, using the full likelihood with the precessing, higher-multipole waveform model \textsc{IMRPhenomXPHM}.
    We compare their results and speed with reference analyses by the widely used CPU pipeline \textsc{Bilby}--\textsc{dynesty}.
    Among the four samplers, a parallelised version of the \textsc{Bilby}--\textsc{dynesty} nested sampler agrees with the reference on every event and is an order of magnitude faster, running on one H100 GPU instead of \num{\valWalltimeBilbyCoresPerRun} CPU cores.
    At this speed, all \num{150} events can be analysed within a week on a single H100 GPU.
    We also identify what limits the speedup for GPU-native samplers and how future samplers could overcome it.
    These results show that GPU-native sampling has moved from proof of concept to a validated tool that can analyse a real catalogue considerably faster than the CPU pipeline.
    This makes it a promising route to parameter estimation for next-generation observatories.
\end{abstract}

\maketitle

\begin{acronym}
    \acro{JSD}{Jensen--Shannon divergence}
    \acro{PE}{parameter estimation}
    \acro{XG}{next-generation}
    \acro{ET}{Einstein Telescope}
    \acro{CE}{Cosmic Explorer}
    \acro{MCMC}{Markov chain Monte Carlo}
    \acro{GW}{gravitational wave}
    \acro{LVK}{LIGO--Virgo--KAGRA Collaboration}
    \acro{GWOSC}{Gravitational Wave Open Science Center}
    \acro{CBC}{compact binary coalescence}
    \acro{NF}{normalising flow}
    \acro{BBH}{binary black hole}
    \acro{BNS}{binary neutron star}
    \acro{NSBH}{neutron-star--black-hole}
    \acro{CPU}{central processing unit}
    \acro{GPU}{graphics processing unit}
    \acro{PSD}{power spectral density}
    \acro{NSS}{nested slice sampling}
    \acro{SMC}{sequential Monte Carlo}
    \acro{ESS}{effective sample size}
    \acro{FIM}{Fisher information matrix}
    \acro{SBI}{simulation-based inference}
    \acro{GWTC-4.0}{Gravitational-Wave Transient Catalog 4.0}
    \acro{JIT}{just-in-time}
    \acro{MSA}{multi-scale-analysis}
    \acro{NNLO}{next-to-next-to-leading-order}
    \acro{tpCN}[t-pCN]{t-preconditioned Crank--Nicolson}
\end{acronym}

\section{Introduction}
\label{sec:introduction}

Since the first direct detection of \acp{GW}~\citep{GW150914}, the \ac{LVK}~\citep{LIGOScientific:2014pky,VIRGO:2014yos,KAGRA:2020tym} has published catalogues of \ac{CBC} events~\citep{GWTC-1-catalogue,GWTC-2-catalogue,GWTC-2p1-catalogue,GWTC-3-catalogue,GWTC-4-catalogue,GWTC-5-catalogue}, bringing the total number of detected \ac{GW} signals to close to \num{400}~\citep{GWTC-5-catalogue}.
These detections enable a broad science programme, including source-population studies~\citep{GWTC-1-RnP,GWTC-2-RnP,GWTC-3-RnP,GWTC-4-RnP,GWTC-5-RnP}, cosmology~\citep{GW170817-Cosmology,GW170814-Cosmology,GWTC-2-Cosmology,GWTC-3-Cosmology,GWTC-4-Cosmology,GWTC-5-Cosmology}, tests of general relativity~\citep{GW150914-TGR,GW170817-TGR,GWTC-1-TGR,GWTC-2-TGR,GWTC-3-TGR,GW250114-TGR,GWTC-4-TGR-1,GWTC-4-TGR-2,GWTC-4-TGR-3,GWTC-5-TGR}, and dense-matter physics~\citep{GW170817,GW170817-properties,GW170817-EOS}.
Most of these studies are built on individual-event \ac{PE}, which infers posterior probability distributions of the source parameters from the detector data.
Current \ac{PE} analyses remain manageable at recent detection rates of roughly \num{16} events per month~\citep{GWTC-5-catalogue}, but their cost already forces downstream studies to restrict the events or model configurations they analyse.
For example, limited computing resources led to stricter event selection in some tests of general relativity in the latest \ac{GW} catalogue~\citep{GWTC-5-TGR}.
This cost will grow further as detector network upgrades (e.g., LIGO-India~\citep{LIGO-India} and LIGO A\#~\citep{LIGO-Asharp}) increase sensitivity and detection rates~\citep{KAGRA:2013rdx,Kiendrebeogo:2023hzf}.
Once \ac{XG} observatories such as the \ac{ET}~\citep{Punturo:2010zza,Hild:2010id,ET-CoBA,ET-BlueBook} and \ac{CE}~\citep{LIGOScientific:2016wof,Reitze:2019iox,CE} come online, they will detect orders of magnitude more events~\citep{CE,ET-CoBA,ET-BlueBook}, while longer and louder signals will make individual analyses more expensive~\citep{ET-costs}.
Scaling existing standard analysis pipelines to the \ac{ET} era would make \ac{PE} a severe bottleneck for science that relies on individual-event inference~\citep{ET-costs}.

Several approaches have been explored to address this challenge.
Some of them reduce the cost of evaluating the likelihood function or simplify the inference problem.
Methods such as heterodyning (relative binning)~\citep{RB-1,RB-2,RB-3,Leslie:2021ssu,Narola:2023men,Bilby-RB,Sharma:2026wqw}, multibanding~\citep{MB-1,MB-2}, reduced-order quadrature~\citep{ROQ-1,ROQ-2}, and meshfree interpolation~\citep{Pathak:2022iar,Pathak:2023ixb,Sharma:2025uva} approximate the likelihood to make each evaluation much cheaper.
Analytical or numerical marginalisation~\citep{LALInference,Bilby,Bilby-GWTC-1,cogwheel-1,cogwheel-2,cogwheel-3} integrates the likelihood over some parameters, which reduces the dimensionality of the posterior.
Reparameterisations~\citep{LALInference,Bilby,mass-spin-reparametrization,cogwheel-1} use known properties of the signal to choose coordinates in which parameter correlations and multimodality are weaker.
All of these methods rely on assumptions.
For example, heterodyning requires a reference waveform that is close to the maximum-likelihood waveform~\citep{RB-2,Narola:2023men,Bilby-RB}.
When these assumptions do not hold, they can lose accuracy or efficiency~\citep{Bilby-GWTC-1,Leslie:2021ssu,cogwheel-3,ET-costs,Baker:2025taj,Guttman:2026fpc}.
Because they change the likelihood or the parameter space rather than the inference algorithm, they can often be used with different \ac{PE} methods~\citep{LALInference,Pankow:2015cra,Bilby,cogwheel-1,Jim,DINGO-T1}.

Instead of modifying the problem, other approaches change how the inference itself is performed.
Posterior approximations based on the \ac{FIM} forecast parameter uncertainties within seconds per event~\citep{gwfast,GWFish,ET-BlueBook}.
They assume a Gaussian posterior around a fiducial set of parameters, which makes them useful for forecasting but not a replacement for robust event-level \ac{PE}~\citep{Fisher-abuse,Fisher-inadequacy,ET-dutycyle}.
\Ac{SBI} amortises inference by training neural density estimators on large sets of simulated signals~\citep{DINGO,DINGO-IS,Santoliquido:2025lot,Marx:2025ioo,DINGO-T1,Roulet:2026mzz,Pinchbeck:2026hup}.
Once trained, these networks analyse an event within minutes, but training takes days to weeks on \acp{GPU}~\citep{DINGO,DINGO-T1,Roulet:2026mzz}.
Extending them to physical models or analyses outside the training data can require retraining and further validation~\citep{DINGO-T1}.
\textsc{RIFT} iteratively fits the likelihood and draws posterior samples from the fit, typically within hours to days~\citep{Pankow:2015cra,Lange:2018pyp,Wysocki:2019grj,Wofford:2022ykb,OShaughnessy:2026kkf}.

Most current analyses still rely on stochastic samplers~\citep{GWTC-4-methods}, which also take hours to days per event~\citep{ET-costs}.
Recent work has advanced these samplers in several directions~\citep{Williams:2021qyt,flowMC,Jim,Williams:2023ppp,simple-pe,Varaha,Saleh:2024tgr,Nitz:2024nhj,posterior-repartitioning-1,SMC-GW,Langevin-BD,NS-AW-GW,NSS-GW,aspire,SHARPy,posterior-repartitioning-2,PARIS,SwiG,Ashton:2026whl}.
One of these directions is to run samplers on \acp{GPU}, which are designed for parallel computation.
Likelihood evaluations often account for much of the sampling time, and many of them can be computed independently.
Samplers designed to evaluate them in parallel can speed up the analysis through better-suited hardware, not by simplifying or approximating the problem.
Several studies have developed such \ac{GPU}-native samplers~\citep{Jim,Jim-BNS,Langevin-BD,NS-AW-GW,NSS-GW,SHARPy,Yang:2026cui,SwiG,Jim-lensing}, but whether they can deliver fast, reliable inference in practice has not yet been shown at catalogue scale on real data.

In this work, we present a \ac{GPU}-native \ac{PE} pipeline to test the catalogue-scale performance of these samplers.
We compare four representative samplers to assess which algorithmic choices give the best performance across the catalogue.
For each sampler, we analyse \num{150} \ac{BBH} events from the \ac{GWTC-4.0}, using settings based on those of the \ac{LVK} catalogues and a new \ac{GPU}-accelerated, differentiable implementation~\citep{ripple-v2} of the waveform model \textsc{IMRPhenomXPHM}~\citep{IMRPhenomXPHM,IMRPhenomXHM}, which includes spin precession and higher-order multipoles.
We validate the results against matched reference analyses performed with a standard \ac{LVK} \ac{PE} pipeline, \textsc{Bilby}--\textsc{dynesty}~\citep{Bilby,dynesty,Bilby-GWTC-1,GWTC-4-methods}, so that computational performance and accuracy are assessed together.

The remainder of the paper is organised as follows.
\Cref{sec:samplers} briefly reviews stochastic sampling, introduces the four samplers used in this study, and explains their inclusion.
\Cref{sec:catalogue-analysis} describes the analyses of the catalogue.
\Cref{sec:accuracy} validates the posteriors and Bayesian evidence of the samplers against the reference analyses, and \cref{sec:performance} compares their computational performance.
\Cref{sec:discussion} discusses the implications of the results and the limitations of the study.
\Cref{sec:conclusions} summarises the main findings and outlines future directions.
The appendices give further details of the analyses, their accuracy, and their performance.

\section{Samplers}
\label{sec:samplers}

Bayesian \ac{PE} infers the posterior probability distribution of the source parameters $\bm{\theta}$ given detector data $d$.
Bayes' theorem gives
\begin{equation}
    p(\bm{\theta}|d) = \frac{\mathcal{L}(d|\bm{\theta})\pi(\bm{\theta})}{\mathcal{Z}}\,,
\end{equation}
where $\mathcal{L}(d|\bm{\theta})$ is the likelihood function, $\pi(\bm{\theta})$ is the prior probability distribution, and $\mathcal{Z} = p(d) = \int \mathcal{L}(d|\bm{\theta}) \pi(\bm{\theta})\,\diff\bm{\theta}$ is the Bayesian evidence.
For a precessing \ac{BBH}, the posterior is a non-Gaussian distribution over \num{15} parameters and can have strong parameter correlations and multiple modes~\citep{LALInference}.
This means that neither the posterior $p(\bm{\theta}|d)$ nor its normalisation $\mathcal{Z}$ can be obtained analytically.
Therefore, stochastic samplers are used to represent the posterior with discrete samples, and many also estimate the evidence~\citep{GWTC-4-methods,GWTC-5-methods}.
At a high level, a sampler repeatedly selects parameter values, evaluates their prior and likelihood, and updates a collection of samples according to a specific algorithm.

Samplers explore the parameter space in different ways, including how they propose new points and which points they retain or weight.
These differences determine how many likelihood evaluations a sampler requires for convergence and how much independent work it exposes for parallel execution.
How strongly each property affects the runtime depends on the hardware.
\Ac{CPU} pipelines usually spread likelihood evaluations across a few tens of cores, computing each one on a single core.
A \ac{GPU} has thousands of cores, which it fills by parallelising across evaluations and, at the same time, within each evaluation over its frequency bins~\citep{Talbot:2019okv}.
A sampler that exposes more independent work can therefore keep more of these cores in use and remain efficient even if it requires more evaluations.

To exploit this parallelism, all samplers considered in this work are implemented in \textsc{JAX}~\citep{JAX}, a numerical-computing framework that provides \textsc{NumPy}-like array programming~\citep{harris2020array}, automatic differentiation, and \ac{JIT} compilation.
\textsc{JAX} also allows array-based code to run on accelerator hardware such as \acp{GPU} without explicitly managing low-level parallel execution.
It has enabled a growing ecosystem of sampling packages, including \textsc{flowMC}~\citep{flowMC}, \textsc{BlackJAX}~\citep{BlackJAX}, and \textsc{NumPyro}~\citep{Pyro,NumPyro}.
The samplers compared here run within a common \textsc{JAX}-based inference stack, \textsc{Jim}~\citep{Jim}, allowing their algorithmic differences to be compared with the same waveform and likelihood calculations.
To study how those differences affect performance, the four samplers used in this work span three broad algorithmic families: nested sampling~\citep{Skilling:2004pqw,Skilling:2006gxv,Ashton:2022grj}, \ac{MCMC}~\citep{brooks2011handbook}, and \ac{SMC}~\citep{chopin2002sequential,SMC,chopin2020introduction,dai2022invitation}.
The following subsections describe each in turn, along with its role in the comparison.

\subsection{Acceptance-walk nested sampling}
\label{subsec:ns-aw}

The acceptance-walk nested sampler, hereafter NS~AW, is a \textsc{BlackJAX}-based nested sampler designed to reproduce the \texttt{acceptance-walk} method commonly used for \ac{GW} \ac{PE} in \textsc{Bilby}--\textsc{dynesty}~\citep{NS-AW-GW}.
Nested sampling maintains a set of candidate parameter values, called live points, and progressively replaces the lowest-likelihood points with new points from higher-likelihood regions.
In the parallel formulation, a batch of the lowest-likelihood live points is removed at each update.
The highest-likelihood point in this batch sets the new likelihood threshold, and the replacement points must lie above this threshold.
All replacements in a batch are generated at the same time, so their likelihoods are evaluated in parallel.
Because several points are replaced at once, the effective number of live points is smaller than the number used~\citep{NS-AW-GW}.

NS~AW generates each replacement point with an ``acceptance walk'', a sequence of trial moves from a surviving live point.
At each step, the current point is displaced by a scaled difference between two randomly selected live points above the likelihood threshold, and the move is retained only if it remains within the prior support and above that threshold.
The original implementation adapts the walk length according to the number of accepted moves.
The \ac{GPU} implementation uses the same attempted walk length for all replacements in a batch and adjusts this common length between batches using acceptance rates measured across the batch~\citep{NS-AW-GW}.
Because acceptance rates vary between replacement walks, a shared length can leave some walks with too few accepted moves and others with unnecessary proposals, which limits the efficiency of the parallel batch.
This also occurs on \acp{CPU}, but it is more pronounced for the larger batches of NS~AW.
Because NS~AW closely follows this \texttt{acceptance-walk} method, it serves as a baseline for comparing the other \ac{GPU}-native samplers with this well-established \ac{GW} \ac{PE} configuration.

\subsection{Nested slice sampling}
\label{subsec:nss}

\textsc{BlackJAX} \ac{NSS} uses the same batched nested-sampling update as NS~AW, but generates replacement live points with slice sampling~\citep{NSS,NSS-GW}.
Each replacement follows a fixed number of slice-sampling steps.
At each step, it draws a direction using the spread and correlations of the current live points and searches along that line for a candidate above the likelihood threshold.
The initial region along the line need not be entirely valid, so invalid trial points cause the search region to be reduced before another point is proposed.
The number of likelihood evaluations within a slice step can vary.
Compared with acceptance walks tuned from an average acceptance rate, a fixed number of slice steps may give a more regular parallel workload~\citep{NSS}.
Our comparison tests whether this expected advantage holds in realistic \ac{GW} analyses.

\subsection{Normalising-flow-enhanced MCMC}
\label{subsec:flowmc}

\textsc{flowMC} is an \ac{MCMC} sampler that combines local chain evolution with global proposals drawn from a \ac{NF}~\citep{flowMC}.
It runs as a series of training loops followed by production loops.
Each loop evolves many chains in parallel with local Metropolis-adjusted Langevin updates, which use the posterior gradient to explore the region near each chain's current state.
In the training loops, the \ac{NF} is trained on the samples from these local updates, so no pre-trained model is needed.
Global proposals are then drawn from the \ac{NF}, allowing chains to move between distant regions of the posterior.
In the production loops, the \ac{NF} is held fixed, and the resulting samples form the final posterior.

We extend \textsc{flowMC} to tune the local step size towards a target acceptance rate during training and hold it fixed afterwards.
We also end training once the acceptance of global proposals is stable over successive training loops, in addition to a threshold on this acceptance, as in \citet{Jim-BNS}.

Both local and global proposals can be evaluated for many chains at once, allowing \acp{GPU} to perform these evaluations in parallel.
In our comparison, \textsc{flowMC} represents machine-learning-assisted \ac{MCMC}, which can exploit parallelism in a different way from the other samplers.

\subsection{Sequential Monte Carlo}
\label{subsec:smc}

\Ac{SMC} is a population-based sampler that starts with particles drawn from the prior and gradually transforms them through a sequence of intermediate distributions that connect the prior and posterior.
We use likelihood tempering, in which the likelihood is raised to a power that increases from zero to one across these distributions.
At each update, particles are reweighted according to how well they match the next distribution, then redrawn in proportion to these weights, and finally moved by \ac{MCMC} steps to restore diversity in the resulting population.
These weighting and movement operations can be applied to many particles simultaneously, making \ac{SMC} a strongly parallel sampling algorithm.

Our \ac{GPU}-native implementation builds on the design of the \ac{CPU}-based \ac{SMC} sampler \textsc{pocoMC}~\citep{pocoMC}, which has recently been validated for \ac{GW} inference~\citep{SMC-GW}.
Like \textsc{pocoMC}, it chooses each tempering step adaptively and uses a persistent-sampling scheme that reweights particles from earlier updates instead of discarding them~\citep{persistent-SMC}.
To make the \ac{MCMC} moves efficient, it also trains an \ac{NF} on the particles at each intermediate distribution to map them to an approximately Gaussian latent distribution, where the moves are performed~\citep{preconditioned-MC}.
In our experience, this \ac{NF} preconditioning is essential for \ac{GW} posteriors.
We use \textsc{BlackJAX}~\citep{BlackJAX} for the adaptive schedule and persistent sampling, and implement the \ac{NF} and the \ac{MCMC} moves in \textsc{Jim}, with further details given in \cref{subsec:sampler-settings}.
\Ac{SMC} lets us test how much \ac{GPU} sampling benefits from greater parallelisation.

\section{Catalogue analysis}
\label{sec:catalogue-analysis}

We analyse \ac{BBH} events from the cumulative \ac{GWTC-4.0} released by the \ac{LVK}~\citep{GWTC-4-catalogue}.
We start from the \num{154} events used in the population analyses of \citet{GWTC-3-RnP} and \citet{GWTC-4-RnP}.
We exclude four of them because of an ambiguous source classification, unavailable detector \acp{PSD}, or incomplete public strain data, leaving \num{150} events for the analysis.
\Cref{subsec:events-data} details these exclusions and the event-specific data handling.

Our main analysis uses the waveform model \textsc{IMRPhenomXPHM} (\textsc{XPHM})~\citep{IMRPhenomXPHM,IMRPhenomXHM}, which includes spin precession and higher-order multipoles.
The \ac{GPU} analyses use the first \ac{GPU}-accelerated, automatically differentiable implementation of this model~\citep{ripple-v2}.

For each event, we perform a reference analysis with \textsc{Bilby}--\textsc{dynesty}, a standard \ac{LVK} \ac{PE} pipeline~\citep{Bilby,dynesty,Bilby-GWTC-1,GWTC-4-methods}.
We run this analysis ourselves rather than using the publicly released posterior samples, so that the reference and \ac{GPU} analyses use the same data, physical priors, and analysis settings.
These reference analyses are based on the corresponding \ac{LVK} catalogue \ac{PE} settings~\citep{GWTC-2p1-catalogue,GWTC-2p1-catalogue-Zenodo,GWTC-3-catalogue,GWTC-3-catalogue-Zenodo,GWTC-4-catalogue,GWTC-4-catalogue-Zenodo} and provide the posterior and evidence estimates used for validation.
Each reference analysis is repeated with five different sampling seeds, so that \cref{subsec:posterior-comparison} can account for the variation between runs.

For the main comparison, three choices differ from the \ac{LVK} analyses and apply to both pipelines.
Uncertainty in the detector strain calibration is not yet supported in the \ac{GPU} analyses, so the reference analyses omit it as well.
Both pipelines also sample all \num{15} parameters directly, without the luminosity-distance marginalisation used by the \ac{LVK}~\citep{GWTC-4-methods}.
This tests the \ac{GPU} samplers on the full inference problem and avoids implementation differences in the marginalisation.
Finally, the \ac{LVK} combines several runs of each analysis to reduce the variation between them~\citep{GWTC-2p1-catalogue-Zenodo,GWTC-3-catalogue-Zenodo,GWTC-4-catalogue-Zenodo}.
Because of limited computing resources, we run each \ac{GPU} analysis once and compare it with the five reference runs individually.

The \ac{GPU} analyses are built on \textsc{Jim}~\citep{Jim}\footnote{\url{https://github.com/GW-JAX-Team/Jim}} and the waveform package \textsc{ripple}~\citep{ripple,ripple-v2}\footnote{\url{https://github.com/GW-JAX-Team/ripple}}.
They take the conditioned strain data and \acp{PSD} from each event's \textsc{Bilby} reference run and match its waveform model, physical priors, parameterisation, and analysis settings.
Both pipelines therefore solve the same inference problem, and \cref{subsec:analysis-settings} lists the matched settings in full.

The remaining sampler-specific choices are the population or chain size, update method, internal sampling coordinates, and batching strategy, none of which changes the target posterior.
We use one fixed configuration for each sampler across the catalogue, rather than tuning every event separately.
This choice evaluates practical catalogue-scale configurations rather than the best possible settings for any one event.
The settings are described in \cref{subsec:sampler-settings}.

We run additional waveform--likelihood configurations to study how the likelihood affects the speedups in \cref{sec:performance} and to check inference accuracy.
For all \num{150} events, we use \textsc{IMRPhenomXAS}~\citep{IMRPhenomXAS}, \textsc{IMRPhenomPv2}~\citep{IMRPhenomP,IMRPhenomPv2}, and \textsc{IMRPhenomPv2} with phase marginalisation, which we denote as \textsc{XAS}, \textsc{Pv2}, and \textsc{Pv2} (PM), respectively.
Each configuration has one \textsc{Bilby} reference run per event.
Their likelihoods differ in memory demand and in the amount of parallel work they expose.
Comparing \textsc{Pv2} with \textsc{Pv2} (PM) also tests how phase marginalisation affects the evidence estimates in \cref{subsec:evidence-comparison}.
For a subset of \textsc{XPHM} events, we repeat the reference analyses with distance marginalisation, using the same five sampling seeds.
We also repeat the reference analysis of one selected event with longer sampling.
These runs provide an additional check on the reference results, as discussed in \cref{app:accuracy-details}.

The \textsc{Bilby} analyses use \num{24} \ac{CPU} cores on AMD EPYC 9654 processors.
All \ac{GPU} analyses run on a single NVIDIA H100 SXM5 \ac{GPU} with \num{94}~GB of device memory.
Absolute speedups are therefore specific to this hardware comparison.
We interpret them as indicators of trends in sampler design and parallel execution, rather than as universal hardware-independent factors.

The code used to run and post-process all analyses is available on GitHub\footnote{\url{https://github.com/GW-JAX-Team/jim-catalogue}}, and the settings and results of every run are provided in the accompanying data release~\citep{data-release}.

\section{Inference accuracy}
\label{sec:accuracy}

In this section, we check how well each \ac{GPU} sampler agrees with \textsc{Bilby} for the main \textsc{XPHM} analysis.
We first validate the posteriors of all four samplers and then examine the evidence estimates of the three that provide one.

\subsection{Posterior comparison}
\label{subsec:posterior-comparison}

We compare the posterior of each \ac{GPU} sampler with the five \textsc{Bilby} runs of the same event, using the one-dimensional marginal \ac{JSD} of each parameter.
The threshold for parameter $p$ of event $e$ is
\begin{equation}
    T_{e,p} = \max\left(D^{\max}_{e,p},\, D_\mathrm{floor}\right) \,,
    \label{eq:jsd-threshold}
\end{equation}
where $D^{\max}_{e,p}$ is the largest \ac{JSD} for that parameter between two of the five \textsc{Bilby} runs of event $e$, and $D_\mathrm{floor}$ is a catalogue-wide floor of \rndone{\valValidationFloor}~mbits for all samplers.
Because $D^{\max}_{e,p}$ is measured separately for each event and parameter, so is the threshold.
To pass an event, a sampler must meet all parameter thresholds against the same reference run, which can be any of the five.

Since the sampler is stochastic, repeated \textsc{Bilby} analyses of the same event with different sampling seeds do not give identical posterior estimates.
We use this variation to judge agreement between the \ac{GPU} samplers and the reference.
The event-specific term $D^{\max}_{e,p}$ allows for larger differences where the reference itself varies more.
The floor $D_\mathrm{floor}$ allows for small differences between sampling methods, with its value set by the reference variation across the catalogue.
Both parts of the threshold are determined from the reference analyses alone, independently of the \ac{GPU} results.

Previous sampler comparisons in \ac{GW} \ac{PE} judge agreement with a threshold on the largest \ac{JSD} across parameters, either fixed~\citep{Bilby-GWTC-1,SMC-GW} or scaled as $10/n_\mathrm{eff}$~bits with the number of effective samples~\citep{Bilby-MCMC}.
Neither threshold depends on the event or the parameter.
Our threshold instead accounts for the measured variation of the reference across the catalogue.
\Cref{subsec:jsd-estimation,subsec:validation-criterion} give the calculation and calibration details.

NS~AW passes all \num{150} events under this criterion.
This is expected, since its algorithm is nearly identical to that of the reference.
\Cref{tab:validation-pass} lists the counts for all four samplers.
The disagreements for the other samplers fall into a few groups.

\begin{table}
    \centering
    \begin{tabular*}{\columnwidth}{@{\extracolsep{\fill}}lcccc}
        \toprule
        & NS~AW & \ac{NSS} & \textsc{flowMC} & \ac{SMC} \\
        \midrule
        Passed & \npassXphmNsAw{} & \npassXphmNss{} & \npassXphmFlowmc{} & \npassXphmSmc{} \\
        \bottomrule
    \end{tabular*}
    \caption{
        Number of \textsc{XPHM} events, out of \num{150}, that pass the validation criterion of \cref{subsec:posterior-comparison}.
        For an event to pass, all one-dimensional \acp{JSD} against the same reference run must meet the thresholds of \cref{eq:jsd-threshold}.
        For each parameter, this threshold is the largest \ac{JSD} between the reference runs of that event, but no less than the common floor of \rndone{\valValidationFloor}~mbits.
    }
    \label{tab:validation-pass}
\end{table}

\Ac{NSS} and \ac{SMC} disagree with the main reference runs on GW231123\_135430 (hereafter GW231123).
The additional distance-marginalised reference runs agree more closely with both samplers, as discussed in \cref{subsec:posterior-discrepancies}.
This short signal provides limited information about its source, and its inferred properties depend strongly on the waveform model~\citep{GW231123,GW231123-waveform-systematics,Jan:2025zcm,GW231123-lensing-systematics}.
Several alternative interpretations of the signal have also been proposed~\citep{GW231123-microglitches,GWTC-4-lensing,GW231123-overlap,GW231123-lensing,Liu:2026kdc}.
In practice, a catalogue study would need a separate follow-up analysis for GW231123.

On GW191103\_012549 and GW200202\_154313 (hereafter GW200202), \textsc{flowMC} and \ac{SMC} do not recover the narrow posterior found by the five \textsc{Bilby} runs, NS~AW, and \ac{NSS}.
These events are low-mass binaries with moderate signal-to-noise ratios.
Their long signals constrain the chirp mass precisely~\citep{Cutler-Flanagan}, so the posterior occupies a small region of the prior.
The narrow chirp-mass range may make these posteriors harder to locate from the prior.
Several other events in the catalogue share these properties, and \ac{SMC} also differs slightly from the reference on some of them.
These two are the most extreme examples.
We use the same sampler settings for the whole catalogue, while harder events like these likely need longer sampling.
In a large-scale analysis, such events would be flagged for a rerun with adjusted settings.

For \textsc{flowMC}, a further \countword{\valXphmFlowmcTimeOnlyNFail} events exceed the threshold only in coalescence time.
On these and several other events, a small fraction of the \textsc{flowMC} samples lies at low likelihood far from the peak of the time posterior.
These \countword{\valXphmFlowmcTimeOnlyNFail} events have particularly narrow time posteriors.
In these events, the distant samples make up at most \rndtwo{\valXphmFlowmcTimeOutlierMaxPercent}\% of the posterior samples, but noticeably broaden the estimated density.
Removing them reduces the \ac{JSD} to a few mbits.

Smaller discrepancies remain on \countword{\valXphmNssOtherNFail} events for \ac{NSS}, \countword{\valXphmSmcOtherNFail} for \ac{SMC}, and \countword{\valXphmFlowmcOtherNFail} event for \textsc{flowMC}.
Most concern sky position or coalescence time, and we discuss them in \cref{subsec:posterior-discrepancies}.

\subsection{Evidence comparison}
\label{subsec:evidence-comparison}

\begin{table*}
    \centering
    \renewcommand{\arraystretch}{1.3}
    \setlength{\tabcolsep}{7pt}
    \begin{tabular}{c ccccc}
        \toprule
        & \multicolumn{3}{c}{Speedup over \textsc{Bilby}} & \multicolumn{2}{c}{Ratio to \textsc{Bilby}} \\
        \cmidrule(lr){2-4} \cmidrule(lr){5-6}
        Sampler & Total & \colhead{Per\\evaluation} & \colhead{Per effective\\sample} & \colhead{Likelihood\\evaluations} & \colhead{Effective\\samples} \\
        \midrule
        \samplername{blackjax-ns-aw} & $\cellMainXphmNsAwRuntimeSpeedup$ & $\cellMainXphmNsAwPerEvalSpeedup$ & $\cellMainXphmNsAwEssSpeedup$ & $\cellMainXphmNsAwNLikelihoodRatio$ & $\cellMainXphmNsAwEssRatio$ \\
        \samplername{blackjax-nss} & $\cellMainXphmNssRuntimeSpeedup$ & $\cellMainXphmNssPerEvalSpeedup$ & $\cellMainXphmNssEssSpeedup$ & $\cellMainXphmNssNLikelihoodRatio$ & $\cellMainXphmNssEssRatio$ \\
        \samplername{flowmc} & $\cellMainXphmFlowmcRuntimeSpeedup$ & $\cellMainXphmFlowmcPerEvalSpeedup$ & $\cellMainXphmFlowmcEssSpeedup$ & $\cellMainXphmFlowmcNLikelihoodRatio$ & $\cellMainXphmFlowmcEssRatio$ \\
        \samplername{blackjax-smc} & $\cellMainXphmSmcRuntimeSpeedup$ & $\cellMainXphmSmcPerEvalSpeedup$ & $\cellMainXphmSmcEssSpeedup$ & $\cellMainXphmSmcNLikelihoodRatio$ & $\cellMainXphmSmcEssRatio$ \\
        \bottomrule
    \end{tabular}
    \caption{
        Performance of each sampler relative to the \textsc{Bilby} reference over all \num{150} \textsc{XPHM} events.
        Total speedup is the \textsc{Bilby} sampling time divided by the sampler's sampling time.
        For the \ac{GPU} samplers, the sampling time includes \ac{JIT} compilation.
        The per-evaluation and per-effective-sample speedups are the same ratio for the sampling time per likelihood evaluation and per effective sample, respectively.
        The last two columns give the number of likelihood evaluations and the \ac{ESS} of the sampler divided by those of \textsc{Bilby}.
        For each event, the total speedup equals the per-evaluation speedup divided by the ratio of likelihood evaluations.
        The per-effective-sample speedup is given only for the nested samplers, which estimate the \ac{ESS} in the same way as \textsc{Bilby}.
        The optimistic \ac{ESS} of \ac{SMC} and the conservative \ac{ESS} of \textsc{flowMC} are not comparable with these, as described in \cref{subsec:full-performance-results}.
        All values are medians, with superscripts and subscripts giving the offsets of the upper and lower quartiles from the median, respectively.
        Boldface indicates the best performance for each column.
    }
    \label{tab:results-main}
\end{table*}

We also compare the evidence estimates of NS~AW, \ac{NSS}, and \ac{SMC} with the reference.
\textsc{flowMC} does not provide an evidence estimate, and computing one in post-processing with an estimator such as the learned harmonic mean~\citep{Polanska:2024zpn} is beyond the scope of this work.
For each event, we use one of the five \textsc{Bilby} runs as the reference, with the same sampling seed across the catalogue.
We report each offset as the log evidence of a \ac{GPU} sampler minus that of the reference.
The reference evidence is itself an estimate, so these offsets measure agreement with it rather than absolute accuracy.
\Cref{subsec:evidence-discrepancies} shows the distributions of offsets and reported uncertainties.

NS~AW inherits its acceptance-walk settings from the \textsc{Bilby}--\textsc{dynesty} reference.
Its log-evidence estimates agree closely with the reference, with offsets of $\quantity{\valXphmNsAwLogzOffsetMedian}{\valXphmNsAwLogzOffsetUpper}{\valXphmNsAwLogzOffsetLower}$\footnote{
    Throughout the rest of this paper, a value $x^{+a}_{-b}$ is a median $x$ over events, with upper and lower quartiles $x+a$ and $x-b$. It is computed over all \num{150} events unless stated otherwise.
}, comparable to the reported reference uncertainty of $\quantity{\valBilbyLogzReportedErrMedian}{\valBilbyLogzReportedErrUpper}{\valBilbyLogzReportedErrLower}$.
Because both use the same algorithm, this agreement shows that the \ac{GPU} implementation reproduces the reference.

The \ac{NSS} estimates are lower than the reference for \rndzero{\valXphmNssLogzFracNegative}\% of events, with offsets of $\quantity{\valXphmNssLogzOffsetMedian}{\valXphmNssLogzOffsetUpper}{\valXphmNssLogzOffsetLower}$.
One possible reason for these offsets is an overestimate by the reference and NS~AW rather than an underestimate by \ac{NSS}.
Comparisons with marginalised likelihoods support this hypothesis, since marginalisation changes the sampled parameter space but leaves the evidence unchanged.
With phase marginalisation for \textsc{Pv2}, the reference and NS~AW estimates decrease and nearly match those of \ac{NSS}, which remain largely unchanged.
On the tested \textsc{XPHM} subset, distance marginalisation reduces the typical difference between the reference and \ac{NSS}, although an offset remains.
We also chose one of the events with the largest offsets for a more extensive test.
With longer sampling, its reference estimate moves closer to that of \ac{NSS}.
The \ac{NSS} estimates may therefore be closer to the true evidence, but these comparisons cannot give a definitive answer.
\Cref{subsec:evidence-discrepancies} gives the full comparison.

The \ac{SMC} estimates are also lower than the reference for \rndzero{\valXphmSmcLogzFracNegative}\% of events, with offsets of $\quantity{\valXphmSmcLogzOffsetMedian}{\valXphmSmcLogzOffsetUpper}{\valXphmSmcLogzOffsetLower}$ and as low as $-\rndzero{\valXphmSmcLogzOffsetMinAbs}$.
Many of these offsets are far larger than those of \ac{NSS} and are unlikely to come from the reference, so \ac{SMC} probably underestimates the evidence on these events.
The reported \ac{SMC} uncertainties are also far too small to account for them.
\Cref{subsec:evidence-discrepancies} discusses a possible cause of the underestimate.

Sampler settings for \ac{GW} analyses are often chosen with the posterior in mind, and their effect on the evidence is less well studied.
Ours were likewise chosen for posterior accuracy and computational performance across the catalogue.
Understanding how the settings of both the reference and the \ac{GPU} samplers affect their evidence estimates is left to future work.

\section{Computational performance}
\label{sec:performance}

Having shown in \cref{subsec:posterior-comparison} that the \ac{GPU} samplers largely reproduce the reference posteriors, we now compare their cost with that of the reference.
We begin with the speedups for the main \textsc{XPHM} analysis and then examine them further using all three waveforms and benchmarks of the likelihood alone.

\subsection{Catalogue-scale speedup}
\label{subsec:catalogue-scale-speedup}

\Cref{tab:results-main} summarises the performance of each sampler over all \num{150} \textsc{XPHM} events.
For this comparison, we use the same \textsc{Bilby} runs as for the evidence comparison in \cref{subsec:evidence-comparison}.
The other four \textsc{Bilby} runs of each event have similar sampling times.

For the main \textsc{XPHM} analysis, NS~AW gives the largest total speedup, $\quantity{\valXphmNsAwRuntimeSpeedupMedian}{\valXphmNsAwRuntimeSpeedupUpper}{\valXphmNsAwRuntimeSpeedupLower}$, relative to the \textsc{Bilby} reference.
On \textsc{XPHM}, the other samplers have lower total speedups: $\quantity{\valXphmNssRuntimeSpeedupMedian}{\valXphmNssRuntimeSpeedupUpper}{\valXphmNssRuntimeSpeedupLower}$ for \ac{NSS}, $\quantity{\valXphmFlowmcRuntimeSpeedupMedian}{\valXphmFlowmcRuntimeSpeedupUpper}{\valXphmFlowmcRuntimeSpeedupLower}$ for \textsc{flowMC}, and $\quantity{\valXphmSmcRuntimeSpeedupMedian}{\valXphmSmcRuntimeSpeedupUpper}{\valXphmSmcRuntimeSpeedupLower}$ for \ac{SMC}.

No single measure compares the samplers fairly, as they differ in many respects, such as the number and quality of the samples they return, how these samples are weighted and correlated, and whether they also estimate the evidence.
We therefore validated all samplers against the same criterion in \cref{subsec:posterior-comparison} and compare their total speedups here.
A speedup per effective sample, for example, reflects only the number of effective samples and treats all of them as equally valuable.
The Monte Carlo error of a posterior summary decreases only as the inverse square root of the \ac{ESS}~\citep{brooks2011handbook,Vehtari-ESS,elvira2022rethinking}, and the number of samples needed depends on the event and on how the posterior is used in later analyses~\citep{Essick:2022ojx,Talbot:2023pex}.
For \textsc{flowMC} and \ac{SMC}, the \ac{ESS} is also not fixed by the run, since further samples can be drawn from their trained \acp{NF} at low cost, as discussed in \cref{subsec:full-performance-results}.

The per-effective-sample speedup is more meaningful for NS~AW and \ac{NSS}, which follow the same nested-sampling scheme as \textsc{dynesty} and estimate the \ac{ESS} in the same way.
For these two samplers, it also corrects for a lower resolution than that of the reference.
Although they use the same \num{1000} live points, they replace up to $k=\num{500}$ of them at each update, which reduces their effective number of live points to $k/\ln[\num{1000}/(\num{1000}-k)]$~\citep{NS-AW-GW}, or about \num{720} for $k=\num{500}$.
NS~AW accordingly uses $\quantity{\valXphmNsAwNLikelihoodRatioMedian}{\valXphmNsAwNLikelihoodRatioUpper}{\valXphmNsAwNLikelihoodRatioLower}$ times as many likelihood evaluations as the reference and returns $\quantity{\valXphmNsAwEssRatioMedian}{\valXphmNsAwEssRatioUpper}{\valXphmNsAwEssRatioLower}$ times as many effective samples, close to the expected factor of about \num{0.72}.
Additional NS~AW and \textsc{Bilby} runs with matched effective numbers of live points for a subset of events confirm this, using similar numbers of likelihood evaluations and returning similar numbers of effective samples.
As a result, the per-effective-sample speedup of NS~AW, $\quantity{\valXphmNsAwEssSpeedupMedian}{\valXphmNsAwEssSpeedupUpper}{\valXphmNsAwEssSpeedupLower}$, is lower than its total speedup, and \cref{tab:results-main} lists the corresponding values for \ac{NSS}.

\begin{figure}
    \centering
    \includegraphics[width=\linewidth]{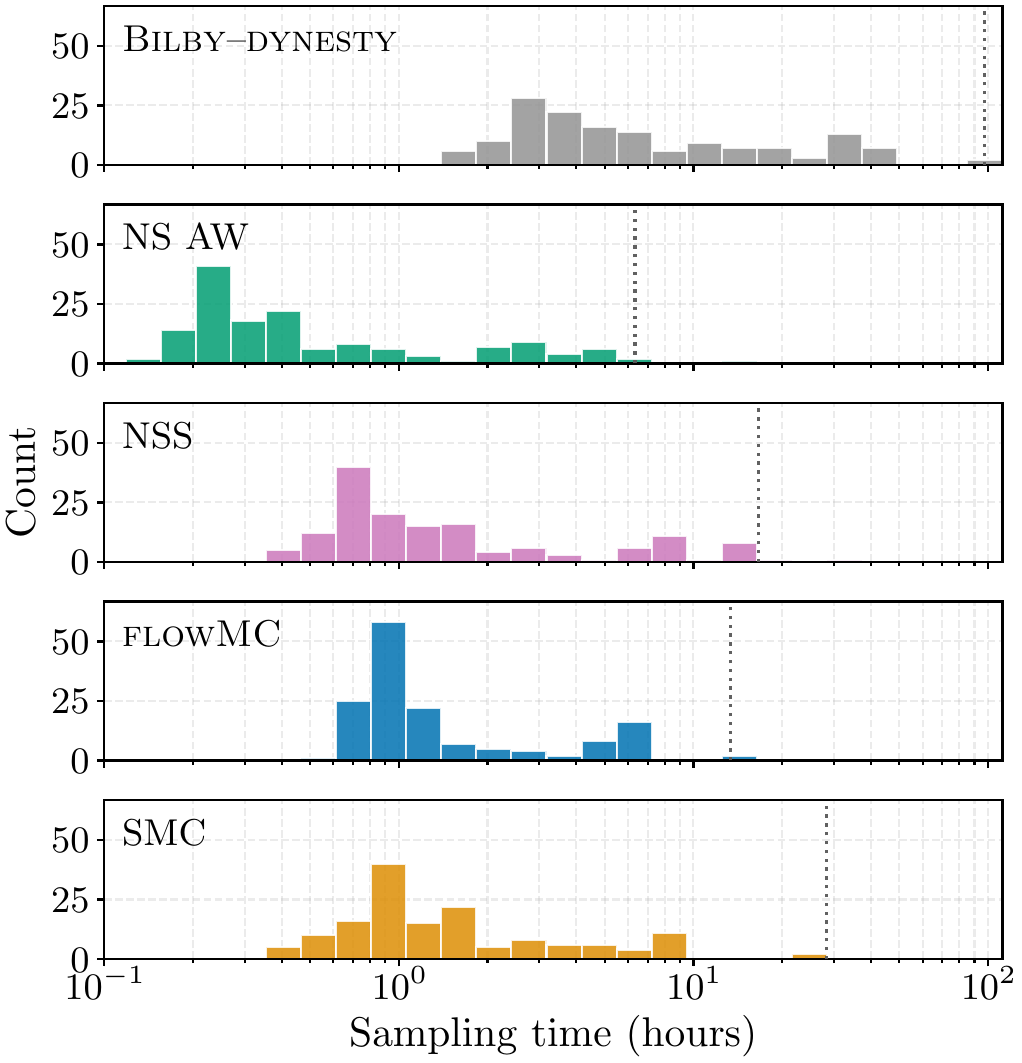}
    \caption{
        Distributions of sampling time over all \num{150} \textsc{XPHM} events for \textsc{Bilby} and each \ac{GPU} sampler, on the hardware described in \cref{sec:catalogue-analysis}.
        For the \ac{GPU} samplers, the sampling time includes \ac{JIT} compilation.
        Dotted lines mark \eventXphmNsAwSlowestName{}, the \textsc{Bilby} run with the longest sampling time in the catalogue.
    }
    \label{fig:wall-time}
\end{figure}

The total speedups translate into large reductions in sampling time.
\Cref{fig:wall-time} shows the distributions of sampling times for \textsc{Bilby} and each \ac{GPU} sampler, without adjusting for differences in effective resolution.
The slowest \textsc{Bilby} run analyses \eventXphmNsAwSlowestName{} (hereafter GW190924), which has the most frequency bins and therefore the most expensive likelihood in the catalogue.
NS~AW reduces its sampling time from over four days (\rndone{\valXphmNsAwSlowestBilbyHours} hours) to \rndone{\valXphmNsAwSlowestSamplerHours} hours.
The largest single-event speedup of NS~AW, a factor of \rndtwo{\valXphmNsAwMaxSpeedupRatio}, is for \eventXphmNsAwMaxSpeedupName, where the sampling time falls from \rndone{\valXphmNsAwMaxSpeedupBilbyHours} to \rndone{\valXphmNsAwMaxSpeedupSamplerHours} hours.

The runtime differences depend on both the number of likelihood evaluations and their average cost.
Keeping the number of evaluations low is particularly important for \ac{CPU}-based sampling, where only a limited number of evaluations are performed in parallel.
On a \ac{GPU}, more evaluations can be offset by a lower average cost per evaluation, since many evaluations can be performed together.
NS~AW combines both advantages, using the fewest likelihood evaluations in our comparison and achieving a large per-evaluation speedup.
\textsc{flowMC} uses slightly more evaluations than the reference and has a smaller per-evaluation speedup.
\Ac{NSS} uses more evaluations than both, again with a smaller per-evaluation speedup.
\Ac{SMC} shows the opposite trade-off, with the largest per-evaluation speedup, $\quantity{\valXphmSmcPerEvalSpeedupMedian}{\valXphmSmcPerEvalSpeedupUpper}{\valXphmSmcPerEvalSpeedupLower}$, but $\quantity{\valXphmSmcNLikelihoodRatioMedian}{\valXphmSmcNLikelihoodRatioUpper}{\valXphmSmcNLikelihoodRatioLower}$ times as many likelihood evaluations as the reference.
It therefore remains a few times slower than NS~AW despite its greater parallelism.
It does return several times as many effective samples as NS~AW, but this reflects its sampler settings and an optimistic \ac{ESS} estimator, as discussed in \cref{subsec:full-performance-results}.

\subsection{Speedup decomposition}
\label{subsec:speedup-decomposition}

We now examine how the samplers perform on \textsc{XPHM}, \textsc{Pv2}, and \textsc{XAS} as likelihood evaluations become cheaper.
The per-evaluation speedup in \cref{tab:results-main} compares the average cost per likelihood evaluation with that of the reference.
Because it is calculated from the full sampling time, it also includes \ac{JIT} compilation and sampler overhead, such as training the \acp{NF} in \textsc{flowMC} and \ac{SMC}.

\begin{figure}
    \centering
    \includegraphics[width=\linewidth]{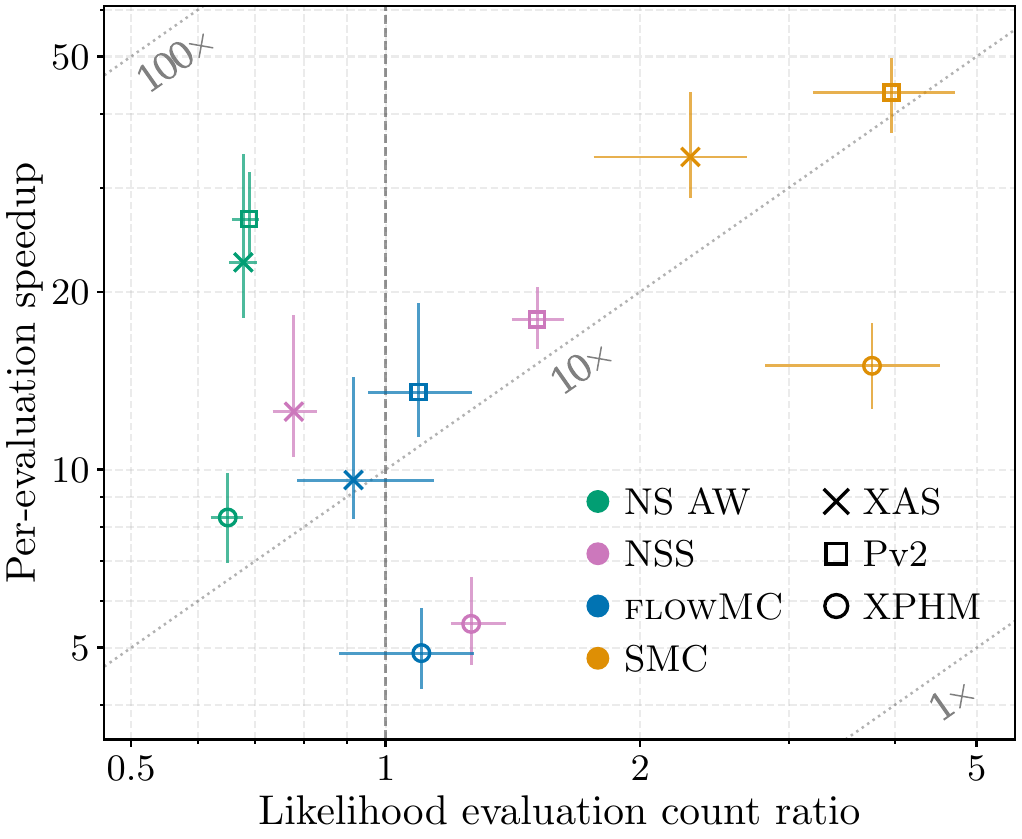}
    \caption{
        Per-evaluation speedup versus the ratio of likelihood evaluations for every sampler on \textsc{XAS}, \textsc{Pv2}, and \textsc{XPHM}, over all \num{150} events.
        The horizontal axis is the number of likelihood evaluations used by the sampler divided by that used by \textsc{Bilby}, and the vertical axis is the \textsc{Bilby} sampling time per likelihood evaluation divided by that of the sampler.
        Markers show medians and bars the interquartile ranges.
        Since the total speedup is the per-evaluation speedup divided by the ratio of likelihood evaluations, the diagonal dotted lines mark constant total speedup, which increases towards the upper left.
        The vertical dashed line marks where the sampler uses as many likelihood evaluations as \textsc{Bilby}.
        Colour and marker shape distinguish the sampler and waveform, respectively.
    }
    \label{fig:speedup-decomposition}
\end{figure}

\Cref{fig:speedup-decomposition} separates the total speedups into the number of likelihood evaluations that the samplers require and the average cost of each evaluation.
Moving from \textsc{XPHM} to the cheaper \textsc{Pv2} and \textsc{XAS} waveforms raises the per-evaluation speedup of every sampler by a factor of about two to three.
This suggests that the cost of the \textsc{XPHM} likelihood limits the speedup of all four samplers.

Across all three waveforms, NS~AW again has the largest total speedup, combining the fewest likelihood evaluations with a high per-evaluation speedup.
\Ac{SMC} is the most parallel sampler, evaluating the likelihood in batches of up to \num{5000} points, compared with up to \num{500} for NS~AW.
However, this factor of ten in batch size does not translate into a similar factor in per-evaluation speedup, which is less than twice as large for \ac{SMC} as for NS~AW.
To explain why larger batches give such a modest gain per evaluation, we examine how likelihood throughput scales with batch size.

\subsection{Likelihood throughput}
\label{subsec:likelihood-throughput}

To isolate the likelihood from the samplers, we benchmark the \textsc{XAS}, \textsc{Pv2}, and \textsc{XPHM} likelihoods on their own and measure their throughput as a function of batch size.
Throughput is the number of likelihood evaluations completed per second, so it depends only on the likelihood configuration and the hardware.
The cost of a likelihood evaluation grows with the number of frequency bins, $N_\mathrm{freq}$, which is set by the duration and frequency range of the analysed data.
For each likelihood, we therefore use the three events with the lowest, median, and highest $N_\mathrm{freq}$.
These are \benchEventLowName{} (hereafter GW190521, $N_\mathrm{freq}=\num{\valBenchLowNFreq}$), \benchEventMedianName{} (hereafter GW150914, $N_\mathrm{freq}=\num{\valBenchMedianNFreq}$), and GW190924 ($N_\mathrm{freq}=\num{\valBenchHighNFreq}$), respectively.
The throughput can vary between nearby batch sizes, so we report the fastest of them, as described in \cref{subsec:batch-size-tuning}.

\begin{figure}
    \centering
    \includegraphics[width=\linewidth]{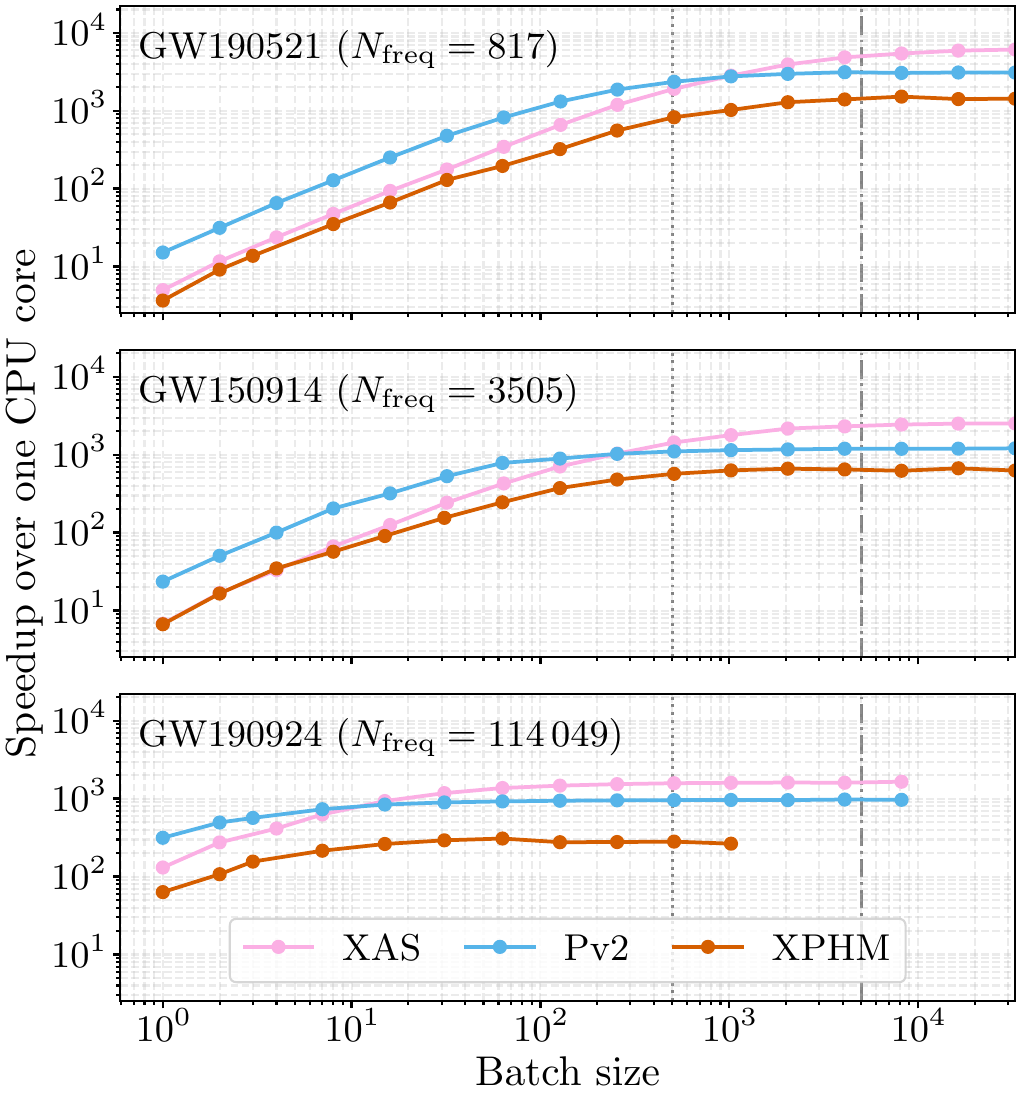}
    \caption{
        Batch-size scaling of likelihood-evaluation throughput on the \ac{GPU}, expressed as the speedup over one \ac{CPU} core evaluating the same likelihood for the same event and waveform.
        Each panel shows one representative event, from the lowest (top) to the highest (bottom) number of frequency bins $N_\mathrm{freq}$, and colour indicates the waveform.
        The dotted and dash-dotted vertical lines mark the target batch sizes used by the nested samplers (\num{500}) and \ac{SMC} (\num{5000}), respectively.
        In the bottom panel, each line ends at the largest batch size that fits in \ac{GPU} memory.
    }
    \label{fig:batch-likelihood}
\end{figure}

\Cref{fig:batch-likelihood} shows the results as a speedup over the same likelihood on a single \ac{CPU} core.
For the \ac{CPU} reference, we use the mean likelihood-evaluation time measured by \textsc{Bilby} before sampling.
For the lowest-$N_\mathrm{freq}$ \textsc{XAS} likelihood, the speedup reaches about \rndsig{\valBenchXasLowCpuPeakSpeedup} at its peak.
The \textsc{XPHM} likelihood for the same event peaks at about \rndsig{\valBenchXphmLowCpuPeakSpeedup}.
For the highest-$N_\mathrm{freq}$ \textsc{XPHM} likelihood, the speedup grows only from about \rndsig{\valBenchXphmHighCpuSpeedupSingle} for a single evaluation to a peak of about \rndsig{\valBenchXphmHighCpuPeakSpeedup}.

Two separate effects limit the throughput growth.
First, the growth slows and eventually stops once a batch provides enough parallel work to make full use of the \ac{GPU}.
Each evaluation is already parallelised over its frequency bins, so this saturation occurs at smaller batch sizes for events with more bins.
The throughput of the highest-$N_\mathrm{freq}$ \textsc{XPHM} likelihood barely grows beyond a batch size of \num{\valBenchXphmHighSaturationBatch}.
Second, \ac{GPU} memory sets a hard limit.
Each \textsc{XPHM} evaluation needs more memory than a \textsc{Pv2} or \textsc{XAS} evaluation, so for the highest-$N_\mathrm{freq}$ event the largest batch size tested that fits in memory is \num{\valBenchXphmHighMaxBatch} for \textsc{XPHM}, compared with \num{\valBenchXasPvTwoHighMaxBatch} for \textsc{Pv2} and \textsc{XAS}.

Throughput saturation also explains why the per-evaluation speedup of \ac{SMC} is less than twice that of NS~AW in \cref{fig:speedup-decomposition}.
For the median-$N_\mathrm{freq}$ event, the throughput of all three likelihoods grows by a factor of tens to hundreds from a single evaluation to a batch of \num{500}, as used by the nested samplers, but less than doubles from \num{500} to \num{5000}, as used by \ac{SMC}.
For typical events, most of the gain from batching is already reached at a few hundred points, so a sampler cannot make up for a much larger number of likelihood evaluations by evaluating more of them together.
For the most expensive \textsc{XPHM} events, memory also caps the batch size.
Neither limit is intrinsic to population-based sampling.
Both reflect the cost of the likelihood relative to the resources of the \ac{GPU}.
The highest throughput in these benchmarks gives a reference for evaluating sampler efficiency.

\subsection{Sampler efficiency}
\label{subsec:sampler-efficiency}

\begin{figure}
    \centering
    \includegraphics[width=\linewidth]{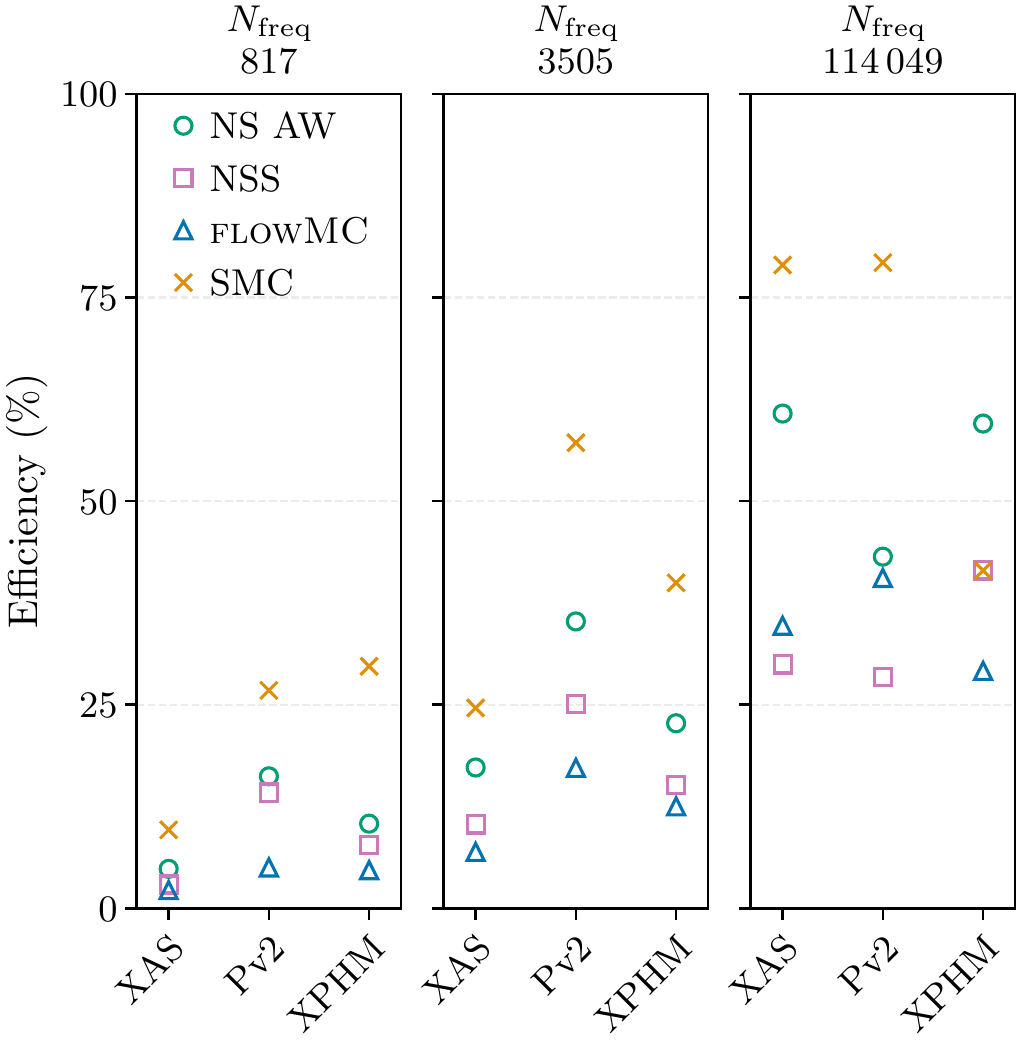}
    \caption{
        Efficiency of each sampler, defined as its rate of likelihood evaluations during sampling as a percentage of the highest throughput that the likelihood reaches on its own.
        From left to right, the panels show the representative events of \cref{fig:batch-likelihood} with the lowest, median, and highest number of frequency bins $N_\mathrm{freq}$.
        The horizontal axis of each panel shows the waveform.
        Colour and marker shape identify the sampler.
        Values close to \SI{100}{\percent} indicate that a sampler evaluates the likelihood close to its highest throughput and spends little time on other tasks.
    }
    \label{fig:sampler-efficiency}
\end{figure}

For each representative event, we define the efficiency of a sampler as the shortest benchmark time per likelihood evaluation among all batch sizes divided by the sampler's mean sampling time per evaluation.
An efficiency of \SI{100}{\percent} means that the sampler evaluates the likelihood at its highest throughput and spends no time on other tasks.
\Cref{fig:sampler-efficiency} shows this efficiency for each sampler and waveform.

For the lowest- and median-$N_\mathrm{freq}$ events, the efficiencies range from \rndzero{\valEfficiencyTypicalMin}\% to \rndzero{\valEfficiencyTypicalMax}\%.
Two factors lower these values.
The samplers do not always evaluate the likelihood at the batch size with the highest throughput, and they spend part of their sampling time outside the likelihood on tasks such as \ac{JIT} compilation and \ac{NF} training.
To separate the two, we also divide the rate of likelihood evaluations of each sampler by the throughput of the likelihood at the batch sizes that the sampler uses.
We call this ratio the likelihood share.
Because it compares the sampler and the likelihood at the same batch sizes, only the time outside the likelihood lowers it.
The likelihood share is below one half in most cases, as shown in \cref{subsec:efficiency-loss}.
The time outside the likelihood is the larger factor for every sampler with \textsc{XAS} and \textsc{Pv2}, while for \textsc{XPHM} the batch size is the larger factor for NS~AW and \ac{SMC}.

Across the three representative events, the efficiency of every sampler increases with $N_\mathrm{freq}$ as likelihood evaluation becomes more expensive relative to other sampler operations.
For the highest-$N_\mathrm{freq}$ event, the efficiencies range from \rndzero{\valEfficiencyHighMin}\% to \rndzero{\valEfficiencyHighMax}\%.
The likelihood share of \ac{SMC} on this event is close to \SI{100}{\percent}, so its efficiency is set by the likelihood throughput at the batch size it uses.

\section{Discussion}
\label{sec:discussion}

With the accuracy and performance results of \cref{sec:accuracy,sec:performance}, we now discuss their implications and consider the limitations of this study.
We also outline directions for future work.

\subsection{Accuracy at catalogue scale}
\label{subsec:catalogue-scale-accuracy}

The comparisons in \cref{sec:accuracy} show that \ac{GPU} samplers can produce accurate posteriors and evidence estimates across a catalogue of real events.
NS~AW agrees with the reference posteriors on every event and closely reproduces the evidence estimates, as expected from the shared sampling algorithm.
The other three samplers also agree with the reference posteriors on most events, and some of their differences from the reference suggest that the \ac{GPU} samplers can give more accurate results.
On GW231123, \ac{NSS} and \ac{SMC} find a mode with higher likelihood than the one favoured by the main reference runs.
Our tests of the reference evidence also suggest that the lower estimates from \ac{NSS} are closer to the true values.

We obtain these results with one configuration per sampler for all events.
This suggests that, with modest per-event tuning, \textsc{Jim} can perform reliable \ac{PE} across a full catalogue.

\subsection{Resources for catalogue analyses}
\label{subsec:catalogue-resources}

Whether \acp{GPU} or \acp{CPU} finish a catalogue analysis sooner depends on how many of each are available.
\Cref{tab:catalogue-walltime} uses the sampling times of \cref{fig:wall-time} to give the number of \ac{CPU} cores or H100 \acp{GPU} needed to analyse all \num{150} \textsc{XPHM} events within a given wall time.
With few resources, the wall time is set by the total sampling time, so one H100 running NS~AW completes the catalogue about as fast as \num[round-precision=2,round-mode=figures]{\valWalltimeCoresPerGpuNsAw} \ac{CPU} cores with \textsc{Bilby}.
As resources grow, the wall time approaches the sampling time of the slowest event, which is \rndzero{\valWalltimeShortestBilbyHours} hours for \textsc{Bilby} and \rndzero{\valWalltimeShortestNsAwHours} hours for NS~AW.
These numbers hold only for the hardware of \cref{sec:catalogue-analysis} and for \num{\valWalltimeBilbyCoresPerRun} cores per \textsc{Bilby} run.
Using more cores per run would shorten the slowest \textsc{Bilby} runs, but even in the ideal case of \cref{tab:catalogue-walltime}, the number of cores needed would hardly change.
The table assumes that the sampling times are known in advance, so that the runs can be started longest first.
This order keeps the wall time close to the shortest possible~\citep{doi:10.1137/0117039}.
For \ac{GW} \ac{PE}, the sampling time of an event can be estimated beforehand, for example from the number of frequency bins.

\begin{table}
    \centering
    \setlength{\tabcolsep}{4.5pt}
    \begin{tabular}{r c@{~}c cccc}
        \toprule
        \multicolumn{1}{c}{Target} & \multicolumn{2}{c}{\ac{CPU} cores} & \multicolumn{4}{c}{H100 \acp{GPU}} \\
        \cmidrule(lr){2-3} \cmidrule(lr){4-7}
        \multicolumn{1}{c}{wall time} & \multicolumn{2}{c}{\textsc{Bilby}} & \samplername{blackjax-ns-aw} & \samplername{blackjax-nss} & \samplername{flowmc} & \samplername{blackjax-smc} \\
        \midrule
        \valWalltimeTwoWeeksLabel & \cellWalltimeTwoWeeksBilby & (\cellWalltimeTwoWeeksBilbyIdeal) & \cellWalltimeTwoWeeksNsAw & \cellWalltimeTwoWeeksNss & \cellWalltimeTwoWeeksFlowmc & \cellWalltimeTwoWeeksSmc \\
        \valWalltimeOneWeekLabel & \cellWalltimeOneWeekBilby & (\cellWalltimeOneWeekBilbyIdeal) & \cellWalltimeOneWeekNsAw & \cellWalltimeOneWeekNss & \cellWalltimeOneWeekFlowmc & \cellWalltimeOneWeekSmc \\
        \valWalltimeHundredHoursLabel & \cellWalltimeHundredHoursBilby & (\cellWalltimeHundredHoursBilbyIdeal) & \cellWalltimeHundredHoursNsAw & \cellWalltimeHundredHoursNss & \cellWalltimeHundredHoursFlowmc & \cellWalltimeHundredHoursSmc \\
        \valWalltimeFortyEightHoursLabel & \cellWalltimeFortyEightHoursBilby & (\cellWalltimeFortyEightHoursBilbyIdeal) & \cellWalltimeFortyEightHoursNsAw & \cellWalltimeFortyEightHoursNss & \cellWalltimeFortyEightHoursFlowmc & \cellWalltimeFortyEightHoursSmc \\
        \valWalltimeThirtySixHoursLabel & \cellWalltimeThirtySixHoursBilby & (\cellWalltimeThirtySixHoursBilbyIdeal) & \cellWalltimeThirtySixHoursNsAw & \cellWalltimeThirtySixHoursNss & \cellWalltimeThirtySixHoursFlowmc & \cellWalltimeThirtySixHoursSmc \\
        \valWalltimeTwentyFourHoursLabel & \cellWalltimeTwentyFourHoursBilby & (\cellWalltimeTwentyFourHoursBilbyIdeal) & \cellWalltimeTwentyFourHoursNsAw & \cellWalltimeTwentyFourHoursNss & \cellWalltimeTwentyFourHoursFlowmc & \cellWalltimeTwentyFourHoursSmc \\
        \valWalltimeFifteenHoursLabel & \cellWalltimeFifteenHoursBilby & (\cellWalltimeFifteenHoursBilbyIdeal) & \cellWalltimeFifteenHoursNsAw & \cellWalltimeFifteenHoursNss & \cellWalltimeFifteenHoursFlowmc & \cellWalltimeFifteenHoursSmc \\
        \bottomrule
    \end{tabular}
    \caption{
        Number of \ac{CPU} cores or H100 \acp{GPU} needed to analyse all \num{150} \textsc{XPHM} events within a given wall time.
        Each \textsc{Bilby} run uses \num{\valWalltimeBilbyCoresPerRun} cores and each \ac{GPU}-sampler run one \ac{GPU}.
        Runs are started longest first on whichever resources become free.
        The wall times include only the sampling times of \cref{fig:wall-time}.
        Dashes mark wall times shorter than the sampling time of the slowest event.
        Numbers in parentheses give the ideal case for \textsc{Bilby}, in which every run can use any number of cores without losing efficiency.
        The cores needed are then the total core-hours divided by the wall time.
    }
    \label{tab:catalogue-walltime}
\end{table}

\subsection{Implications for sampler design}
\label{subsec:sampler-design}

Our performance results show that the speed of a \ac{GPU} sampler depends on both the number of likelihood evaluations and their average cost.
NS~AW is faster than \ac{SMC} on every waveform, because \ac{SMC} needs several times as many evaluations despite its higher per-evaluation speedup.
A higher per-evaluation speedup could in principle make up for more evaluations.
This depends on how much cheaper each evaluation can become, either through larger batches or through less overhead.

Larger batches make each evaluation cheaper only until the likelihood throughput saturates, as shown in \cref{fig:batch-likelihood}.
As a result, the ten times larger batches of \ac{SMC} give less than twice the per-evaluation speedup of NS~AW.
In our samplers, the batch size follows from settings like the number of particles, live points, or chains.
Increasing them can improve accuracy and reduce the need for per-event tuning at the cost of more likelihood evaluations.
The \ac{GPU} absorbs part of this cost only up to saturation, beyond which each extra evaluation takes as long as the others.
These settings therefore have to balance accuracy, sampling time, and per-event tuning effort.
Future samplers that decouple the batch size from these settings could utilise the \ac{GPU} more efficiently by using the optimal batch size.

Less overhead is the second way to lower the average cost per evaluation.
Besides evaluating the likelihood, a sampler spends time on tasks such as compilation and \ac{NF} training, and loses time to load imbalance within batches.
For the cheaper likelihoods, this overhead takes most of the sampling time, as shown in \cref{subsec:efficiency-loss}.
The overhead is also relevant for expensive likelihoods, as they can be made cheaper with the approximations discussed in \cref{sec:introduction}.
Much of this overhead comes from the implementation rather than from the sampling algorithm.
Future samplers could reduce it by using the \ac{CPU} and \ac{GPU} simultaneously, compiling the sampler end to end, and performing other tasks asynchronously alongside likelihood evaluations.

\subsection{Likelihood and hardware improvements}
\label{subsec:likelihood-hardware}

Beyond the sampler design, the likelihood approximations and marginalisation methods discussed in \cref{sec:introduction} could also shorten the sampling time.
In the main comparison, both pipelines evaluate the full likelihood and also sample the luminosity distance, which the \ac{LVK} analyses marginalise over~\citep{GWTC-4-methods}.
This tests the \ac{GPU} samplers on the full inference problem and keeps approximation errors and differences in the marginalisation out of the accuracy comparison.

Single precision for selected parts of the waveform and likelihood calculations could also reduce the sampling time and \ac{GPU} memory use~\citep{NS-AW-GW}.
We leave tests of which calculations can use single precision without compromising posterior or evidence accuracy to future work.

Multiple \acp{GPU} could further reduce the analysis time by distributing the computation across devices.
The gains depend on how the work is divided, the memory required on each device, and the cost of communication.
Recent work on \ac{BNS} inference has demonstrated speedups from multi-device execution~\citep{SwiG}.
Extending these tests to \textsc{XPHM} would show how the gains depend on waveform cost.

\subsection{Limitations}
\label{subsec:limitations}

Several limitations affect the interpretation and scope of our comparison.

\paragraph{Likelihood implementation differences.}
The waveform implementations used by the \ac{GPU} and reference pipelines differ in two ways.
The \textsc{ripple} implementation of \textsc{IMRPhenomXPHM} used in this work always evaluates the \ac{MSA} solution for the precession angles~\citep{ripple-v2}, whereas the \textsc{LALSuite} implementation underlying the \textsc{Bilby} reference uses \ac{MSA} by default but can fall back to the \ac{NNLO} post-Newtonian approximation in some parts of the parameter space~\citep{IMRPhenomXPHM}.
The \textsc{LALSuite} implementation also uses waveform multibanding by default, evaluating parts of the waveform on a coarser frequency grid and interpolating them~\citep{IMRPhenomXPHM}, while \textsc{ripple} evaluates the full frequency grid.
The agreement of NS~AW with the reference on every event suggests that neither difference has a significant effect on the posteriors we compare.
The main effect of multibanding is therefore on cost, as it makes the \ac{CPU} reference relatively cheaper for \textsc{XPHM} and lowers the per-evaluation speedups that we report for it.

\paragraph{Analysis settings.}
\textsc{Jim} cannot yet account for uncertainty in the detector strain calibration, so we omit it from the \textsc{Bilby} reference analyses for consistency.
The reported sampling times therefore exclude the cost of accounting for these uncertainties in either pipeline.
We also use a fixed configuration for each sampler across the catalogue, tuned to balance speed and posterior agreement.
The results describe the performance of these shared settings rather than the best achievable for each event or for the catalogue as a whole.

\paragraph{Comparison metrics.}
Our posterior validation relies on the one-dimensional marginal \acp{JSD} of the sampled parameters.
These provide a practical diagnostic at catalogue scale, but they can miss discrepancies that appear only in the correlations between parameters.
The estimated \ac{JSD} also depends on the density estimator and can be sensitive to a few distant samples, as in the \textsc{flowMC} coalescence-time comparisons of \cref{subsec:posterior-comparison}.
Our comparison of effective sample sizes is limited in a different way, because the estimator depends on the form of each sampler's output.
We use the Kish \ac{ESS} for the weighted samples of the nested samplers and \ac{SMC}, and the more conservative bulk \ac{ESS} for the chains of \textsc{flowMC}.
The Kish \ac{ESS} is also likely to be optimistic for \ac{SMC}, so the ratios of effective samples in \cref{tab:results-main} are directly comparable only among the nested samplers, as \cref{subsec:full-performance-results} explains.
The evidence comparison is limited by its reference, which is itself an estimate and may be biased, as discussed in \cref{subsec:evidence-discrepancies}.

\paragraph{Hardware.}
Our speedups compare a single NVIDIA H100 \ac{GPU} with \num{94}~GB of device memory against \num{24} cores of an AMD EPYC 9654 \ac{CPU}.
Their absolute values are specific to this setup and would change with other hardware, for example another \ac{GPU} or \ac{CPU} model, more or less \ac{GPU} memory, or a different number of \ac{CPU} cores.
On other \acp{GPU}, the batch size at which the likelihood throughput saturates and the largest batch that fits in memory would also differ.

\paragraph{Scope of the comparison.}
The comparison is representative rather than exhaustive.
The four configurations span nested sampling, \ac{SMC}, and \ac{NF}-enhanced \ac{MCMC}.
Other methods may balance likelihood count and parallelism differently.
For example, blocked-Gibbs updates can separate parameters according to whether they require a new waveform evaluation, allowing some updates to reuse the waveform~\citep{SwiG}.

We restrict the comparison to \ac{BBH} signals from \ac{GWTC-4.0}.
Extending it to \ac{BNS} and \ac{NSBH} signals would test the samplers with different waveform models and analysis configurations.
The fifth gravitational-wave transient catalogue has since been released~\citep{GWTC-5-catalogue}, but repeating the analyses for the additional events would require further computational resources.
The \num{150} events studied here already reveal systematic trends across waveform models and sampling algorithms, and extending the comparison to later catalogues would test how broadly these trends hold.

\section{Conclusions}
\label{sec:conclusions}

We analysed \num{150} real \ac{BBH} events from \ac{GWTC-4.0} with four \ac{GPU}-native samplers in \textsc{Jim} and compared every result with \textsc{Bilby}--\textsc{dynesty}.
The fastest sampler is NS~AW, a parallelised version of the \textsc{Bilby}--\textsc{dynesty} nested sampler.
It agrees with the reference on every event and completes the main \textsc{XPHM} analyses $\quantity{\valXphmNsAwRuntimeSpeedupMedian}{\valXphmNsAwRuntimeSpeedupUpper}{\valXphmNsAwRuntimeSpeedupLower}$ times faster on one H100 \ac{GPU} than \textsc{Bilby} on \num{24} \ac{CPU} cores, or $\quantity{\valXphmNsAwEssSpeedupMedian}{\valXphmNsAwEssSpeedupUpper}{\valXphmNsAwEssSpeedupLower}$ times faster per effective posterior sample.
For the event with the longest reference sampling time, NS~AW takes \rndone{\valXphmNsAwSlowestSamplerHours} hours, compared with \rndone{\valXphmNsAwSlowestBilbyHours} hours for the reference.
The other three samplers are also faster than the reference and agree with it on most events.
These results show that \ac{GPU}-native sampling can already analyse a real catalogue considerably faster than a standard pipeline and with consistent results.

Our results also show what limits the speedups.
For typical events, most of the gain from batching the likelihood is already reached at a few hundred points, so evaluating more points together cannot make up for a much larger number of likelihood evaluations.
In our samplers, the batch size is tied to settings that control accuracy, such as the number of particles or live points.
For the cheaper likelihoods, most of the sampling time is also spent outside the likelihood.
Future samplers would therefore benefit from decoupling the batch size from accuracy and from overlapping likelihood evaluations with other tasks.
Designing samplers around these limits, without compromising the results or requiring per-event tuning, would bring \ac{GPU}-native samplers closer to routine use in catalogue analyses.

Faster \ac{PE} also benefits a wide range of \ac{GW} science.
Many downstream studies require repeated \ac{PE} under different models or hypotheses, including tests of general relativity~\citep{GWTC-4-TGR-1,GWTC-4-TGR-2,GWTC-4-TGR-3,GWTC-5-TGR}, \ac{GW} lensing analyses~\citep{GWTC-4-lensing}, and studies of waveform systematics~\citep{GWTC-1-waveform-systematics,GWTC-4-waveform-systematics}.
The speedups from \ac{GPU}-native sampling could allow more events to be studied with more complete physical models.

Such speedups will matter even more in the \ac{XG} era, which will bring orders of magnitude more detections, together with new challenges for \ac{PE}.
Signals will remain in the detector band for longer, many will overlap in time, and the loudest will require more accurate and expensive waveform models~\citep{ET-BlueBook}.
These demands will raise the cost of \ac{PE} beyond what current pipelines can handle~\citep{ET-costs}, and \ac{GPU}-native sampling is a promising way to close this gap.

With this work, \ac{GPU}-native \ac{PE} moves from proof of concept to a validated tool for analysing a real catalogue.
Further development will enable more extensive studies of the rapidly growing catalogue and let us address questions that would otherwise be too costly to investigate.
\Ac{GPU}-native sampling could then become the next standard for \ac{PE} and help current and future observatories reach their full scientific potential.

\section*{Acknowledgements}

We thank Zipeng Wang for contributions in the development of the \textsc{IMRPhenomPv2} waveform model and Sumit Kumar for valuable discussions.

T.C.K.N. acknowledges support by the research programme of the Netherlands Organisation for Scientific Research (NWO).
R.C. and J.J. are supported by the Royal Observatory of Belgium.
R.C. is supported by Fonds Wetenschappelijk Onderzoek (FWO) research project G0A5E24N, and FWO International Research Infrastructure (IRI) project I000725N.
T.W., H.N., and C.V.D.B. are supported by the research programme of the Netherlands Organisation for Scientific Research (NWO) through grant number OCENW.XL21.XL21.038.
S.H.W.L.~and C.W.~acknowledge support by grants from the Research Grants Council of Hong Kong (Project Nos.~CUHK 14304622 and 14307923).
I.C.F.W. is supported by FWO International Research Infrastructure (IRI) projects I002123N and I000725N.
J.A. is supported by a fellowship from the Kavli Foundation.
F.G. acknowledges funding from the European Union's Horizon Europe research and innovation programme under the Marie Sk{\l}odowska-Curie Grant Agreement Nos.~101151301 and 101270420.
P.T.H.P. is supported by the research programme of the Netherlands Organisation for Scientific Research (NWO) under grant number VI.Veni.232.021.
J.J. acknowledges support from the Fonds de la Recherche Scientifique (FNRS).

This work used the Dutch national e-infrastructure with the support of the SURF Cooperative using grant nos.~EINF-14622, EINF-15686, EINF-18499, and EINF-19565.

This research has made use of data or software obtained from the Gravitational Wave Open Science Center (gwosc.org), a service of the LIGO Scientific Collaboration, the Virgo Collaboration, and KAGRA. This material is based upon work supported by NSF's LIGO Laboratory which is a major facility fully funded by the National Science Foundation, as well as the Science and Technology Facilities Council (STFC) of the United Kingdom, the Max-Planck-Society (MPS), and the State of Niedersachsen/Germany for support of the construction of Advanced LIGO and construction and operation of the GEO600 detector. Additional support for Advanced LIGO was provided by the Australian Research Council. Virgo is funded, through the European Gravitational Observatory (EGO), by the French Centre National de Recherche Scientifique (CNRS), the Italian Istituto Nazionale di Fisica Nucleare (INFN), and the Dutch Nikhef, with contributions by institutions from Belgium, Germany, Greece, Hungary, Ireland, Japan, Monaco, Poland, Portugal, and Spain. KAGRA is supported by Ministry of Education, Culture, Sports, Science and Technology (MEXT), Japan Society for the Promotion of Science (JSPS) in Japan; National Research Foundation (NRF) and Ministry of Science and ICT (MSIT) in Korea; Academia Sinica (AS) and National Science and Technology Council (NSTC) in Taiwan.

\section*{AI Use Disclosure}

GitHub Copilot, Claude Code, and Codex with Claude (Anthropic) and GPT (OpenAI) models were used in the development of the analysis code and in the process of preparing this manuscript.
The models were the latest versions available at the time of use.
All generated outputs were carefully reviewed and verified by the authors.

\appendix
\crefalias{section}{appendix}
\crefalias{subsection}{appendix}

\section{Analysis details}
\label{app:analysis-details}

\subsection{Events and data}
\label{subsec:events-data}

We start with all \num{154} candidate \ac{BBH} events included in \citet{GWTC-3-RnP} and \citet{GWTC-4-RnP}.
We exclude GW190814\_211039 because its classification as a \ac{BBH} is uncertain~\citep{GWTC-3-RnP}.
For GW170729\_185629 and GW170809\_082821, the public \ac{PE} releases do not include the Virgo \acp{PSD}~\citep{GWTC-2p1-catalogue-Zenodo}, so we omit both events to keep our analyses reproducible with public data.
We also exclude GW190720\_000836 because the public Virgo strain data do not cover the beginning of the required analysis segment~\citep{GWTC-2p1-catalogue-Zenodo,O3-open-data}.
This leaves \num{150} events.

We obtain strain data from the \ac{GWOSC}~\citep{O1O2-open-data,O3-open-data,O4a-open-data}.
For \num{\valDeglitchedNEvents} events, we use the same publicly available glitch-subtracted strain data as the corresponding \ac{LVK} analyses~\citep{GWTC-2p1-catalogue-Zenodo-glitch,GWTC-3-catalogue-Zenodo-glitch,GWTC-4-catalogue-Zenodo-glitch}.

\subsection{Analysis settings}
\label{subsec:analysis-settings}

We construct the reference configurations from the public \ac{LVK} \ac{PE} releases~\citep{GWTC-2p1-catalogue-Zenodo,GWTC-3-catalogue-Zenodo,GWTC-4-catalogue-Zenodo}.
Each configuration keeps the detector network, \acp{PSD}, analysis duration, frequency settings, sky and time coordinates, and mass and distance prior bounds of the corresponding \ac{LVK} analysis.
As described in \cref{sec:catalogue-analysis}, the main analyses omit uncertainty in the detector strain calibration, sample all \num{15} parameters directly, and keep runs with different sampling seeds independent instead of combining them.
Phase marginalisation is used for the additional \textsc{Pv2} (PM) configuration, and distance marginalisation for the additional \textsc{XPHM} reference analyses in \cref{app:accuracy-details}.

For each event, the \ac{GPU} analysis loads the conditioned frequency-domain strain and \acp{PSD} saved by the \textsc{Bilby} reference run.
It also matches the detector network, waveform model, frequency settings, physical priors, and parameterisation of the \textsc{Bilby} configuration.
The parameterisation keeps any detector-frame time or sky-position coordinates of that configuration.
Internally, some samplers use different coordinates.
For example, NS~AW samples in a unit hypercube, while \ac{SMC} maps non-periodic parameters onto the real line.
These transformations preserve the physical priors and the target posterior, including correlations between the parameters.

\subsection{Sampler settings}
\label{subsec:sampler-settings}

We use the same configuration for each sampler across the catalogue, adjusting batch sizes when needed to fit within \ac{GPU} memory.
The full configurations and result files are provided in the accompanying data release~\citep{data-release}.

The \textsc{Bilby}--\textsc{dynesty} reference uses \num{1000} live points and the \texttt{acceptance-walk} sampling method, targeting \num{60} accepted moves per replacement with a cap of \num{5000} attempted steps per walk, a termination condition of $\Delta \ln \mathcal{Z} < 0.1$, and \num{24} workers.
NS~AW uses the same \num{1000} live points, target of \num{60} accepted moves, \num{5000}-step cap, and termination condition, with the common walk length adapted between batches as described in \cref{subsec:ns-aw}.
\Ac{NSS} also uses \num{1000} live points and the same termination condition, with \num{20} slice-sampling steps per parameter dimension.
Because both replace live points in batches, their effective resolution is lower than that of the reference, as discussed in \cref{subsec:catalogue-scale-speedup}.

\textsc{flowMC} uses \num{1000} chains, with \num{100} local steps and \num{1000} global steps per loop.
Each training loop includes \num{20} epochs of \ac{NF} training.
Training is limited to \num{20} loops, with early stopping as described in \cref{subsec:flowmc}, followed by \num{10} production loops.

\Ac{SMC} uses \num{5000} particles and a target persistent \ac{ESS} of \num{15000}.
For its \ac{NF}, it reuses the rational-quadratic spline coupling flow implemented in \textsc{flowMC}~\citep{flowMC}.
The \ac{NF} is trained from scratch at each tempering step instead of continuing from the previous step as in \textsc{pocoMC}.
The \ac{MCMC} moves use a \ac{tpCN} kernel~\citep{t-pCN} and stop once the mean log density no longer improves, or after at most \num{100} steps per parameter dimension.

We adjust batch sizes where needed to fit within \ac{GPU} memory.
NS~AW and \ac{NSS} normally evaluate the likelihood in batches of \num{500} points when generating replacement live points.
For \num{\valXphmNestedReducedBatchNEvents} \textsc{XPHM} events, we reduce this batch size while retaining \num{1000} live points.
\Ac{SMC} evaluates the likelihood for its \num{5000} particles in smaller batches for \num{\valXphmSmcReducedBatchNEvents} \textsc{XPHM} events and \countword{\valOtherSmcReducedBatchNEvents} events in each other configuration.
\textsc{flowMC} processes local updates of its \num{1000} chains in smaller batches for \num{\valFlowmcReducedChainBatchNEvents} events in each configuration.
Likelihood evaluations for its global proposals are also split into batches for every event.

\section{Accuracy details}
\label{app:accuracy-details}

\subsection{Reference variability}
\label{subsec:reference-variability}

\begin{figure}
    \centering
    \includegraphics[width=\linewidth]{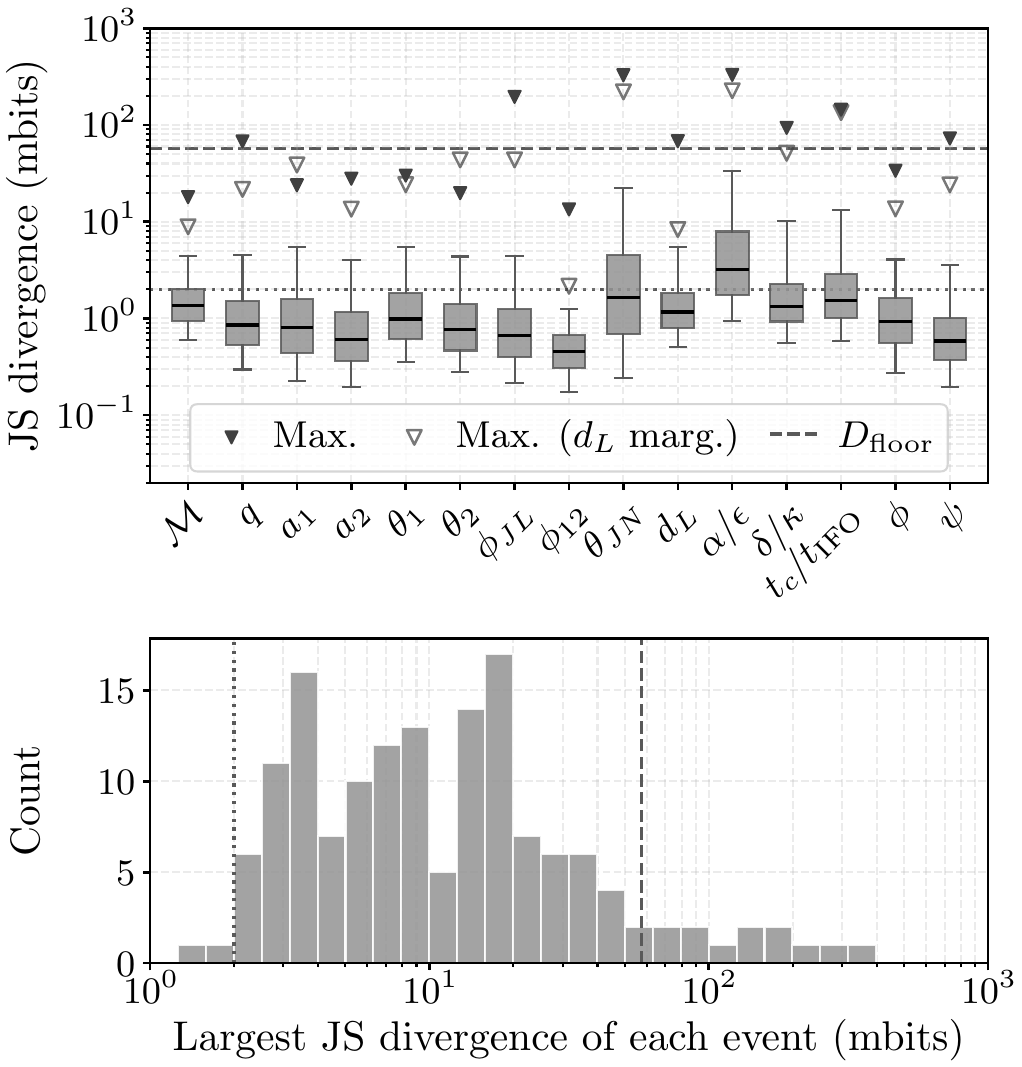}
    \caption{
        Marginal \acp{JSD} between pairs of main \textsc{Bilby} analyses for the \num{150} \textsc{XPHM} events.
        The top panel shows the distribution for each parameter, and the bottom panel shows the largest \ac{JSD} across parameters and run pairs.
        Boxes show the median and interquartile range, with whiskers at the \num{5}th and \num{95}th percentiles.
        Filled triangles mark the per-parameter maxima from the main analyses.
        Open triangles mark the corresponding maxima from the distance-marginalised analyses of \num{\valDistmargNEvents} events.
        Dotted lines mark the \num{2}-mbit threshold of \citet{SMC-GW}.
        Dashed lines mark the common validation floor $D_\mathrm{floor}$.
    }
    \label{fig:bilby-pair-jsd}
\end{figure}

We repeat each \textsc{XPHM} \textsc{Bilby} analysis with sampling seeds \num{42}, \num{177}, \num{271}, \num{314}, and \num{409}.
For each event, the runs differ only in the sampling seed, and we call the marginal \acp{JSD} between them seed-to-seed \acp{JSD}.
\Cref{fig:bilby-pair-jsd} shows these values for all ten run pairs per event.
These seed-to-seed \acp{JSD} span several orders of magnitude, with a median of \rndone{\valBilbyPairJsdMedian}~mbits across all events, parameters, and run pairs.
The largest differences occur in the sky position and inclination.
The \ac{LVK} catalogue analyses combine several such runs for each event to reduce this variation~\citep{GWTC-2p1-catalogue-Zenodo,GWTC-3-catalogue-Zenodo,GWTC-4-catalogue-Zenodo}.

We also repeat the reference analyses with distance marginalisation for \num{\valDistmargNEvents} events, using the same five seeds to test whether the runs agree more closely.
The subset includes every event whose largest seed-to-seed \ac{JSD} is above the validation floor, as well as cases where a disagreement with a \ac{GPU} sampler suggested limited exploration by the reference.
Further events were included as computing resources allowed.
For most of these events, the largest seed-to-seed \ac{JSD} across parameters is lower in the distance-marginalised runs, though some still show large differences between runs.

The \num{2}-mbit threshold used by \citet{SMC-GW} corresponds to the $10/n_\mathrm{eff}$-bit criterion of \citet{Bilby-MCMC} at $n_\mathrm{eff}=\num{5000}$.
\citet{SMC-GW} note that this threshold flags many of their own \textsc{pocoMC}--\textsc{dynesty} comparisons as inconsistent, and that absolute \ac{JSD} values depend on the estimator settings.
Applied to our repeated analyses, the \num{2}-mbit threshold is exceeded in at least one parameter for \rndzero{\valBilbyPairPercentAboveTwo}\% of the run pairs.
A threshold of \num{100}~mbits is exceeded in at least one parameter and run pair on \countword{\valBilbyEventsAboveHundred} events.
These results motivate using the measured variation of the reference when judging agreement with the \ac{GPU} samplers.
The criterion of \cref{subsec:posterior-comparison} accounts for this variation separately for each event and parameter.

\subsection{JSD estimation}
\label{subsec:jsd-estimation}

We compute the one-dimensional marginal \ac{JSD} for each of the \num{15} sampled parameters.
Each reported \ac{JSD} is the median over \num{10} comparisons of random subsamples drawn without replacement from each posterior.
Each subsample contains $n$ points, where $n$ is the minimum of \num{5000} and the two posterior sizes.
We use base-2 logarithms and quote all \acp{JSD} in mbits.

For non-periodic parameters, we retain the Gaussian kernel density estimates and boundary treatment of \citet{SMC-GW}.
We reflect at the prior bounds except for the inclination, spin-tilt angles, and declination or detector-frame zenith angle, which are treated without reflection.
The densities are evaluated on \num{100} equally spaced grid points over the overlap of the two subsample ranges.

For periodic parameters, we use a von Mises kernel density estimate with the bandwidth rule of \citet{circular-KDE}.
The concentration estimate is the largest of those obtained from the first three integer angular moments of each subsample, and the bandwidth rule uses the subsample size.
The densities are evaluated on \num{512} equally spaced points over the full prior period, without duplicating the endpoint.

\subsection{Validation criterion}
\label{subsec:validation-criterion}

The criterion in \cref{eq:jsd-threshold} uses the differences between the five \textsc{Bilby} runs to set a tolerance for each event and parameter.
The term $D^{\max}_{e,p}$ allows differences up to the largest observed between two reference runs for the same event and parameter.
The floor $D_\mathrm{floor}$ provides a minimum tolerance for comparisons between different sampling algorithms, based on the reference variation across the catalogue.
Since the reference runs differ only in sampling seed, a \ac{GPU} sampler may agree with any one of them.
All parameters must agree with the same run, so a sampler cannot pass by matching different runs in different parameters.

\begin{figure}
    \centering
    \includegraphics[width=\linewidth]{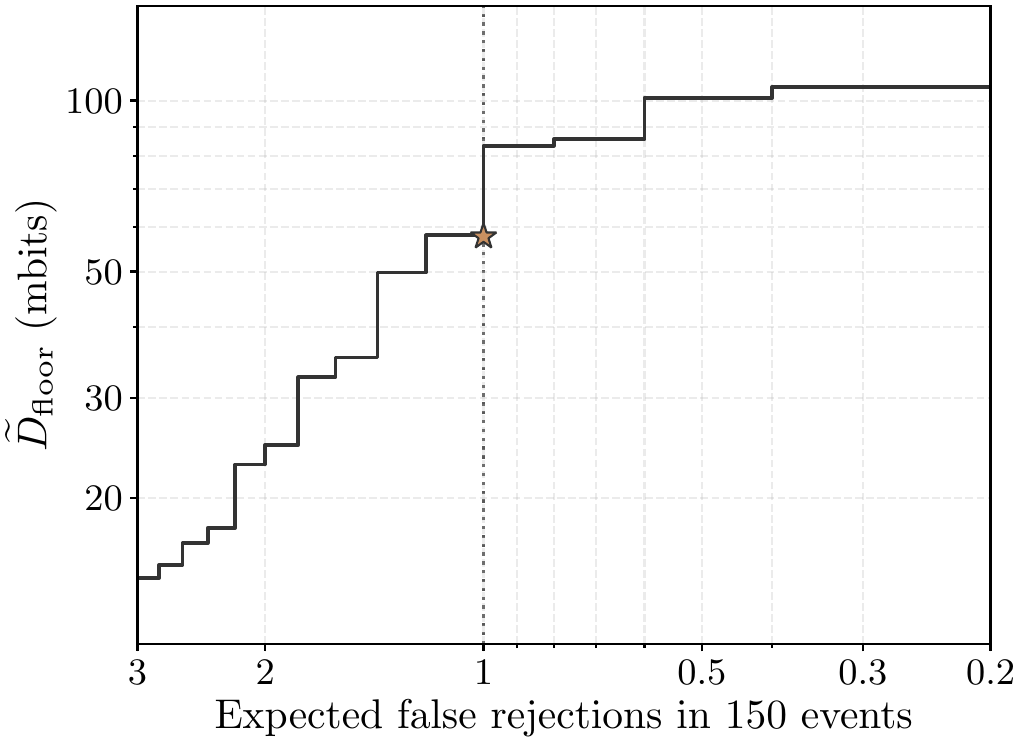}
    \caption{
        Calibration of the floor $D_\mathrm{floor}$ using held-out \textsc{Bilby} runs.
        The vertical axis shows the trial floor $\widetilde{D}_\mathrm{floor}$.
        The horizontal axis shows the expected number of false rejections in a catalogue of \num{150} events.
        A false rejection means that a held-out \textsc{Bilby} run does not pass the criterion when compared with the other four runs of the same event.
        The star marks the chosen floor $D_\mathrm{floor}$, and the dotted line indicates \countword{\valValidationFloorTarget} expected rejection per catalogue.
    }
    \label{fig:criterion-calibration}
\end{figure}

\begin{figure*}
    \centering
    \includegraphics[width=\textwidth]{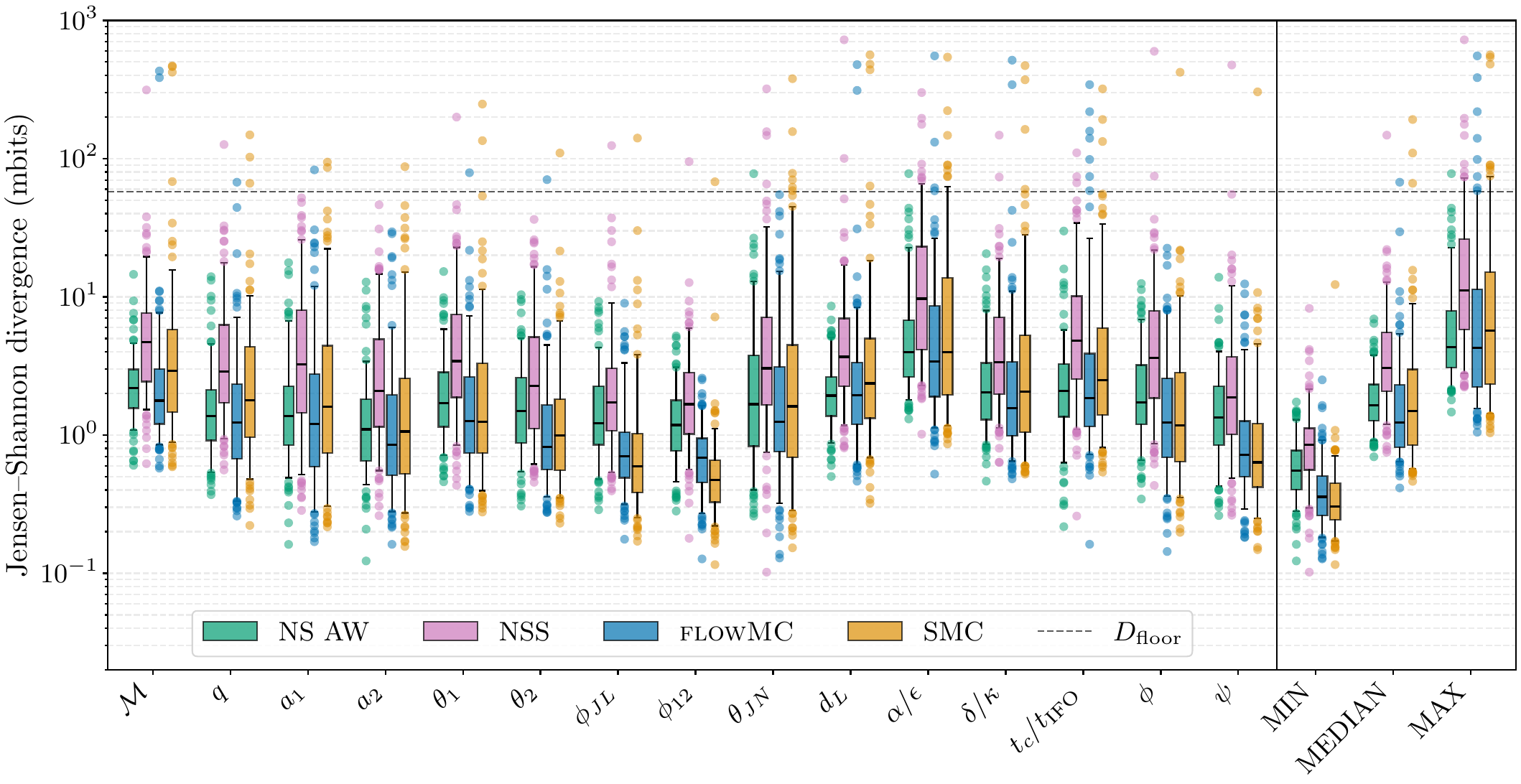}
    \caption{
        Marginal \acp{JSD} between each \ac{GPU} sampler and the reference for all \num{150} events with \textsc{XPHM}.
        For each sampler and event, we compare all parameters with the \textsc{Bilby} run that agrees best under our validation criterion.
        The rightmost three groups show the minimum, median, and maximum \ac{JSD} across parameters for each event.
        Boxes show the interquartile range, with a line at the median.
        Whiskers extend to the \num{5}th and \num{95}th percentiles, with points beyond that shown individually.
        The dashed line marks the common floor $D_\mathrm{floor}$ of \cref{eq:jsd-threshold}, \rndone{\valValidationFloor}~mbits.
        It is the minimum tolerance rather than the pass threshold, so points above it do not necessarily fail.
        Parameter symbols follow Table E1 in \citet{Bilby-GWTC-1}.
    }
    \label{fig:jsd-boxes}
\end{figure*}

We calibrate $D_\mathrm{floor}$ by checking how often the criterion rejects a \textsc{Bilby} result obtained with a different sampling seed.
We set aside the results from one sampling seed at a time across the catalogue, leaving four reference runs per event.
For this test, we calculate $\widetilde{D}^{\max}_{e,p}$ from the six pairs among these four runs.
For each trial floor $\widetilde{D}_\mathrm{floor}$, we judge each held-out posterior against the other four runs using the threshold $\max(\widetilde{D}^{\max}_{e,p},\widetilde{D}_\mathrm{floor})$.
Repeating this for all five seeds gives \num{\valValidationIdealTrials} checks at each trial floor.
We average the number of rejected events over these seeds to estimate the expected number of false rejections in a catalogue of \num{150} events.

Raising the trial floor $\widetilde{D}_\mathrm{floor}$ reduces false rejections but allows larger differences even where the reference runs agree closely.
We choose the most stringent floor that gives at most \countword{\valValidationFloorTarget} expected false rejection in a catalogue of \num{150} events.
This gives a common floor of \rndone{\valValidationFloor}~mbits, as shown in \cref{fig:criterion-calibration}.
For the \ac{GPU} sampler comparisons, we use this value as $D_\mathrm{floor}$ and calculate $D^{\max}_{e,p}$ from all five reference runs.

To check whether subsampling noise could affect this calibrated criterion, we use the \num{10} repeated \ac{JSD} estimates for each pair of reference runs.
For each pair and parameter, we measure the spread as half the difference between the \num{84}th and \num{16}th percentiles of these estimates.
Across all events, parameters, and reference-run pairs, the median half-width is \rndone{\valJsdSubsampleErrorDefault}~mbits.
This typical spread is small compared with the calibrated floor, so subsampling noise is unlikely to explain \acp{JSD} well above the threshold.

\subsection{Posterior discrepancies}
\label{subsec:posterior-discrepancies}

Most events pass the validation criterion of \cref{subsec:posterior-comparison}.
We group all events that exceed the criterion by the observed posterior differences and show representative examples.
\Cref{fig:jsd-boxes} gives the marginal \acp{JSD} across the full catalogue.

\begin{figure*}
    \centering
    \includegraphics[width=\textwidth]{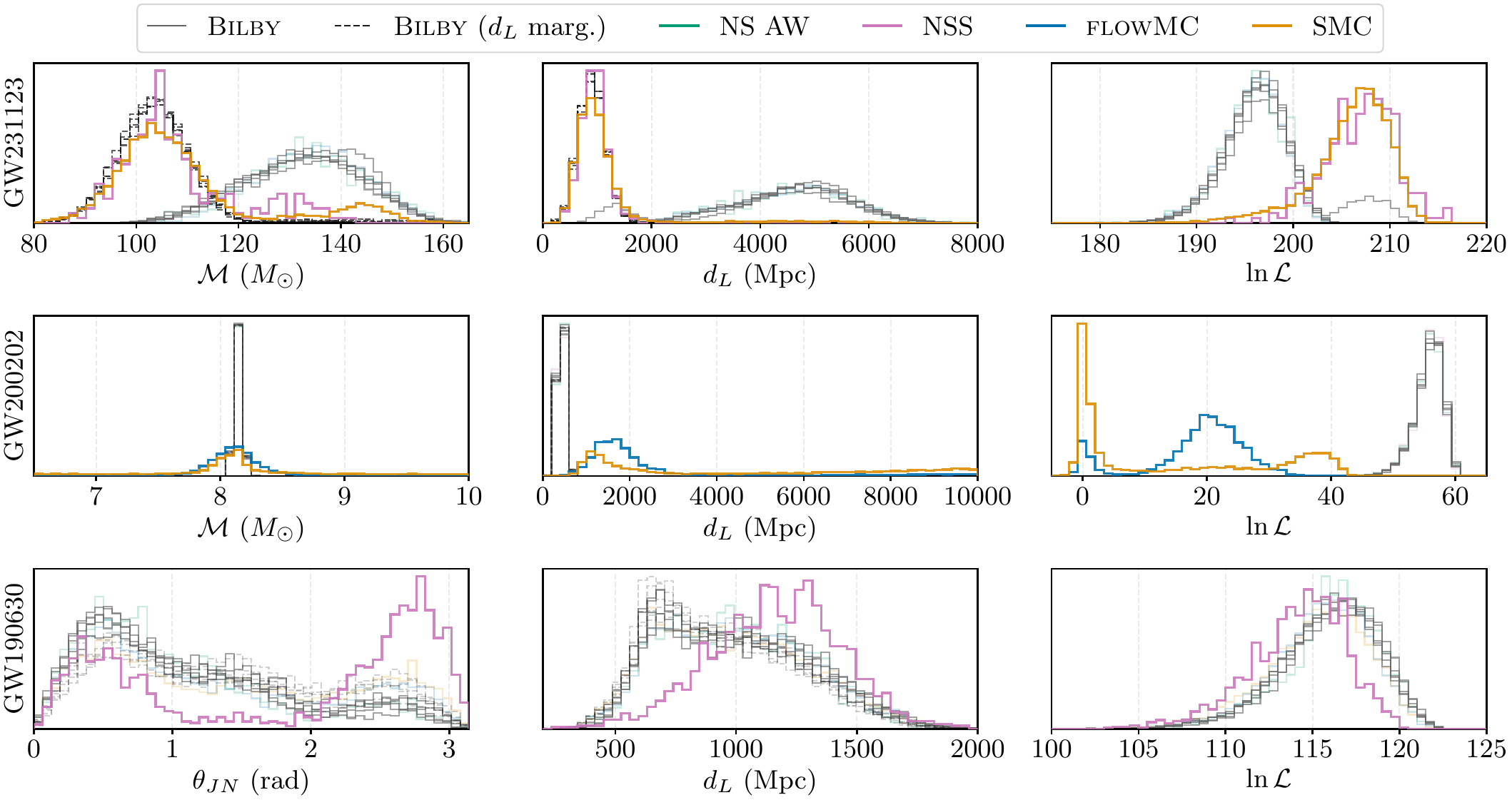}
    \caption{
        One-dimensional \textsc{XPHM} posteriors for GW231123, GW200202, and GW190630\_185205, from top to bottom.
        Grey lines show the five main reference runs individually, black dashed lines show the distance-marginalised reference runs, and coloured lines show the four \ac{GPU} samplers.
        From left to right, columns show chirp mass (inclination in the bottom row), luminosity distance, and log likelihood.
        The log-likelihood column omits the marginalised runs because their likelihoods are marginalised over distance.
        Curves not discussed for a given event are faded.
    }
    \label{fig:posterior-examples}
\end{figure*}

For GW231123, the main reference runs, NS~AW, and \textsc{flowMC} favour a mode at high chirp mass and large luminosity distance.
One reference run also shows a second peak at smaller luminosity distance.
\Ac{NSS} and \ac{SMC} instead concentrate in a third mode at lower chirp mass and smaller luminosity distance.
The second and third modes have higher likelihoods than the first, as shown in the top row of \cref{fig:posterior-examples}.
The five distance-marginalised reference runs all favour this lower-mass mode.
Understanding these differences would require a dedicated study of GW231123.
This event is therefore a limited test of sampler accuracy with the settings used across the catalogue.

For GW191103\_012549 and GW200202, \textsc{flowMC} and \ac{SMC} do not recover the narrow posteriors found by all five main reference runs.
Both samplers return much broader distributions with substantial weight in lower-likelihood regions.
The middle row of \cref{fig:posterior-examples} shows GW200202 as an example.
The reference chirp-mass posteriors for both events are among the narrowest relative to the prior in the catalogue.
The narrow chirp-mass range may make these posteriors difficult to locate from the prior with the fixed chain and particle settings used here.
Increasing the number of chains or particles and allowing more initial exploration could improve recovery of such narrow posteriors.
In a realistic analysis, these broad, low-likelihood results would prompt reruns with adjusted settings.
NS~AW and \ac{NSS} recover the reference posteriors on both events, showing that these narrow distributions can be sampled within the same \ac{GPU} analysis setup.

\begin{figure}
    \centering
    \includegraphics[width=\linewidth]{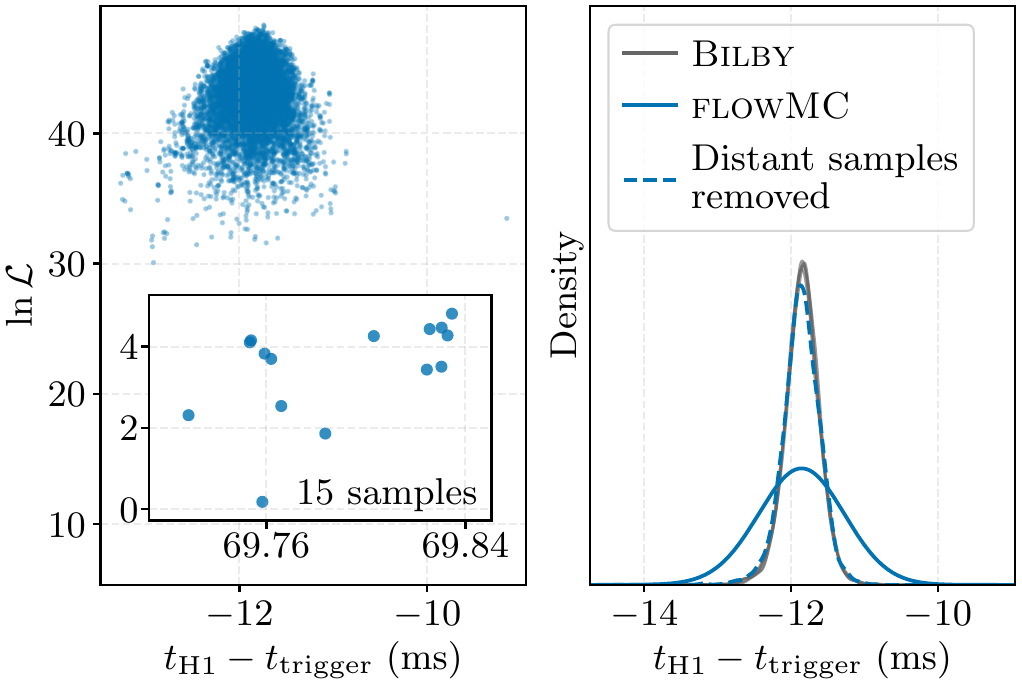}
    \caption{
        Coalescence-time comparison for \textsc{flowMC} on GW230630\_234532.
        Left: log likelihood against coalescence time for the \textsc{flowMC} samples, with the samples far from the peak of the time posterior shown in the inset.
        Right: time density estimates for the five reference runs (grey) and \textsc{flowMC} before (solid blue) and after (dashed blue) removing these samples.
        The curves use all available samples in each set.
    }
    \label{fig:flowmc-time-samples}
\end{figure}

For the \countword{\valXphmFlowmcTimeOnlyNFail} \textsc{flowMC} events flagged only in coalescence time, most samples agree with the narrow reference posterior.
A few stuck chains contribute low-likelihood samples far from the main posterior peak.
These distant samples increase the kernel bandwidth and broaden the estimated time density, raising the \ac{JSD} above the threshold.
\Cref{fig:flowmc-time-samples} shows this effect on GW230630\_234532.

To check the effect of these samples, we recalculate the time \acp{JSD} after removing them.
We select samples with times far outside the reference posterior and likelihoods below all reference samples.
Removing at most \num{\valXphmFlowmcTimeOutlierMaxCount} samples per event reduces the time \acp{JSD} to at most \rndtwo{\valXphmFlowmcTrimmedTimeJsdMax}~mbits for all \countword{\valXphmFlowmcTimeOnlyNFail} events.
The large time \acp{JSD} are therefore dominated by the effect of these samples on the density estimate.
The validation results in \cref{tab:validation-pass} use the original samples.
Resolving this stuck-chain behaviour is left to future development of \textsc{flowMC}.

\begin{figure*}[!t]
    \centering
    \includegraphics[width=\columnwidth]{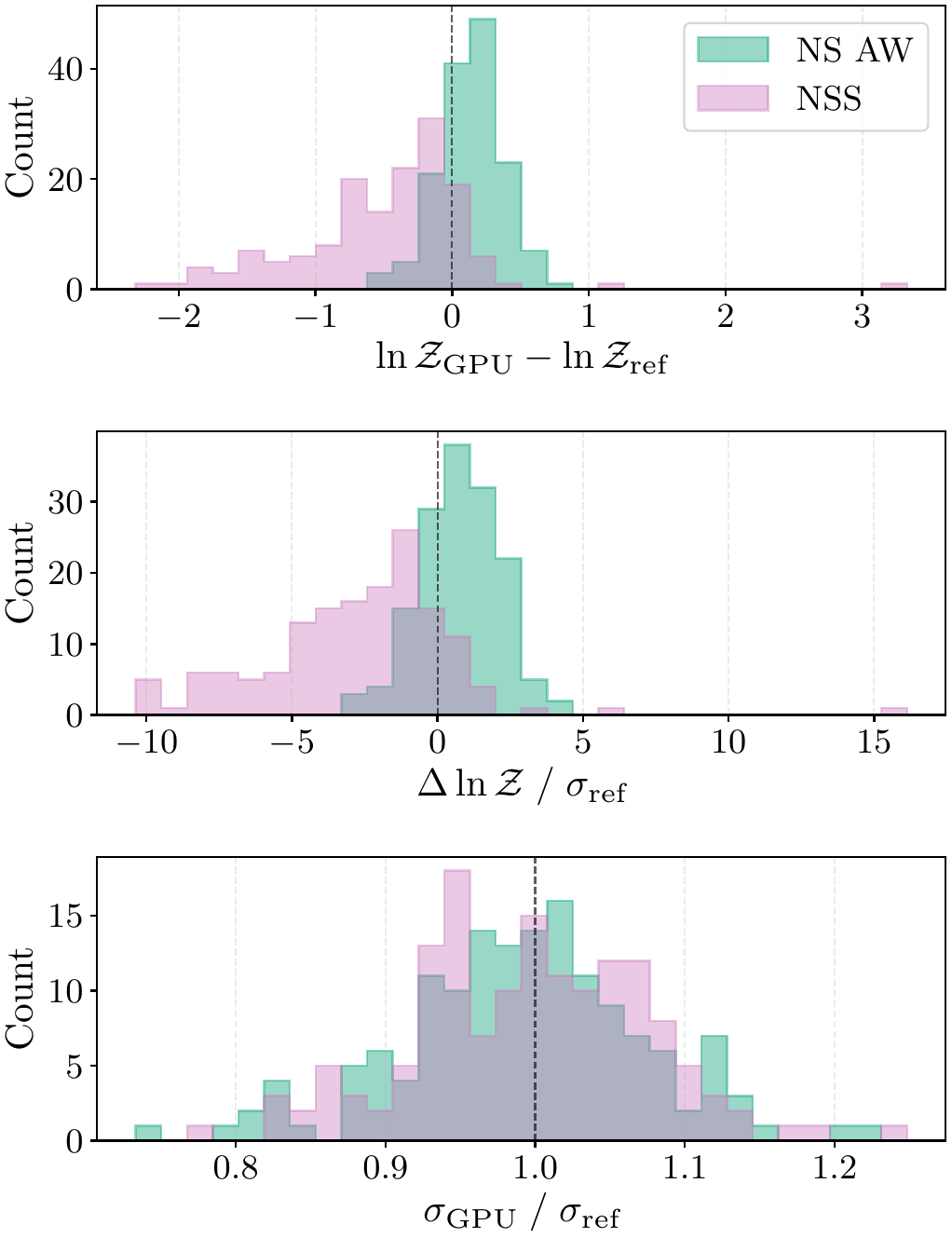}
    \hfill
    \includegraphics[width=\columnwidth]{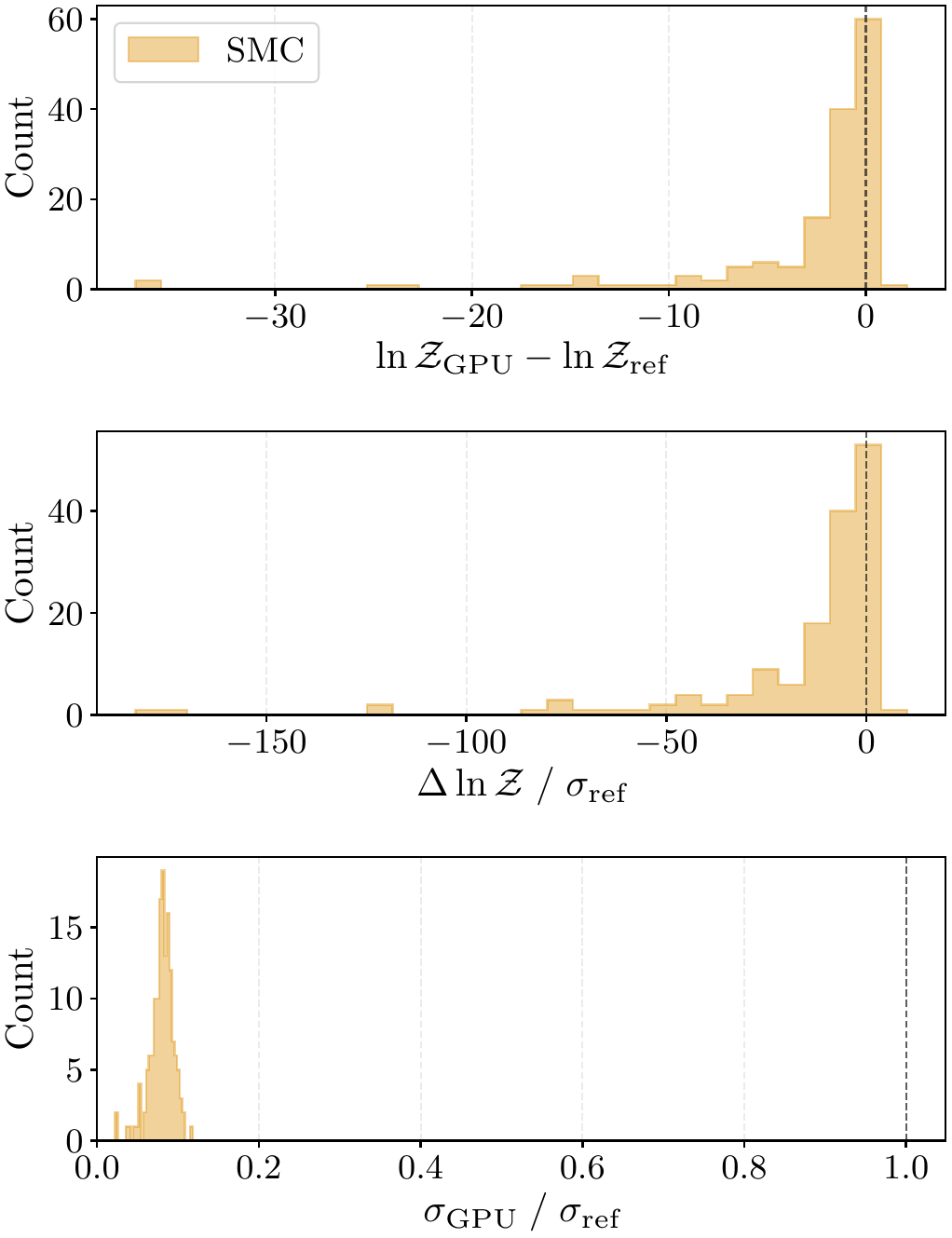}
    \caption{
        Offset $\Delta\ln\mathcal{Z}=\ln\mathcal{Z}_\mathrm{GPU}-\ln\mathcal{Z}_\mathrm{ref}$ (top), the offset in units of $\sigma_\mathrm{ref}$ (middle), and the reported uncertainty ratio $\sigma_\mathrm{GPU}/\sigma_\mathrm{ref}$ (bottom), for all \num{150} \textsc{XPHM} events.
        The subscripts ``ref'' and ``GPU'' denote the \textsc{Bilby} reference and the \ac{GPU} sampler, and $\sigma$ denotes the reported uncertainty of each log evidence.
        NS~AW and \ac{NSS} are shown in the left panels and \ac{SMC} in the right.
        Dashed lines mark zero offset in the top and middle panels and equal reported uncertainties in the bottom panel.
    }
    \label{fig:evidence-hist}
\end{figure*}

The remaining discrepancies in \textsc{flowMC}, \ac{NSS}, and \ac{SMC} mostly concern the widths or relative weights of posterior peaks.
These differences may reflect limited mixing in the \ac{GPU} samplers or in \textsc{Bilby}.
GW190630\_185205, shown in the bottom row of \cref{fig:posterior-examples}, illustrates that finding the same modes does not guarantee agreement on their weights.
\Ac{NSS} recovers both inclination modes but favours larger inclinations and distances than the reference, while the likelihood distributions remain similar.
A few \ac{SMC} results also contain a larger fraction of low-likelihood samples than the reference.
These runs start with a larger tempering step and use fewer steps overall than other \ac{SMC} runs.
The large first step shifts weight towards high-likelihood regions while the samples still represent the prior.
Starting with smaller tempering steps should reduce the excess of low-likelihood samples.

These groups account for all events that exceed the validation criterion against the main reference.
Future work will use these findings to improve sampler reliability.

\subsection{Evidence discrepancies}
\label{subsec:evidence-discrepancies}

For each event, the evidence reference in \cref{subsec:evidence-comparison} is the \textsc{Bilby} run with sampling seed \num{42}.
The other four runs give similar evidence estimates and do not change our conclusions.
We denote the reference log evidence by $\ln\mathcal{Z}_\mathrm{ref}$ and its reported uncertainty by $\sigma_\mathrm{ref}$.
The offsets measure agreement with the reference, whose evidence estimates may themselves be biased.

\Cref{fig:evidence-hist} shows the evidence offsets of NS~AW, \ac{NSS}, and \ac{SMC} for all events, together with their reported uncertainties.
NS~AW agrees closely with the reference, consistent with their shared acceptance-walk algorithm and settings.
The \ac{NSS} offsets are more widely spread and mostly negative.
Both nested samplers report uncertainties close to $\sigma_\mathrm{ref}$.
The \ac{SMC} offsets are mostly negative and span a wider range than those of the nested samplers.
The reported \ac{SMC} uncertainties are much smaller than $\sigma_\mathrm{ref}$.

In the reference and NS~AW, each new live point is found by a random walk that aims to accept about \num{60} steps but is limited to \num{5000} proposals.
For \textsc{XPHM}, most reference walks reach this limit.
The numbers of accepted steps per new live point are $\quantityzero{\valXphmBilbyWalkAcceptedMedian}{\valXphmBilbyWalkAcceptedUpper}{\valXphmBilbyWalkAcceptedLower}$ for the reference and $\quantityzero{\valXphmNsAwWalkAcceptedMedian}{\valXphmNsAwWalkAcceptedUpper}{\valXphmNsAwWalkAcceptedLower}$ for NS~AW.
Such short walks can leave the live points correlated and bias the evidence estimate~\citep{PolyChord,NSS}.
The \ac{NSS} offsets tend to be more negative when the reference walks accept fewer steps.

\begin{table*}
    \centering
    \renewcommand{\arraystretch}{1.3}
    \setlength{\tabcolsep}{7pt}
    \begin{tabular}{cc ccccc}
        \toprule
        & & \multicolumn{3}{c}{Speedup over \textsc{Bilby}} & \multicolumn{2}{c}{Ratio to \textsc{Bilby}} \\
        \cmidrule(lr){3-5} \cmidrule(lr){6-7}
        Waveform & Sampler & Total & \colhead{Per\\evaluation} & \colhead{Per effective\\sample} & \colhead{Likelihood\\evaluations} & \colhead{Effective\\samples} \\
        \midrule
        \multirow{4}{*}{\textsc{XAS}} & \samplername{blackjax-ns-aw} & $\cellFullXasNsAwRuntimeSpeedup$ & $\cellFullXasNsAwPerEvalSpeedup$ & $\cellFullXasNsAwEssSpeedup$ & $\cellFullXasNsAwNLikelihoodRatio$ & $\cellFullXasNsAwEssRatio$ \\
         & \samplername{blackjax-nss} & $\cellFullXasNssRuntimeSpeedup$ & $\cellFullXasNssPerEvalSpeedup$ & $\cellFullXasNssEssSpeedup$ & $\cellFullXasNssNLikelihoodRatio$ & $\cellFullXasNssEssRatio$ \\
         & \samplername{flowmc} & $\cellFullXasFlowmcRuntimeSpeedup$ & $\cellFullXasFlowmcPerEvalSpeedup$ & $\cellFullXasFlowmcEssSpeedup$ & $\cellFullXasFlowmcNLikelihoodRatio$ & $\cellFullXasFlowmcEssRatio$ \\
         & \samplername{blackjax-smc} & $\cellFullXasSmcRuntimeSpeedup$ & $\cellFullXasSmcPerEvalSpeedup$ & $\cellFullXasSmcEssSpeedup$ & $\cellFullXasSmcNLikelihoodRatio$ & $\cellFullXasSmcEssRatio$ \\
        \midrule
        \multirow{4}{*}{\textsc{Pv2} (PM)} & \samplername{blackjax-ns-aw} & $\cellFullPvTwoPmNsAwRuntimeSpeedup$ & $\cellFullPvTwoPmNsAwPerEvalSpeedup$ & $\cellFullPvTwoPmNsAwEssSpeedup$ & $\cellFullPvTwoPmNsAwNLikelihoodRatio$ & $\cellFullPvTwoPmNsAwEssRatio$ \\
         & \samplername{blackjax-nss} & $\cellFullPvTwoPmNssRuntimeSpeedup$ & $\cellFullPvTwoPmNssPerEvalSpeedup$ & $\cellFullPvTwoPmNssEssSpeedup$ & $\cellFullPvTwoPmNssNLikelihoodRatio$ & $\cellFullPvTwoPmNssEssRatio$ \\
         & \samplername{flowmc} & $\cellFullPvTwoPmFlowmcRuntimeSpeedup$ & $\cellFullPvTwoPmFlowmcPerEvalSpeedup$ & $\cellFullPvTwoPmFlowmcEssSpeedup$ & $\cellFullPvTwoPmFlowmcNLikelihoodRatio$ & $\cellFullPvTwoPmFlowmcEssRatio$ \\
         & \samplername{blackjax-smc} & $\cellFullPvTwoPmSmcRuntimeSpeedup$ & $\cellFullPvTwoPmSmcPerEvalSpeedup$ & $\cellFullPvTwoPmSmcEssSpeedup$ & $\cellFullPvTwoPmSmcNLikelihoodRatio$ & $\cellFullPvTwoPmSmcEssRatio$ \\
        \midrule
        \multirow{4}{*}{\textsc{Pv2}} & \samplername{blackjax-ns-aw} & $\cellFullPvTwoNsAwRuntimeSpeedup$ & $\cellFullPvTwoNsAwPerEvalSpeedup$ & $\cellFullPvTwoNsAwEssSpeedup$ & $\cellFullPvTwoNsAwNLikelihoodRatio$ & $\cellFullPvTwoNsAwEssRatio$ \\
         & \samplername{blackjax-nss} & $\cellFullPvTwoNssRuntimeSpeedup$ & $\cellFullPvTwoNssPerEvalSpeedup$ & $\cellFullPvTwoNssEssSpeedup$ & $\cellFullPvTwoNssNLikelihoodRatio$ & $\cellFullPvTwoNssEssRatio$ \\
         & \samplername{flowmc} & $\cellFullPvTwoFlowmcRuntimeSpeedup$ & $\cellFullPvTwoFlowmcPerEvalSpeedup$ & $\cellFullPvTwoFlowmcEssSpeedup$ & $\cellFullPvTwoFlowmcNLikelihoodRatio$ & $\cellFullPvTwoFlowmcEssRatio$ \\
         & \samplername{blackjax-smc} & $\cellFullPvTwoSmcRuntimeSpeedup$ & $\cellFullPvTwoSmcPerEvalSpeedup$ & $\cellFullPvTwoSmcEssSpeedup$ & $\cellFullPvTwoSmcNLikelihoodRatio$ & $\cellFullPvTwoSmcEssRatio$ \\
        \midrule
        \multirow{4}{*}{\textsc{XPHM}} & \samplername{blackjax-ns-aw} & $\cellFullXphmNsAwRuntimeSpeedup$ & $\cellFullXphmNsAwPerEvalSpeedup$ & $\cellFullXphmNsAwEssSpeedup$ & $\cellFullXphmNsAwNLikelihoodRatio$ & $\cellFullXphmNsAwEssRatio$ \\
         & \samplername{blackjax-nss} & $\cellFullXphmNssRuntimeSpeedup$ & $\cellFullXphmNssPerEvalSpeedup$ & $\cellFullXphmNssEssSpeedup$ & $\cellFullXphmNssNLikelihoodRatio$ & $\cellFullXphmNssEssRatio$ \\
         & \samplername{flowmc} & $\cellFullXphmFlowmcRuntimeSpeedup$ & $\cellFullXphmFlowmcPerEvalSpeedup$ & $\cellFullXphmFlowmcEssSpeedup$ & $\cellFullXphmFlowmcNLikelihoodRatio$ & $\cellFullXphmFlowmcEssRatio$ \\
         & \samplername{blackjax-smc} & $\cellFullXphmSmcRuntimeSpeedup$ & $\cellFullXphmSmcPerEvalSpeedup$ & $\cellFullXphmSmcEssSpeedup$ & $\cellFullXphmSmcNLikelihoodRatio$ & $\cellFullXphmSmcEssRatio$ \\
        \bottomrule
    \end{tabular}
    \caption{
        Performance over all \num{150} events for each of the four waveform--likelihood configurations.
        Definitions and conventions follow \cref{tab:results-main}, with boldface indicating the best value in each column within each configuration.
    }
    \label{tab:results-full}
\end{table*}

To test whether the offsets depend on walk efficiency, we compare the \textsc{Pv2} and \textsc{Pv2} (PM) analyses of each event.
Phase marginalisation removes the phase from the sampled parameters and makes the posterior much easier to sample, but it leaves the evidence unchanged~\citep{Bilby-GWTC-1}.
The accepted steps per new live point in the reference rise from $\quantityzero{\valPvTwoBilbyWalkAcceptedMedian}{\valPvTwoBilbyWalkAcceptedUpper}{\valPvTwoBilbyWalkAcceptedLower}$ to $\quantityzero{\valPvTwoPmBilbyWalkAcceptedMedian}{\valPvTwoPmBilbyWalkAcceptedUpper}{\valPvTwoPmBilbyWalkAcceptedLower}$.
The reference and NS~AW estimates then change by $\quantity{\valPvTwoPmShiftRefMedian}{\valPvTwoPmShiftRefUpper}{\valPvTwoPmShiftRefLower}$ and $\quantity{\valPvTwoPmShiftNsAwMedian}{\valPvTwoPmShiftNsAwUpper}{\valPvTwoPmShiftNsAwLower}$, while the \ac{NSS} estimates change by only $\quantity{\valPvTwoPmShiftNssMedian}{\valPvTwoPmShiftNssUpper}{\valPvTwoPmShiftNssLower}$.
The \ac{NSS} offset to the reference therefore shrinks to $\quantity{\valPvTwoPmNssLogzOffsetMedian}{\valPvTwoPmNssLogzOffsetUpper}{\valPvTwoPmNssLogzOffsetLower}$.

For \textsc{XPHM}, distance marginalisation provides a similar test on the \num{\valXphmDistmargNEvents} events with additional reference runs.
The reference log-evidence estimates change by $\quantity{\valXphmDistmargShiftRefMedian}{\valXphmDistmargShiftRefUpper}{\valXphmDistmargShiftRefLower}$ and are lower on \rndzero{\valXphmDistmargShiftRefFracNegative}\% of these events.
On the same subset, the \ac{NSS} log-evidence offset is $\quantity{\valXphmDistmargFullNssLogzOffsetMedian}{\valXphmDistmargFullNssLogzOffsetUpper}{\valXphmDistmargFullNssLogzOffsetLower}$ relative to the main reference and $\quantity{\valXphmDistmargNssLogzOffsetMedian}{\valXphmDistmargNssLogzOffsetUpper}{\valXphmDistmargNssLogzOffsetLower}$ relative to the distance-marginalised reference.
The reference walks accept $\quantityzero{\valXphmDistmargFullBilbyWalkAcceptedMedian}{\valXphmDistmargFullBilbyWalkAcceptedUpper}{\valXphmDistmargFullBilbyWalkAcceptedLower}$ steps per new live point without distance marginalisation and $\quantityzero{\valXphmDistmargBilbyWalkAcceptedMedian}{\valXphmDistmargBilbyWalkAcceptedUpper}{\valXphmDistmargBilbyWalkAcceptedLower}$ with it, still well below the target of \num{60}.

\begin{figure}[!t]
    \centering
    \includegraphics[width=\linewidth]{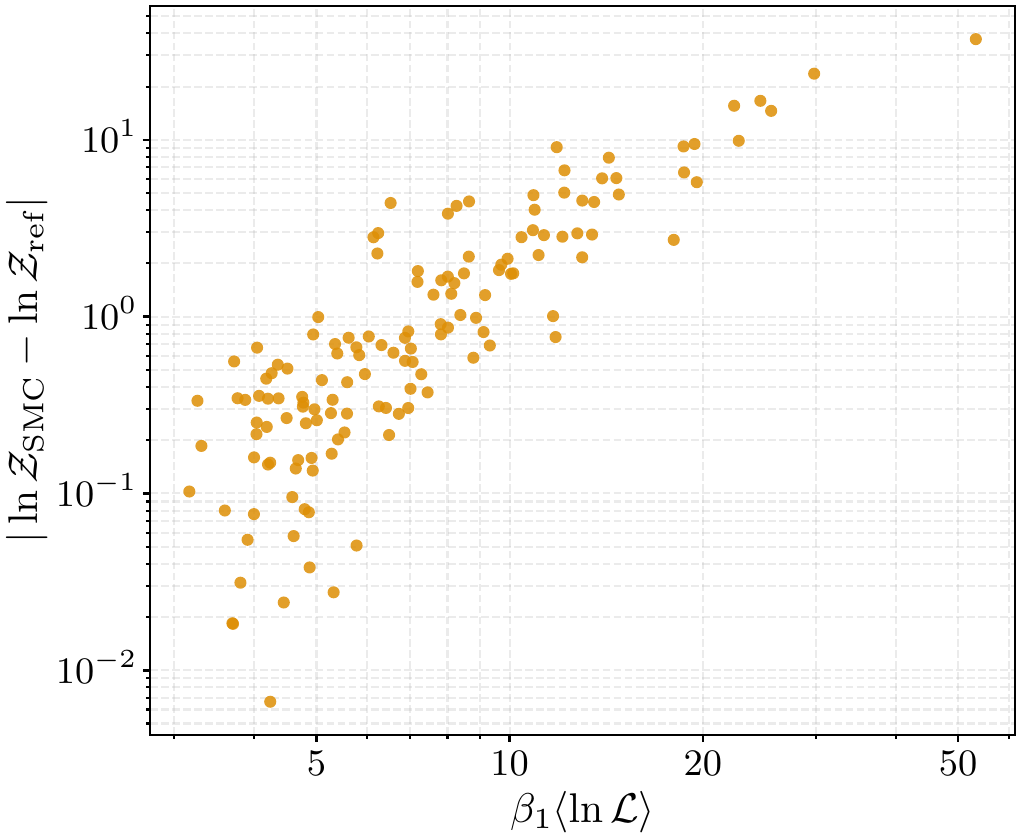}
    \caption{
        Absolute \ac{SMC} evidence offset $|\ln\mathcal{Z}_\mathrm{SMC}-\ln\mathcal{Z}_\mathrm{ref}|$ for the \num{\npassXphmSmc} \textsc{XPHM} events that pass posterior validation.
        The horizontal axis shows $\beta_1\langle\ln\mathcal{L}\rangle$, the inverse temperature $\beta_1$ of the first tempering step multiplied by the mean log likelihood of the reference posterior.
        It represents how much the distribution changes from the prior to the first tempered distribution.
        Each point represents one event.
    }
    \label{fig:smc-evidence-first-step}
\end{figure}

\begin{figure*}[!t]
    \begin{minipage}[t]{\columnwidth}
        \vspace{0pt}
        \centering
        \includegraphics[width=\linewidth]{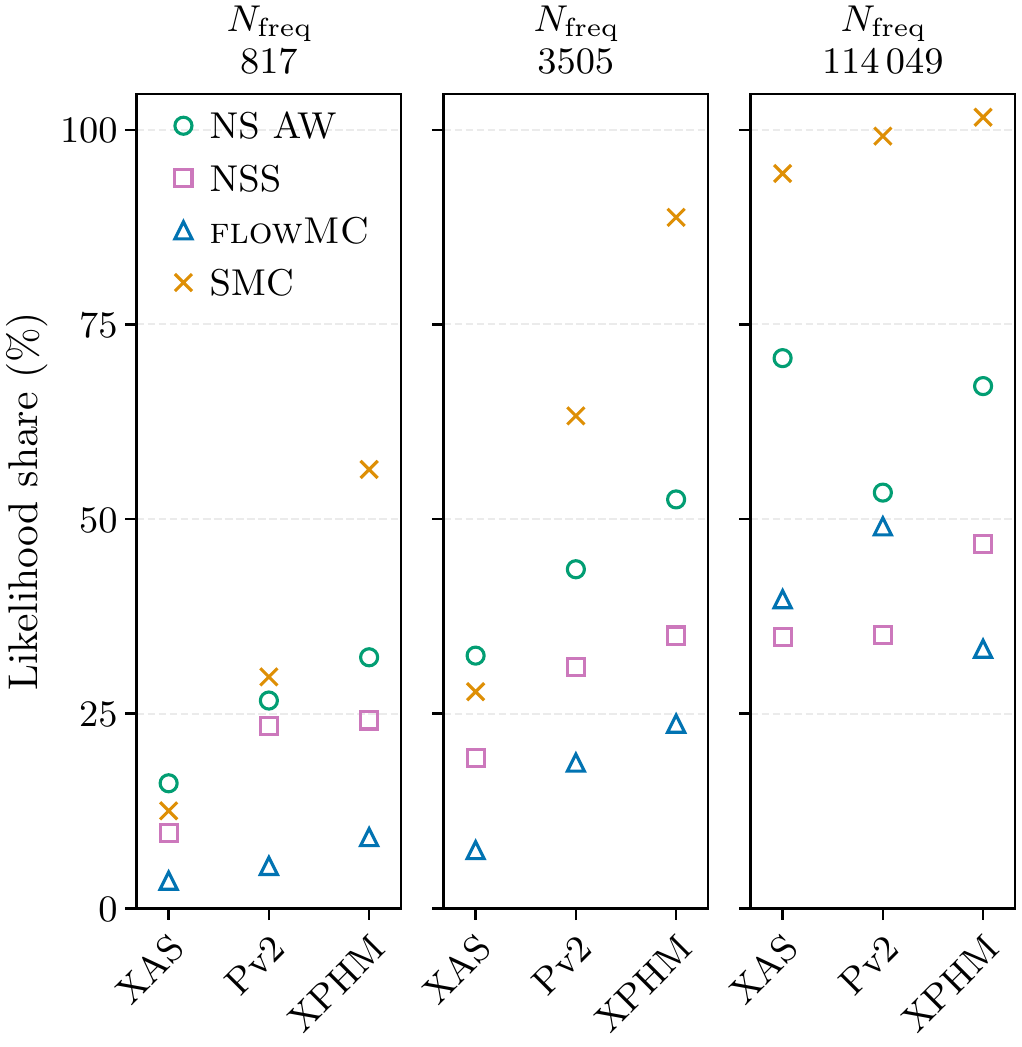}
        \caption{
            Estimated likelihood share of each sampler, defined as its rate of likelihood evaluations during sampling as a percentage of the throughput that the likelihood reaches on its own at the same batch sizes.
            The panels, axes, colours, and markers are as in \cref{fig:sampler-efficiency}.
            Values close to \SI{100}{\percent} indicate that a sampler spends little time outside the likelihood.
            Small timing differences between the benchmark and sampling runs can give estimates slightly above \SI{100}{\percent}.
        }
        \label{fig:likelihood-share}
    \end{minipage}\hfill
    \begin{minipage}[t]{\columnwidth}
        \vspace{0pt}
        \centering
        \includegraphics[width=\linewidth]{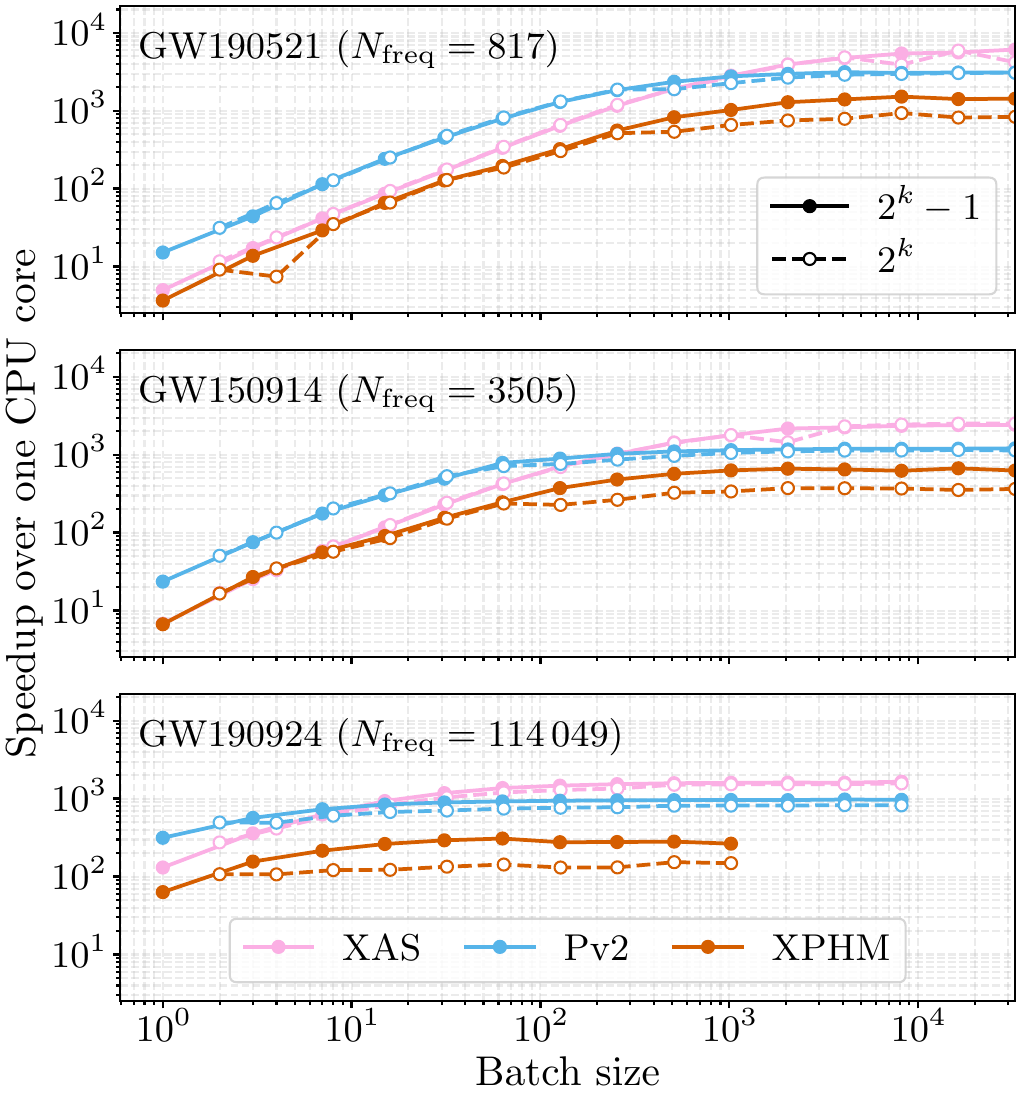}
        \caption{
            Speedup of the likelihood over one \ac{CPU} core against batch size, as in \cref{fig:batch-likelihood}, for batch sizes that are powers of two, $2^k$ (dashed lines, open markers), and the odd sizes just below them, $2^k-1$ (solid lines, filled markers).
        }
        \label{fig:batch-parity}
    \end{minipage}
\end{figure*}

For a more direct test of the walk limit, we selected one event and repeated its reference analysis with the limit raised from \num{5000} to \num{50000} proposals.
We chose GW230814\_230901 because it has one of the most negative \ac{NSS} offsets and most of its reference walks reach the original limit.
The higher limit makes this analysis \rndzero{\valXphmLongWalkTimeRatio} times slower.
The walks then accept \rndzero{\valXphmLongWalkBilbyWalkAccepted} steps per new live point instead of \rndzero{\valXphmLongWalkFullBilbyWalkAccepted}, and the reference log evidence changes by \rndtwo{\valXphmLongWalkShiftRef}, several times its reported uncertainty.
The \ac{NSS} offset to the reference therefore shrinks from \rndtwo{\valXphmLongWalkFullNssLogzOffset} to \rndtwo{\valXphmLongWalkNssLogzOffset}.
Most walks in the later iterations still reach the higher limit, so even longer walks might lower the estimate further.
Together, the \textsc{Pv2}, distance-marginalisation, and longer-walk tests suggest that short acceptance walks can lead to overestimates of the evidence.

Unlike the \ac{NSS} offsets, many \ac{SMC} offsets are too large to plausibly come from the reference walks.
\citet{SMC-GW} also find lower log-evidence estimates from \textsc{pocoMC} than from \textsc{dynesty} for simulated signals, although with much smaller offsets.
Their estimates come from importance sampling with the trained \ac{NF}, which may explain the difference.
Our estimates instead come from the tempering sequence and depend on how well each intermediate distribution between the prior and the posterior is sampled~\citep{SMC,persistent-SMC}.
If these distributions are not sampled accurately, the evidence can be biased even when the final posterior is well recovered.
Several events show this pattern, with large \ac{SMC} offsets even though their posteriors pass the validation criterion.

We look for this effect in the first tempering step, when the particles still represent the prior.
At this step, the sampled distribution goes from the prior $\pi(\bm{\theta})$ to a distribution that is proportional to $\pi(\bm{\theta})\mathcal{L}(\bm{\theta})^{\beta_1}$, where $\beta_1$ is the first positive inverse temperature.
At each particle, the unnormalised log density changes by $\beta_1\ln\mathcal{L}(\bm{\theta})$.
If this change is large, the evidence estimate can depend on very few particles in the high-likelihood regions.
The reference posterior samples lie in these regions, so averaging this change over them gives our proxy for the size of the step, $\beta_1\langle\ln\mathcal{L}\rangle$.
\Cref{fig:smc-evidence-first-step} compares this quantity with the absolute evidence offsets.
Larger values come with larger offsets, which suggests that insufficient sampling of the intermediate distributions causes part of them.

Like the evidence estimates themselves, the reported \ac{SMC} uncertainties are underestimated.
At each tempering step, our implementation computes the uncertainty from the Kish \ac{ESS} of the particle weights, which assumes that all particles accumulated by persistent sampling are independent~\citep{elvira2022rethinking}.
The particles are instead positively correlated through resampling and shared step history, so this \ac{ESS} overstates the number of independent particles and makes the uncertainty too small.
For the same reason, the \ac{ESS} of the \ac{SMC} posterior samples is likely to be optimistic, as discussed in \cref{subsec:full-performance-results}.
Improving both the sampling of the intermediate distributions and our uncertainty estimates is left to future work.

\section{Performance details}
\label{app:performance-details}

\subsection{Full performance results}
\label{subsec:full-performance-results}

\Cref{tab:results-full} summarises the performance of all four samplers for \textsc{XAS}, \textsc{Pv2} (PM), \textsc{Pv2}, and \textsc{XPHM}, using all \num{150} events in each configuration.
In this table and \cref{tab:results-main}, the local steps of \textsc{flowMC} evaluate the likelihood together with its gradient, and each such evaluation counts as one likelihood evaluation.
NS~AW has the largest median total speedup in every configuration, while \ac{SMC} has the largest median per-evaluation speedup.

The last column of \cref{tab:results-main,tab:results-full} compares the number of effective posterior samples returned by each sampler with that of the reference.
For \textsc{Bilby}, NS~AW, and \ac{NSS}, we use the Kish \ac{ESS} of the nested-sampling weights~\citep{Kish-ESS-1965,Kish-ESS-1992}, so the three nested samplers are compared in the same way.
The Kish \ac{ESS} accounts for unequal weights but not for correlations between samples, since it is derived for independent weighted samples~\citep{elvira2022rethinking}.
For \ac{SMC}, we apply the same formula to the persistent-sampling weights of the particles from all tempering steps~\citep{persistent-SMC}.
Successive steps are linked by \ac{MCMC} moves, so these particles are correlated and the \ac{SMC} \ac{ESS} is likely to be optimistic.
For \textsc{flowMC}, whose output consists of chains rather than weighted samples, we use the bulk \ac{ESS} of the production chains~\citep{Vehtari-ESS,ArviZ}, which accounts for their autocorrelation.
We take its smallest value across parameters, a conservative choice set by the most slowly mixing parameter~\citep{vats2019multivariate}.
As a result, the ratios of effective samples for \ac{SMC} and \textsc{flowMC} are not directly comparable with those of the nested samplers.

These ratios also depend on the sampling targets and run lengths.
The larger value for \ac{SMC} results from the target used to choose its temperature steps, which we set to balance runtime and posterior agreement across the catalogue.
For \textsc{flowMC} and \ac{SMC}, additional effective samples can be obtained at relatively low cost by continuing sampling with the trained flows held fixed.

\subsection{Efficiency loss}
\label{subsec:efficiency-loss}

To separate the effect of batch size from other sampler costs, we compare each sampler with the likelihood benchmark of \cref{subsec:likelihood-throughput} at the batch sizes the sampler uses.
We divide the benchmark time per likelihood evaluation at the batch sizes a sampler uses by its mean sampling time per evaluation and call this ratio the likelihood share.
When a run uses several batch sizes, we weight their benchmark timings by the fraction of evaluations performed at each size.
Because the benchmark time per evaluation at these batch sizes is at least the shortest among all batch sizes, which sets the efficiency in \cref{subsec:sampler-efficiency}, the likelihood share is never lower than the efficiency.
A likelihood share below \SI{100}{\percent} means that the sampler spends time outside the likelihood.
For NS~AW and \ac{NSS}, this time also includes uncounted likelihood evaluations, because each batched update continues until its longest walk or slice has finished.
For \textsc{flowMC}, the share is a lower bound because its gradient evaluations cost more than the evaluations in the benchmark.
The gap between the likelihood share and the efficiency comes from running at batch sizes with lower likelihood throughput.
\Cref{fig:likelihood-share} gives the estimates for the three representative events used in \cref{fig:batch-likelihood}.

These estimates use likelihood-only benchmarks rather than direct profiling of the sampling runs.
We use measured timings at the samplers' batch sizes where available and interpolate otherwise.
For \textsc{flowMC} batches beyond the benchmark range, we use the time per evaluation at the largest benchmarked batch size.

Across the three events, the likelihood share increases with $N_\mathrm{freq}$ for every sampler.
For the less expensive events, the estimates suggest that reducing sampler overhead could substantially shorten the runtime.
For \ac{SMC} on the most expensive event, the estimate is close to \SI{100}{\percent}, so reducing overhead alone would have little effect.

\subsection{Batch size tuning}
\label{subsec:batch-size-tuning}

Likelihood throughput can differ substantially between nearby batch sizes.
\Cref{fig:batch-parity} compares batch sizes that are powers of two, $2^k$, with the sizes one point smaller, $2^k-1$.
For each event, we take the median ratio of the time per evaluation at $2^k$ to that at $2^k-1$, using pairs with $2^k \geq \num{64}$.
For \textsc{XPHM}, this ratio ranges from \rndtwo{\valBenchXphmParitySlowdownMin} to \rndtwo{\valBenchXphmParitySlowdownMax} across the three events.
The corresponding ratios reach \rndtwo{\valBenchPvTwoParitySlowdownMax} for \textsc{Pv2} and remain close to one for \textsc{XAS}.

The difference is already present in the likelihood-only benchmarks, so it cannot be attributed to sampler overhead.
To compare the samplers against the highest benchmarked throughput, we use the faster member of each pair in \cref{fig:batch-likelihood} and in the reference throughput for \cref{fig:sampler-efficiency}.
The exact batch size therefore also matters when tuning the samplers.
A more detailed study of batch-size tuning in full sampling runs is left for future work and could lead to further speedups.

\bibliography{references}

\end{document}